\documentclass[aps,prd,reprint,onecolumn,superscriptaddress,nobibnotes,floatfix]{revtex4-2}

\usepackage[T1]{fontenc}
\usepackage{lmodern}
\usepackage{amsmath,amssymb,bm,graphicx,booktabs}
\usepackage[pdfversion=1.7,colorlinks=true,linkcolor=blue,citecolor=blue,urlcolor=blue]{hyperref}
\usepackage{orcidlink}
\usepackage[caption=false,font=small]{subfig}
\hypersetup{pdftitle={Gravitational Perturbations on Eccentric Extreme-Mass-Ratio Inspirals from Granular Stellar-Mass Black Holes},pdfauthor={Sheng Long, Changkai Chen, Yu Shi, Zhoujian Cao}}

\begin{document}
\raggedbottom
\setlength{\emergencystretch}{1em}
\title{Gravitational Perturbations on Eccentric Extreme-Mass-Ratio Inspirals from Granular Stellar-Mass Black Holes}
\author{Sheng Long\,\orcidlink{0009-0009-0163-2724}}
\email{shenglong@ucas.ac.cn}
\affiliation{School of Fundamental Physics and Mathematical Sciences, Hangzhou Institute for Advanced Study, UCAS, Hangzhou 310024, China}

\author{Changkai Chen\,\orcidlink{0000-0002-4023-0682}}
\affiliation{Department of Astronomy, Beijing Normal University, Beijing 100875, China}

\author{Yu Shi\,\orcidlink{0000-0001-9507-9708}}
\email{shiyu@hhtc.edu.cn}
\affiliation{Department of Physics, Huaihua University, Huaihua, Hunan 418008, China}

\author{Zhoujian Cao\,\orcidlink{0000-0002-1932-7295}}
\email[Contact author: ]{zjcao@bnu.edu.cn}
\affiliation{School of Fundamental Physics and Mathematical Sciences, Hangzhou Institute for Advanced Study, UCAS, Hangzhou 310024, China}
\affiliation{Department of Astronomy, Beijing Normal University, Beijing 100875, China}
\affiliation{Institute for Frontiers in Astronomy and Astrophysics, Beijing Normal University, Beijing 102206, China}

\begin{abstract}
Gravitational wave observations of eccentric extreme-mass-ratio inspirals (EMRIs) around supermassive black holes offer a direct probe of strong-field spacetimes and gravity theories. Real galactic centers, however, are not vacuum, and a surrounding cluster of stellar-mass black holes can perturb the orbit and alter the emitted waveform. Including radiation reaction and the differential gravitational pull of the cluster between the two black holes on a fixed Kerr background, we compute multimode waveforms and find that outer individual black holes still shift pericenter timing and accumulate waveform deviations from vacuum---even though the EMRI orbit encloses a far emptier region than pulsar orbits and typically contains no other black holes. When all cluster black holes stay outside the orbit, the tidal forces changing with their motion slightly alter each radial period; at fixed semi-latus rectum, raising the eccentricity from 0.2 to 0.9 increases the magnitude of the waveform difference induced by the cluster by over a factor of 60 compared with the orbit at low eccentricity. If a black hole occasionally flies past near apocenter, the brief encounter leaves a lasting change in subsequent periods, causing later bursts to drift further apart even after it departs and driving the waveform deviation above 20\% within a month. Convergence tests of the orbital integration, radiation reaction, and waveform calculation confirm that even weak distant shifts lie well above numerical error and are genuine gravitational effects rather than numerical artifacts. Even in such sparse strong-field regions, tidal perturbations and accumulation after a flyby from outer individual black holes cannot be neglected or replaced by a smooth mean density.
\end{abstract}
\maketitle
\vspace{-\baselineskip}

\section{Introduction}
\label{sec:intro}

Precisely mapping the strong-field spacetime around massive black holes with extreme-mass-ratio inspirals (EMRIs) is a core science goal of space-based gravitational wave missions such as LISA, TianQin, and Taiji~\cite{Babak2017,LISA2017,LISA2024,TianQin:2015yph,TaijiScientific:2021qgx,Ruan2020}. For an eccentric EMRI, gravitational wave emission is concentrated in brief bursts at each pericenter passage~\cite{Rubbo2006,BerryGair2013}: the spacing between successive bursts directly tracks the radial period, while the waveform itself encodes the emission direction and amplitude of each passage. Real galactic centers, however, are not vacuum. Stellar orbits, gravitational redshift, precession, radio astrometry, and imaging on horizon scales in the Galactic Center constrain the gravitational field of Sgr~A$^*$ and its surrounding extended mass across multiple scales~\cite{Ghez2008,Gillessen2009,GRAVITY2022Mass,GRAVITY2024Extended,GRAVITY2018Redshift,GRAVITY2020Precession,GRAVITY2021,ReidBrunthaler2004,EHTSgrA2022I,EHTSgrA2022VI}, while mass segregation theory and X-ray observations further suggest that a dense cluster of stellar-mass black holes may reside around the central black hole~\cite{Freitag2006,AlexanderHopman2009,Hailey2018,Mori2021}.

How astrophysical environments affect strong-field orbits and gravitational wave signals has been studied from several perspectives, including environmental dephasing~\cite{Barausse2014,Cardoso2022,Zwick:2024yzh}, tidally driven resonances~\cite{Bonga2019Tidal,Gupta2021Tidal,Silva2025Tidal}, external metric perturbations~\cite{Cocco2026Tidal}, and gravitational scattering by individual bodies in galactic centers~\cite{Merritt2010,AmaroSeoane2012,Bordoni2025Granular}. Recent work has used variations in arrival times of eccentric gravitational wave bursts to track perturbations from a single third body, incorporating relativistic pericenter precession~\cite{Romero-Shaw:2022ppk,Saini:2025ncj}. Meanwhile, in Galactic Center pulsar timing~\cite{HuWangShaoTiming2026,HuShaoIMBH2026}, Hu and Shao showed that granular perturbations from stellar-mass black holes near apocenter disturb subsequent pericenter passages and can prevent a timing solution connected in phase across orbits~\cite{HuShao2026}, while studies of the star S2 have examined the differences between granular mass distributions and smooth potentials~\cite{Bordoni2025Granular}.

When the problem is extended to the full gravitational radiation of a strong-field eccentric EMRI, however, the situation changes. Compared with outer pulsars in the Galactic Center, a strong-field EMRI orbits tens of times deeper in the central gravitational potential; the mean mass enclosed inside its orbit is often well below that of a single stellar-mass black hole, leaving the interior devoid of other black holes most of the time. In such a sparse strong-field region, when the binary is surrounded not by a single third body but by a cluster of moving black holes, the cluster's differential gravitational pull between the two black holes generates tidal forces that vary with the members' motion. How strongly do these tides affect multiorbit radiation, and how does their impact scale with eccentricity? If an individual member occasionally flies past near apocenter, how large a multimode waveform deviation accumulates across subsequent pericenter bursts after it departs? And in both regimes, does the commonly used approximation of a spherically symmetric mean density remain valid?

Here, we adopt the same stellar-mass black hole cluster distribution used in the Galactic Center pulsar timing study~\cite{HuShao2026} and evolve eccentric, inclined EMRIs with radiation reaction averaged over orbits on a fixed Kerr background. Including the differential gravitational pull of the cluster between the central and secondary black holes, we directly compute all 77 spherical harmonic modes ($2\le\ell\le 8$) of the gravitational waveform from the perturbed worldline, using both the vacuum inspiral and a smooth model of equal total mass as references. We quantitatively examine how the distant tidal response grows with eccentricity, how timing and waveform deviations accumulate orbit by orbit after an apocenter flyby, and how granular realizations differ from the expectation of a smooth mean density. Convergence tests of the orbital integration, radiation reaction, and waveform calculation confirm that even weak distant shifts lie well above numerical error and represent genuine gravitational effects rather than numerical artifacts.

\section{From Cluster Gravity to Pericenter Timing}
\label{sec:model}
\subsection{Differential Gravitational Pull of the Cluster}

We take a central Kerr black hole of mass $M=4.3\times10^6M_\odot$ and spin $\chi=0.6$, with length and time units $r_g=GM/c^2$ and $t_g=GM/c^3\simeq21.18\,\mathrm s$, respectively. The spinless secondary black hole has mass ratio $\eta=\mu/M=10^{-5}$. The fiducial orbit starts with semi-latus rectum $p=12$, eccentricity $e=0.8$, and inclination parameter $x=\operatorname{sgn}(L_z)\sin\theta_{\min}=0.85$, spanning radii from $6.67r_g$ to $60r_g$. All models start from the same initial position and velocity, where the secondary simultaneously lies at pericenter and minimum polar angle ($\theta=\theta_{\min}$) with $\phi=0$.

\begin{figure}[!htbp]
	\centering
	\includegraphics[width=.50\linewidth]{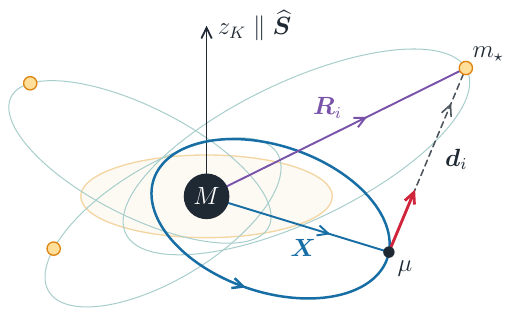}
	\caption{Schematic geometry of the cluster gravity (not to scale). With the central Kerr black hole $M$ at the origin, $\bm X$ and $\bm R_i$ point to the secondary black hole $\mu$ and the $i$th cluster member, respectively. The red arrow along $\bm d_i=\bm R_i-\bm X$ indicates the direct gravitational pull of that member on the secondary, and the $z_K$ axis aligns with the central black hole's spin.}
	\label{fig:geometry}
\end{figure}

As shown in Fig.~\ref{fig:geometry}, the positions of the secondary black hole and the $i$th cluster member are denoted by $\bm X$ and $\bm R_i$, at distances $r$ and $R_i$ from the center. Each cluster realization consists of $N$ independently moving black holes of equal mass $m_\star=M_{\rm cl}/N$; we neglect mutual interactions among members, back-reaction of the secondary on the cluster, and gravitational radiation from the cluster itself. Following Refs.~\cite{HuShao2026,CuspCode}, the semimajor axes $a_\star$ are distributed uniformly in $(0,a_{\max})$, the eccentricity probability density is $2e_\star/e_{\max}^2$, the mean anomalies are uniform, and the orbital orientations are isotropic.

We set the total cluster mass to $M_{\rm cl}=10^4M_\odot$, with $a_{\max}=4.57\times10^5r_g$ and $e_{\max}=0.9$. We independently draw 200 base realizations of 1000 members each to quantify how often members approach the orbit. From these, we preselect 16 realizations and take both the first 200 members ($m_\star=50M_\odot$) and all 1000 members ($m_\star=10M_\odot$), forming 16 paired (32 total) cases spanning four days. Runs spanning thirty days are used solely to analyze the evolution following an individual close flyby, not to estimate encounter rates. Details of the sampling groups and independent controls are given in Sec.~\ref{app:geometry} of the \hyperlink{supplement.0}{Supplemental Material}.

Taking the spherically symmetric average of this distribution yields the smooth model S, while removing the cluster gravity yields the vacuum model V. For $0<r\le a_{\max}(1-e_{\max})$, the probability that a single member lies within radius $r$ is $r/a_{\max}$, giving a mean enclosed mass $\overline M(<r)=M_{\rm cl}r/a_{\max}$ (Supplemental Material, Sec.~\ref{app:geometry}); inside the fiducial apocenter of $60r_g$, the mean enclosed mass is only $1.31M_\odot$, well below the mass of a single member. Defining $\bm d_i=\bm R_i-\bm X$ and $d_i=|\bm d_i|$, the direct accelerations experienced by the secondary in the granular cluster, smooth model, and vacuum are
\begin{align}
	\bm a_D(t,\bm X)
	&=Gm_\star\sum_i\frac{\bm d_i(t)}{d_i(t)^3},\nonumber\\
	\bm a_S(\bm X)
	&=-\frac{G\overline M(<r)}{r^3}\bm X
	=-\frac{GM_{\rm cl}}{a_{\max}}\frac{\bm X}{r^2},
	\qquad \bm a_V=0 .
	\label{eq:accelerations}
\end{align}
Because the total cluster mass is only $0.23\%$ of the central black hole mass, we hold the Kerr background and gravitational wave propagation fixed, solving neither for the motion of the central black hole nor for the cluster's modification of the background spacetime. Fixing the Kerr background effectively pins the central black hole to the origin; inserting $\bm a_D$ from Eq.~\eqref{eq:accelerations} directly into the equations of motion would miscount the uniform pull that accelerates both black holes together as an external force on their relative orbit. Subtracting the acceleration of the central black hole $\bm a_D(t,\bm 0)$, the differential gravitational acceleration driving the relative motion is
\begin{equation}
	\bm a_{\rm T}(t,\bm X)=\bm a_D(t,\bm X)-\bm a_D(t,\bm 0)
	=Gm_\star\sum_i\left(\frac{\bm d_i}{d_i^3}-\frac{\bm R_i}{R_i^3}\right).
	\label{eq:differential}
\end{equation}
We evaluate the full expression~\eqref{eq:differential} at every instant along the perturbed orbit, without distance cutoffs or artificial gravitational smoothing at close separations. Writing the unit vector toward each member as $\bm n_i=\bm R_i/R_i$, when all members lie far outside the orbit ($R_i\gg r$), the uniform $R_i^{-2}$ pull cancels and Eq.~\eqref{eq:differential} reduces to the $R_i^{-3}$ tidal form:
\begin{align}
	\bm a_{\rm T}(t,\bm X)&=\mathsf T(t)\bm X+
	O\!\left(\sum_i\frac{Gm_\star r^2}{R_i^4}\right),\nonumber\\
	\mathsf T(t)&=\sum_i\frac{Gm_\star}{R_i^3}
	\left(3\bm n_i\bm n_i^{\mathsf T}-\mathsf 1\right).
	\label{eq:tide}
\end{align}
Conversely, when a member flies closely past the secondary ($d_i\ll R_i$), its gravitational pull on the central black hole is smaller than that on the secondary by a factor of $(d_i/R_i)^2$; the distant expansion breaks down and the full Eq.~\eqref{eq:differential} must be used.

Below, our primary model T uses Eq.~\eqref{eq:differential} with members following Keplerian orbits, and we use D to denote the granular models in general. Note that the smooth model S cannot simply be viewed as the statistical average of Eq.~\eqref{eq:differential}: although S gives zero acceleration at the origin by spherical symmetry, the distribution of semimajor axes has no inner cutoff, so a single member's acceleration diverges as $1/R^2$ toward the origin ($\int_0\mathrm dR/R^2$ does not converge). When all members remain outside the orbit, the shell theorem also implies that the interior force averaged over orientations vanishes, whereas S still places a finite mean mass $\overline M(<r)$ inside the orbit. Comparing D with S therefore tests the bias introduced by describing an individual cluster realization with the ensemble mean density.

\subsection{Radial Period and Gravitational Wave Bursts}

Setting $G=c=M=1$, we denote the dimensionless Boyer--Lindquist (BL) time by $t=t_{\rm BL}/t_g$. Letting $\bm I=(E,L_z,\mathcal Q_{\rm C})$ denote the specific energy, specific axial angular momentum, and Carter constant of the osculating geodesic, and $\bm\psi$ the angle variables that advance uniformly in BL time along that geodesic, the evolution in each model obeys~\cite{Gair2011,Mino2003,Sago2006,Isoyama2019}
\begin{align}
	\dot{\bm I}&=\bm{\mathcal R}(\bm I)+\dot{\bm I}_{\rm env},\nonumber\\
	\dot{\bm\psi}&=\bm\Omega(\bm I)+\dot{\bm\psi}_{\rm env}.
	\label{eq:prd-guiding}
\end{align}
Here, the radiation-reaction rates $\bm{\mathcal R}$ averaged over orbits include fluxes both at infinity and down the horizon, evaluated on each model's instantaneous osculating geodesic, and the orbital frequencies $\bm\Omega=\bm\Upsilon/\Gamma$ are given by the frequencies $\bm\Upsilon$ in Mino time and the average conversion factor $\Gamma$ to coordinate time. We retain the instantaneous external force and directly compute the secondary's actual velocity and higher time derivatives from the full equations of motion. Computational details for the geodesic frequencies, radiation fluxes, and point-particle source are given in Sec.~\ref{app:paired-method} of the Supplemental Material~\cite{SupplementalMaterial}.
The main text and the Supplemental Material share a single reference list.

Let $t_j^X$ be the $j$th pericenter passage time in model $X$, defined as the $j$th upward zero crossing of the radial velocity, with the shared initial event at $t_0^X=0$. Relative to a reference model $B$, the $j$th radial period shift and the cumulative timing shift at the $n$th passage are defined as
\begin{align}
	\delta P_j^X &=(t_j^X-t_{j-1}^X)-(t_j^B-t_{j-1}^B),\nonumber\\
	\Delta t_n^X&=t_n^X-t_n^B=\sum_{j=1}^n\delta P_j^X.
	\label{eq:timing}
\end{align}
Positive values correspond to delayed pericenter passages. Even after the period shift $\delta P_j$ over a single orbit stops growing, subsequent passages continue to drift apart orbit by orbit as long as $\delta P_j$ keeps the same sign. If a gravitational wave burst mainly undergoes a small time shift $\delta u$, the waveform difference at fixed retarded time $u$ is approximately
\begin{equation}
	H_B(u-\delta u)-H_B(u)\simeq -\delta u\,\partial_u H_B(u).
	\label{eq:packet-clock}
\end{equation}
The steepest parts of the burst are most sensitive to time shifts; however, because the emitted waveform also depends on the emission direction and propagation history, $\delta u$ cannot be directly equated with the orbital timing shift $\Delta t_j$ (Supplemental Material, Sec.~\ref{app:timing}).

We construct the point-particle source along the actual worldline to solve the Teukolsky equation---exploiting the equation's linearity to propagate the difference between two sources directly into the waveform difference---and compare the normalized complex strain $H_{\ell m}=(D_{\rm obs}/r_g)h_{\ell m}$ at infinity. Defining $\|f\|_I^2=\int_I |f|^2\,\mathrm d(u/t_g)$ over an interval $I$ of retarded time, the orthonormality of spin-weighted spherical harmonics gives the relative waveform deviation
\begin{equation}
	\left(Q_{A|B}^{(\ell\leq L)}\right)^2 =
	\frac{\displaystyle\sum_{\ell=2}^{L}\sum_{m=-\ell}^{\ell}
		\|H^A_{\ell m}-H^B_{\ell m}\|_I^2}
	{\displaystyle\sum_{\ell=2}^{L}\sum_{m=-\ell}^{\ell}
		\|H^B_{\ell m}\|_I^2}.
	\label{eq:mode-norm}
\end{equation}
Except in comparisons using a single mode, we take $L=8$ throughout the main text (covering all 77 modes with $2\leq\ell\leq8$) and drop the superscript; those comparisons use only $(2,+2)$, distinct from $L=2$ which includes all five $\ell=2$ modes. All models share the same time origin without time, phase, or amplitude alignment. We define the ratio of granular to smooth waveform deviations as
\begin{equation}
	\mathcal A=\frac{Q_{D|V}}{Q_{S|V}}=\frac{\|H_D-H_V\|}{\|H_S-H_V\|}.
	\label{eq:amplification}
\end{equation}
Below, $\Delta H_{A|B}=H_A-H_B$ denotes the waveform difference at fixed retarded time, and the norms on the right-hand side of Eq.~\eqref{eq:amplification} include the same mode sum; $\mathcal A>1$ indicates a larger waveform deviation from the granular cluster than from the smooth model of equal total mass. Orbital diagnostics begin at $t_{\rm BL}=0$ and waveform integrals begin at $u_0=800t_g$, both spanning the same duration $\mathcal T$ (four days and thirty days in the main text). All wave evolutions start from zero initial data with the particle source turned on smoothly over the first $200t_g$.

\section{Tidal Response in a Sparse Interior and Apocenter Flybys}
\label{sec:exterior}
\subsection{Tidal Response When the Interior Is Empty}

The fiducial orbit has apocenter radius $r_{\rm a}=60r_g$. For $N=200$ and $1000$, the expected number of cluster members inside that radius at any instant, $N r_{\rm a}/a_{\max}$, is only $0.026$ and $0.131$, respectively. To distinguish members entering the interior of the orbit from those passing near the secondary black hole, we define
\begin{equation}
	R_{\min}=\min_{i,\,0\le t_{\rm BL}\le\mathcal T}R_i(t),
	\qquad d_{\min,D}=\min_{i,\,0\le t_{\rm BL}\le\mathcal T}|\bm R_i(t)-\bm X_D(t)|.
	\label{eq:radii}
\end{equation}
Here $R_{\min}$ is the closest distance of any member to the central black hole during the evolution, and $d_{\min,D}$ is the closest distance to the moving secondary black hole. Over a window of four days, $190/200$ realizations for $N=200$ and $134/200$ for $N=1000$ maintain $R_{\min}>r_{\rm a}$, so all members remain outside the orbit (referred to below as exterior configurations).

\begin{figure}[!htbp]
	\centering
	\includegraphics[width=.96\linewidth]{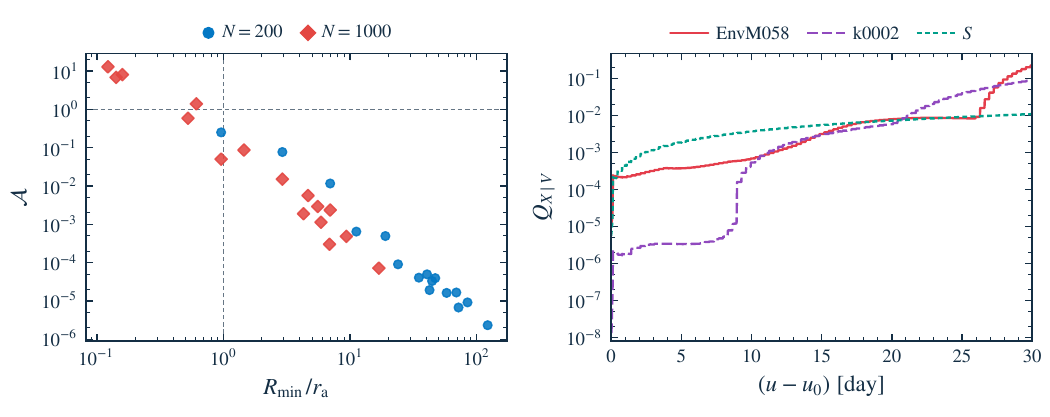}
	\caption{\label{fig:sorting}Waveform deviations across all 77 modes from vacuum (V) induced by granular (T) and smooth (S) clusters. Left: comparison over four days on the fiducial orbit, where each of the 16 base realizations contributes one point at $N=200$ and one at $N=1000$; dashed lines mark the apocenter radius $r_{\rm a}=60r_g$ and the boundary $Q_{D|V}=Q_{S|V}$ ($\mathcal A=1$). Right: cumulative deviations over thirty days from $u_0$ for two realizations with $N=200$ and the smooth model, where $X$ denotes T or S.}
\end{figure}

Among these 32 configurations spanning four days, all 25 exterior configurations (15 at $N=200$ and 10 at $N=1000$) fall below the $Q_{D|V}=Q_{S|V}$ line, with the granular cluster producing at most $8.7\%$ of the waveform deviation of the smooth model S (Fig.~\ref{fig:sorting}, left). The reason is straightforward: the smooth model still places a mean enclosed mass $\overline M(<60r_g)=1.31M_\odot$ inside the empty interior, generating $Q_{S|V}=1.49\times10^{-3}$ in four days, whereas the actual empty interior feels only the much weaker differential gravity of outer members in Eq.~\eqref{eq:differential}. Refining the source quadrature and wave propagation grids leaves all 25 configurations below the smooth model (Supplemental Material, Sec.~\ref{app:mode-test}).

To verify that these weak pericenter shifts originate from outer tidal forces, we compute the first-order dynamical response along the vacuum inspiral, estimating each period shift $\delta P_j$ first with the tidal term frozen at its initial value $\mathsf T(0)\bm X$ and then with $\mathsf T(t)\bm X$ updated as the members move [Eq.~\eqref{eq:tide}], while retaining the secondary's own orbital precession in both cases. Accounting for the changing tidal direction and amplitude driven by member motion improves the estimate for all 25 configurations: the median ratio of the summed absolute errors to the summed absolute period shifts from full numerical integration drops from $47\%$ to $5.7\%$, and falls to $2.1\%$ when all members stay beyond ten apocenter radii. The waveform imprint of an exterior cluster therefore traces directly to the tidal perturbations varying with member motion across orbital phases (Supplemental Material, Sec.~\ref{app:response}).

\subsection{Period Shifts After an Apocenter Flyby}
\label{sec:strong}

On an eccentric orbit, the secondary black hole spends the longest time and moves slowest near apocenter; if a cluster member happens to cross this region and fly closely past the secondary, the waveform deviation from the granular cluster quickly overtakes the smooth model S. In evolutions spanning thirty days at $N=200$, both \texttt{EnvM058} and an independent realization \texttt{k0002} stay well below S during the first four days, yet by day thirty their deviations across all 77 modes climb to $22.2\%$ and $8.84\%$, far exceeding the smooth model's $1.08\%$ (Fig.~\ref{fig:sorting}, right).

\begin{figure}[!htbp]
	\centering
	\includegraphics[width=.88\linewidth]{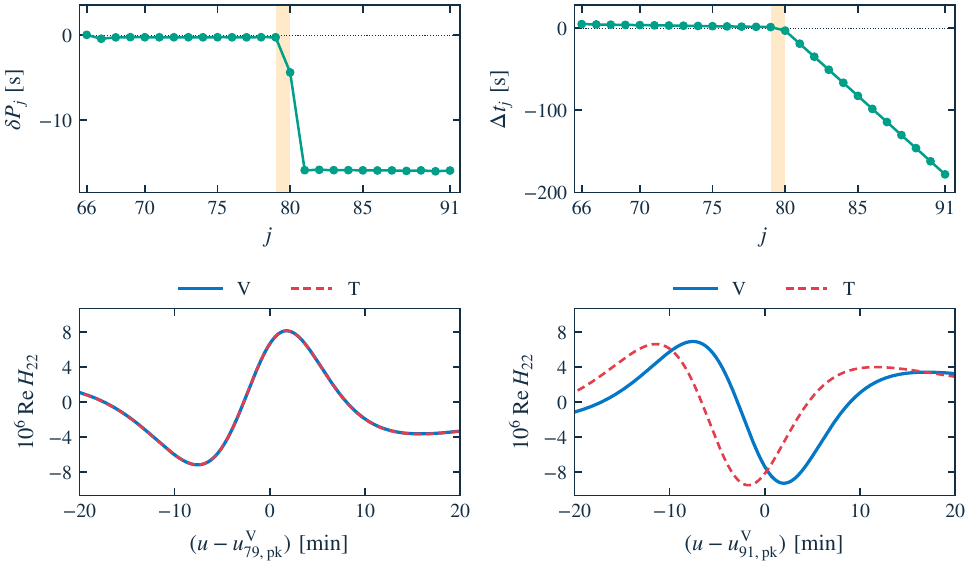}
	\caption{\label{fig:clock}Pericenter timing shifts and burst separation triggered by an apocenter flyby (\texttt{EnvM058}, model T relative to vacuum V). Top: period shift per orbit and cumulative timing shift, with shading marking the passage interval of member 178. Bottom: $(2,+2)$ bursts from the same calculation of all 77 modes at pericenter passages 79 and 91, plotted relative to the $|H_{22}|$ peak time of the corresponding vacuum burst without time or phase alignment.}
\end{figure}

This large monthly deviation does not arise all at once during the flyby, but accumulates orbit by orbit from the lasting period shift left behind (Fig.~\ref{fig:clock}). In \texttt{EnvM058}, member 178 passes within $0.80r_g$ of the secondary near apocenter around day 26, advancing passage 80 by $2.96\,\mathrm s$. Even after the member departs, each of the next 11 orbits remains shorter by roughly $16\,\mathrm s$, adding another $175\,\mathrm s$ of advance. By passage 91, the cumulative timing shift reaches $-178\,\mathrm s$, completely separating the originally overlapping vacuum and perturbed bursts.

A close flyby also shifts the dominant source of modeling error. Because the interaction depends strongly on the local separation at closest approach, the small displacement accumulated by the secondary relative to the vacuum orbit beforehand (already $37\%$ of the separation from member 178 at the flyby in \texttt{EnvM058}) breaks the first-order linear approximation along the vacuum orbit, causing the first-order estimate to overpredict the advance at passage 91 as $231\,\mathrm s$. By contrast, the acceleration of the central black hole becomes secondary: omitting its subtraction still leaves an advance of $173\,\mathrm s$ at passage 91. In the distant realization \texttt{EnvM106} (minimum separation around $2400r_g$), the hierarchy reverses: subtracting the central black hole's acceleration suppresses the shift at passage 91 by nearly three orders of magnitude, from a delay of $15.45\,\mathrm{ms}$ to an advance of about $39\,\mu\mathrm s$.

Because the energy exchange is highly sensitive to the relative geometry at encounter, the trajectory model of the passing member also directly alters the outcome. Keeping the initial position and velocity of member 178 in \texttt{EnvM058} and member 32 in \texttt{k0002} unchanged, replacing only their Keplerian trajectories with Kerr geodesics reverses the sign of the timing shift at passage 91 in both cases, while the monthly waveform deviations remain $10.5\%$ and $20.5\%$, still well above the smooth model (Supplemental Material, Secs.~\ref{app:encounter} and~\ref{app:mode-test}).

\section{Orbital Response to Distant Tides and Multimode Waveforms}
\label{sec:weak}

\subsection{Pericenter Shifts When All Members Remain Distant}

To isolate pure far-field tides without relying on close flybys, we take the same 16 base realizations at $N=200$ and fixed semi-latus rectum $p=20$, raising the eccentricity $e$ from $0.2$ to $0.9$ so that the apocenter radius expands from $25r_g$ to $200r_g$, and compare each orbit with its own vacuum inspiral. To exclude members near the apocenter sphere, we select the 10 base realizations that satisfy $R_{\min}>2000r_g$ (beyond ten times the larger apocenter radius) throughout four days to test far-field tidal scaling.

Even in the sparsest realization \texttt{EnvM136}, every member stays farther than $7324r_g$ from the central black hole over all four days. After subtracting the acceleration of the central black hole, the orbit at $e=0.2$ still arrives $0.27\,\mu\mathrm s$ early at passage 23. Although the orbit at $e=0.9$ passes pericenter only twice in four days, its second passage arrives $55.7\,\mu\mathrm s$ early, and the waveform deviation $Q_{D|V}$ over four days rises from $1.88\times10^{-10}$ to $8.41\times10^{-8}$. This realization yields the smallest deviation at both eccentricities and serves in Sec.~\ref{sec:attribution} to test whether such weak signals remain cleanly above numerical error.

\begin{figure}[!htbp]
	\centering
	\includegraphics[width=.93\linewidth]{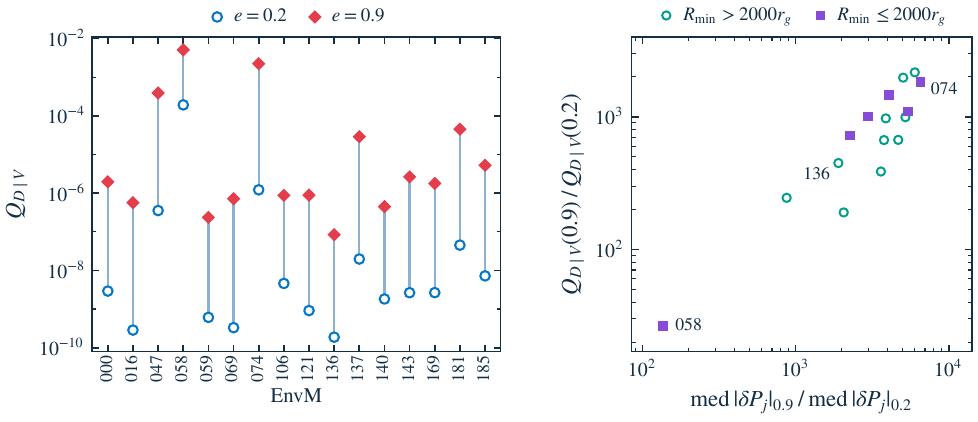}
	\caption{\label{fig:pair}Response across all 77 modes over four days of two orbits with different eccentricities to the same granular cluster ($N=200$, $p=20$, model T). Left: vertical lines connect the relative waveform deviations of each base realization at $e=0.2$ and $e=0.9$. Right: ratios between $e=0.9$ and $e=0.2$ for the period shift per orbit (taken as the median of $|\delta P_j|$ over four days for each realization) and for the waveform deviation. Open circles mark the 10 realizations with $R_{\min}>2000r_g$, and squares mark the remaining 6.}
\end{figure}

\subsection{Competition Between Tidal Amplification and Passage Count}
\label{sec:period-competition}

For members far outside the orbit, the tidal acceleration in Eq.~\eqref{eq:tide} scales linearly with the binary separation $r$; dividing by the central gravitational scale $GM/r^2$, the relative tidal strength of a single member scales as $(m_\star/M)(r/R_i)^3$. At higher eccentricity, the secondary reaches farther into the weaker central field and lingers there longer, experiencing a much stronger relative perturbation from the same cluster motion. Across the 10 distant realizations, the magnitude of the waveform difference over four days grows by more than a factor of 60 relative to the orbit at $e=0.2$ (paired median ratio $213$), and the paired median ratio of $Q_{D|V}$ reaches $668$. After subtracting the central black hole's acceleration, this strong amplification with eccentricity does not require close flybys.

Including the remaining 6 realizations, both the period shift per orbit and the waveform deviation increase in every one of the 16 pairs (Fig.~\ref{fig:pair}). Although the orbit at $e=0.9$ completes only 2 pericenter passages in four days compared with 23 at $e=0.2$, both $|\Delta t_2|$ and the absolute timing shift at the final passage within four days (paired median ratio $366$) are larger at $e=0.9$ in all 16 pairs, showing that the stronger tidal perturbation per orbit outweighs the smaller number of passages. Writing the ratio of relative waveform deviations for the same cluster as
\begin{equation}
	\frac{Q_{D|V}(0.9)}{Q_{D|V}(0.2)}
	=\frac{\|\Delta H_{D|V}(0.9)\|}{\|\Delta H_{D|V}(0.2)\|}
	\frac{\|H_V(0.2)\|}{\|H_V(0.9)\|},
	\label{eq:e-ratio}
\end{equation}
the paired median ratio of the waveform difference magnitude is $271$, while the vacuum waveform norm at $e=0.9$ is $0.319$ times that at $e=0.2$, combining to a relative amplification of about $849$. Large amplification does not imply a large absolute signal: the group median of $Q_{D|V}$ at $e=0.9$ remains $1.87\times10^{-6}$ (values for each realization and convergence checks appear in Supplemental Material, Sec.~\ref{app:weak}).

Stronger perturbations per orbit also do not guarantee monotonic growth over months. Extending the $(p,e)=(20,0.9)$ evolution in the distant realization \texttt{EnvM016} to ninety days shows that the long-term trend depends on subtracting the central black hole's acceleration. Under the direct force model K0 without subtraction, $Q_{D|V}$ climbs across three consecutive windows of thirty days, reaching $2.67$ times its value in the first month by the third month. With the central black hole's acceleration subtracted (model T), half of the 52 orbits shorten and half lengthen; period shifts largely cancel in sign, keeping $Q_{D|V}$ within $(1.15\text{--}1.62)\times10^{-6}$ across the three months, with the third month only about $5\%$ above the first (Supplemental Material, Sec.~\ref{app:long90}, Table~\ref{tab:long-months}).

\subsection{Dependence on Member Number at Fixed Total Mass}

At fixed total cluster mass, increasing the number of members introduces two competing effects: members approach the orbit more often, while each individual member becomes lighter. Returning to the fiducial orbit ($p=12$, $e=0.8$) and sampling along the same vacuum trajectory, the number of realizations with at least one member entering within $100r_g$ of the secondary over four days rises from $21/200$ at $N=200$ to $92/200$ at $N=1000$. If the added members in a given realization stay distant, however, reducing the mass of the previously dominant neighbor by a factor of five lowers the total deviation instead.

Across the 16 paired waveform realizations, raising $N$ fivefold increases $Q_{D|V}$ in 12 pairs and decreases it in 4, with the direction of change unaffected by the wave propagation settings. All four configurations exceeding the smooth model in Fig.~\ref{fig:sorting} come from the $N=1000$ group, indicating that a higher rate of close approaches reshapes the upper tail of the distribution, although 16 pairs are not sufficient to establish a universal growth law with $N$ (Supplemental Material, Sec.~\ref{sec:dependence}).

\subsection{Angular Mode Distribution of the Waveform}
\label{sec:modeimpact}

A pericenter timing shift affects all spherical harmonic modes together, but each mode changes at a different rate and thus responds differently to the same shift [Eq.~\eqref{eq:packet-clock}]. Across the 16 base realizations under the direct force model K0, the differential gravity model T, and the differential gravity model TP with member pericenter precession, 136 configurations spanning four days can be compared directly with the smooth model (Supplemental Material, Sec.~\ref{app:mode-test}). Among them, the median share of the $(2,+2)$ mode in the squared norm of the strain difference is $31.6\%$ for the granular cluster and $31.0\%$ for the smooth model. Because the mode carries nearly the same weight in both environments, most multimode corrections cancel in their ratio [Supplemental Material, Eq.~\eqref{eq:mode-fractions}]: summing all 77 modes increases $Q_{D|V}$ by a median of $4.86\%$, and not a single configuration crosses $\mathcal A=1$.

\begin{table}[!htbp]
	\centering\small
	\caption{\label{tab:modeimpact}Waveform deviations for a single mode and all 77 modes on the same time basis. Each row shares identical settings for the orbit, grid, and frequency band; granular runs use $N=200$ and model T.}
	\begin{tabular*}{.91\linewidth}{@{\extracolsep{\fill}}lccccr@{}}
		\toprule
		Realization or reference & Duration & $(p,e)$ & Metric & $(2,+2)$ & 77 modes \\
		\midrule
		\texttt{EnvM136} & 4 d & $(20,0.2)$ & $Q_{D|V}$ & $1.93\times10^{-10}$ & $1.88\times10^{-10}$ \\
		\texttt{EnvM136} & 4 d & $(20,0.9)$ & $Q_{D|V}$ & $8.16\times10^{-8}$ & $8.41\times10^{-8}$ \\
		\addlinespace[2pt]
		\texttt{EnvM058} & 30 d & $(12,0.8)$ & $Q_{D|V}$ & $21.47\%$ & $22.15\%$ \\
		\texttt{k0002} & 30 d & $(12,0.8)$ & $Q_{D|V}$ & $8.38\%$ & $8.84\%$ \\
		Smooth model S & 30 d & $(12,0.8)$ & $Q_{S|V}$ & $1.02\%$ & $1.08\%$ \\
		\bottomrule
	\end{tabular*}
\end{table}

Multimode summation preserves these quantitative relations in both regimes of weak distant tides and monthly flybys (Table~\ref{tab:modeimpact}). With all 77 modes included, the monthly deviations of the two flyby realizations remain $20.5$ and $8.19$ times that of the smooth model. In the weakest case \texttt{EnvM136}, however, adding the remaining modes slightly lowers $Q_{D|V}$ at $e=0.2$ but slightly raises it at $e=0.9$, reflecting how the relative weights of different multipoles shift with the orbit.

\begin{figure}[!htp]
	\centering
	\includegraphics[width=.28\linewidth]{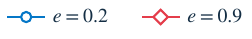}\par
	\subfloat[\label{fig:share-ell}]{\includegraphics[width=.446\linewidth]{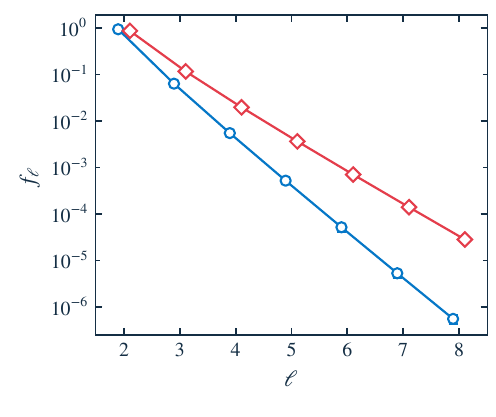}}\hspace{.02\linewidth}%
	\subfloat[\label{fig:shift-ell}]{\includegraphics[width=.446\linewidth]{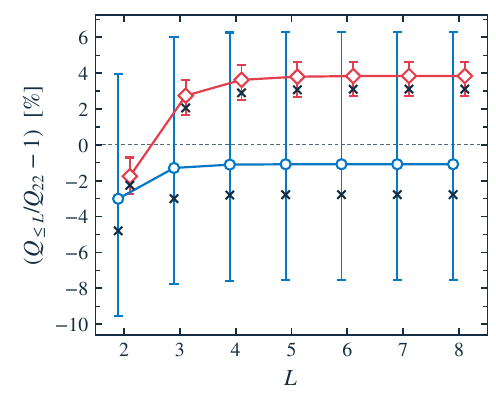}}
	\caption{\label{fig:mode-impact}Angular mode distribution of the waveforms under differential gravity over four days (for the 16 base realizations in Fig.~\ref{fig:pair}). Left: share of each $\ell$ in the squared norm of the strain difference across all 77 modes. Right: $Q_{D|V}$ summed over $\ell\le L$ compared with $(2,+2)$ alone, with crosses marking \texttt{EnvM136}. Dots and vertical bars denote medians and full ranges, offset horizontally for clarity.}
\end{figure}

Higher eccentricity pushes a larger fraction of the strain difference into higher multipoles: across the $p=20$ model T realizations, the median share of $\ell>2$ modes in the squared norm of the strain difference doubles from $6.9\%$ to $14.0\%$ (Fig.~\ref{fig:share-ell}). Even within $\ell=2$, taking $(2,+2)$ alone omits four other modes, and modes with $m<0$ account for $47.7\%$ to $49.6\%$ of the squared norm of the strain difference across all 32 waveforms. The sign of the multimode correction depends on whether $(2,+2)$ carries a larger share of the strain difference or of the vacuum strain: in \texttt{EnvM136} at $e=0.2$, its share is higher in the strain difference than in vacuum, so adding the other modes increases the denominator of Eq.~\eqref{eq:mode-norm} faster and slightly reduces $Q_{D|V}$; at $e=0.9$, the ordering reverses and the correction turns positive (Fig.~\ref{fig:shift-ell}).

Whether using $(2,+2)$ alone or all 77 modes, $Q_{D|V}$ is much larger at $e=0.9$ than at $e=0.2$ in all 16 realizations, with the paired median ratio in Eq.~\eqref{eq:e-ratio} shifting only from $816$ for a single mode to $849$ for 77 modes. The direction of eccentricity amplification does not depend on mode truncation, while the exact factor reflects the relative weights of the multipoles (truncation tests and accuracy for the weakest cases are detailed in Supplemental Material, Secs.~\ref{app:mode-test} and~\ref{app:weak}).

\subsection{Numerical Convergence and Error Verification}
\label{sec:attribution}

In the regime of weak perturbations, a waveform difference driven by an external force must scale linearly with that force and vanish when the force is switched off. For the $(2,+2)$ waveform of \texttt{EnvM106} over four days on the fiducial orbit under model K0, turning off cluster gravity drops the residual norm of the strain difference to $5.10\times10^{-11}$ of its value under the full force; halving the force, doubling the resulting complex difference, and subtracting the difference under the full force leaves a residual of only $0.0035\%$ (Supplemental Material, Fig.~\ref{fig:origin}).

Once the acceleration of the central black hole is subtracted, extremely weak waveform deviations become vulnerable to cancellation error when subtracting two nearly equal waveforms. To eliminate this loss of precision, we construct the difference between the point-particle sources directly along the finite displacement between the perturbed and vacuum worldlines, and use the linearity of the Teukolsky equation to solve directly for the waveform difference (Supplemental Material, Sec.~\ref{app:weak}). Recomputing all fiducial T and TP realizations spanning four days with this method reduces the maximum change in the strain difference between coarse and fine wave propagation grids to $0.110\%$ and $0.159\%$, respectively; for the runs with a close flyby spanning thirty days, the corresponding grid change is below $10^{-5}$ (Supplemental Material, Sec.~\ref{app:mode-test}, Table~\ref{tab:multi}). Even for the weakest case \texttt{EnvM136} at $(p,e)=(20,0.2)$ ($Q_{D|V}=1.88\times10^{-10}$ over four days), tightening the orbital step size and tolerance, source quadrature step, wave propagation grid, and double time integration changes the waveform difference by at most $7.58\times10^{-18}$ of the vacuum strain norm.

Those grid tests share the same radiation-reaction table averaged over orbits; any modal truncation error large enough to shift pericenter times would enter both grids alike. We therefore expand the harmonic sum in the radiation reaction, re-evolve both the vacuum and perturbed orbits of \texttt{EnvM136}, and recompute the waveforms. At $e=0.2$, expanding the sum alters the strain difference by only $2.30\times10^{-19}$ of the original vacuum norm, and raising $e$ from $0.2$ to $0.9$ amplifies $Q_{D|V}$ by about $448$ under both the original and expanded sums (Supplemental Material, Sec.~\ref{app:rr-recheck}, Table~\ref{tab:rr-recheck}). All remaining 15 pairs pass orbital and waveform convergence checks under the original radiation-reaction table; even taking the most conservative ratio across numerical settings for each realization leaves a minimum amplification factor above $26$ across all 16 pairs.

Partitioning the records into windows of one hour tests local numerical stability. Dividing each of the 16 realizations at $p=20$ into 96 windows of one hour at both eccentricities, the grid change across all 3072 windows of the strain difference never exceeds $0.368\%$ of the local strain difference norm. The curvature difference (from the Weyl scalar $\psi_4$, Supplemental Material, Eq.~\eqref{eq:method-causal}), which weights higher frequencies more heavily, behaves differently: among the 1536 windows of one hour at $e=0.9$, 581 fall in quiet intervals far from pericenter where the grid change reaches or exceeds the local norm of the curvature difference, so curvature variations in those quiet intervals cannot be individually resolved. Summed over each realization, however, those 581 quiet windows contribute less than $8.86\times10^{-11}$ of the total squared norm of the curvature difference over four days and do not affect the overall waveform results (Supplemental Material, Sec.~\ref{app:weak}).

\section{Discussion and Conclusion}
\label{sec:conclusion}

Adopting the same stellar-mass black hole cluster distribution used in Galactic Center pulsar timing~\cite{HuShao2026} ($M_{\rm cl}=10^4M_\odot$, $a_{\max}=4.57\times10^5r_g$), we evolved eccentric, inclined EMRIs on a fixed Kerr background with radiation reaction averaged over orbits and the differential cluster gravity of Eq.~\eqref{eq:differential}, computing all 77 spherical harmonic modes ($2\le\ell\le 8$) of the waveform. Even though the strong-field interior is almost always empty---the mean mass enclosed within the $60r_g$ apocenter of the fiducial orbit is only $1.31M_\odot$---outer individual black holes still alter pericenter timing and waveforms through two mechanisms. When all members stay outside the orbit, tidal forces varying with their motion slightly shift each radial period, and the relative tidal strength $(m_\star/M)(r/R_i)^3$ grows rapidly with eccentricity: at fixed $p=20$, raising $e$ from $0.2$ to $0.9$ amplifies the waveform difference magnitude by more than a factor of 60 relative to the orbit at $e=0.2$ even when every member remains beyond $2000r_g$ for all four days. When a member occasionally flies past near apocenter, the brief interaction leaves a lasting period shift that accumulates over subsequent orbits after it departs, driving the deviation across all 77 modes above $20\%$ within a month. In these two regimes, a spherically symmetric smooth mean density errs in opposite directions: when all members are exterior, granular deviations reach at most $8.7\%$ of the smooth model, whereas after an apocenter flyby they reach $22.2\%$ against $1.08\%$ for the smooth model.

These mechanisms bear directly on EMRI signal analysis for space-based gravitational wave detectors. Much as flybys of individual black holes break phase connection across orbits in Galactic Center pulsar timing~\cite{HuShao2026}, a strong-field eccentric EMRI emits more than ninety brief pericenter bursts within a month despite orbiting a far emptier interior, so any persistent period shift rapidly builds into a clear burst separation. At the same time, both the size and sign of the timing shift left by a single flyby depend sharply on the relative trajectories at encounter: replacing only the passing member's Keplerian orbit with a Kerr geodesic reverses the sign of the monthly shift. Perturbations from a granular cluster therefore cannot be accurately captured by static smooth templates or subtracted in advance; future EMRI analyses will need to accommodate period jumps across orbits or stochastic tidal drifts. Nevertheless, pericenter timing shifts in a single waveform segment alone cannot uniquely distinguish individual black holes from other environmental effects such as accretion disk drag, dark matter spikes, or ultralight scalar fields (Supplemental Material, Sec.~\ref{app:comparative-models}).

Numerically, solving directly for the finite difference between point-particle sources keeps the maximum grid change in the strain difference to $0.110\%$ and $0.159\%$ across all fiducial T and TP runs spanning four days, below $10^{-5}$ for close flybys spanning thirty days, and at the $10^{-5}$ level for the $p=20$ far-field tidal runs, confirming that both far-field amplification and accumulation after a flyby lie well above numerical error (weak evolutions spanning ninety days and radiation-reaction truncation checks appear in Supplemental Material, Secs.~\ref{app:weak} and~\ref{app:limits}). Our model retains several physical and observational simplifications: it uses a fixed Kerr background, Newtonian differential gravity, prescribed member trajectories, and nonresonant radiation reaction averaged over orbits, omitting mutual back-reaction between the binary and cluster members, mutual interactions among members, transient resonances, conservative self-force, and cluster perturbations to the background spacetime; our metric $Q_{A|B}$ is evaluated on a shared time basis without time or phase alignment and without detector noise. Combining self-consistent relativistic multibody dynamics with noisy detector response analyses will be needed to assess the detectability of granular black holes in galactic centers.

\section*{Acknowledgments}
This work is supported by the National Natural Science Foundation of China (Grants No. 12547143, No. 12475049, and No. 12305063) and the National Key R\&D Program of China (Grants No. 2021YFC2203001).

\linespread{0.975}\selectfont
\newcommand{\SupplementOnlyRefs}[1]{%
  #1{%
    GSLManual, Pandas312, McKinney2010, NumPy2020, Matplotlib2007, EinsteinPy,
    SymPy2017, Schmidt2002, DrascoHughes2004, FujitaHikida2009, KerrGeoPy,
    pybhpt, FlanaganHinderer2012, Nasipak2026, Warburton:2021kwk,
    DrascoHughes2006, FujitaHikidaTagoshi2009, BHPToolkit, JAX, SciPy2020,
    Teukolsky1973, Sundararajan2007, Sundararajan2008, Cardoso:2021wlq,
    Dyson2025, Ripley2022, Vaswani2026, ManoSuzukiTakasugi1996,
    FujitaTagoshi2004, TeukolskyPress1974, TeukEvolution, Zhu:2023mzv,
    Julia2017, FastGaussQuadrature, ClopperPearson1934, BarackCutler2004,
    ChuaGair2015, Chua2021, Katz2021, Hughes2021, Nasipak2024, Khalvati:2024tzz,
    Barausse:2007dy, Yunes2011, Kocsis2011, Derdzinski:2018qzv,
    Derdzinski:2020wlw, Speri:2022upm, Duque:2024mfw, Pan:2021ksp, Pan:2021oob,
    Derdzinski:2022ltb, Macedo:2013qea, Eda2013, Eda:2014kra,
    Hannuksela:2019vip, Coogan2022, Kavanagh2020, Kavanagh:2024lgq,
    Speeney:2022ryg, Karydas:2024fcn, Ferreira:2017pth, Becker:2022wlo, Cole2023%
  }%
}
\SupplementOnlyRefs{\nocite}
\bibliography{references}

\begin{thebibliography}{107}%
\makeatletter
\providecommand \@ifxundefined [1]{%
 \@ifx{#1\undefined}
}%
\providecommand \@ifnum [1]{%
 \ifnum #1\expandafter \@firstoftwo
 \else \expandafter \@secondoftwo
 \fi
}%
\providecommand \@ifx [1]{%
 \ifx #1\expandafter \@firstoftwo
 \else \expandafter \@secondoftwo
 \fi
}%
\providecommand \natexlab [1]{#1}%
\providecommand \enquote  [1]{``#1''}%
\providecommand \bibnamefont  [1]{#1}%
\providecommand \bibfnamefont [1]{#1}%
\providecommand \citenamefont [1]{#1}%
\providecommand \href@noop [0]{\@secondoftwo}%
\providecommand \href [0]{\begingroup \@sanitize@url \@href}%
\providecommand \@href[1]{\@@startlink{#1}\@@href}%
\providecommand \@@href[1]{\endgroup#1\@@endlink}%
\providecommand \@sanitize@url [0]{\catcode `\\12\catcode `\$12\catcode
  `\&12\catcode `\#12\catcode `\^12\catcode `\_12\catcode `\%12\relax}%
\providecommand \@@startlink[1]{}%
\providecommand \@@endlink[0]{}%
\providecommand \url  [0]{\begingroup\@sanitize@url \@url }%
\providecommand \@url [1]{\endgroup\@href {#1}{\urlprefix }}%
\providecommand \urlprefix  [0]{URL }%
\providecommand \Eprint [0]{\href }%
\providecommand \doibase [0]{https://doi.org/}%
\providecommand \selectlanguage [0]{\@gobble}%
\providecommand \bibinfo  [0]{\@secondoftwo}%
\providecommand \bibfield  [0]{\@secondoftwo}%
\providecommand \translation [1]{[#1]}%
\providecommand \BibitemOpen [0]{}%
\providecommand \bibitemStop [0]{}%
\providecommand \bibitemNoStop [0]{.\EOS\space}%
\providecommand \EOS [0]{\spacefactor3000\relax}%
\providecommand \BibitemShut  [1]{\csname bibitem#1\endcsname}%
\let\auto@bib@innerbib\@empty
\bibitem [{\citenamefont {Babak}\ \emph {et~al.}(2017)\citenamefont {Babak},
  \citenamefont {Gair}, \citenamefont {Sesana}, \citenamefont {Barausse},
  \citenamefont {Sopuerta}, \citenamefont {Berry}, \citenamefont {Berti},
  \citenamefont {Amaro-Seoane}, \citenamefont {Petiteau},\ and\ \citenamefont
  {Klein}}]{Babak2017}%
  \BibitemOpen
  \bibfield  {author} {\bibinfo {author} {\bibfnamefont {S.}~\bibnamefont
  {Babak}}, \bibinfo {author} {\bibfnamefont {J.}~\bibnamefont {Gair}},
  \bibinfo {author} {\bibfnamefont {A.}~\bibnamefont {Sesana}}, \bibinfo
  {author} {\bibfnamefont {E.}~\bibnamefont {Barausse}}, \bibinfo {author}
  {\bibfnamefont {C.~F.}\ \bibnamefont {Sopuerta}}, \bibinfo {author}
  {\bibfnamefont {C.~P.~L.}\ \bibnamefont {Berry}}, \bibinfo {author}
  {\bibfnamefont {E.}~\bibnamefont {Berti}}, \bibinfo {author} {\bibfnamefont
  {P.}~\bibnamefont {Amaro-Seoane}}, \bibinfo {author} {\bibfnamefont
  {A.}~\bibnamefont {Petiteau}},\ and\ \bibinfo {author} {\bibfnamefont
  {A.}~\bibnamefont {Klein}},\ }\bibfield  {title} {\bibinfo {title} {Science
  with the space-based interferometer {LISA}. {V}. {E}xtreme mass-ratio
  inspirals},\ }\href {https://doi.org/10.1103/PhysRevD.95.103012} {\bibfield
  {journal} {\bibinfo  {journal} {Physical Review D}\ }\textbf {\bibinfo
  {volume} {95}},\ \bibinfo {pages} {103012} (\bibinfo {year} {2017})},\
  \Eprint {https://arxiv.org/abs/1703.09722} {arXiv:1703.09722} \BibitemShut
  {NoStop}%
\bibitem [{\citenamefont {Amaro-Seoane}\ \emph {et~al.}(2017)\citenamefont
  {Amaro-Seoane} \emph {et~al.}}]{LISA2017}%
  \BibitemOpen
  \bibfield  {author} {\bibinfo {author} {\bibfnamefont {P.}~\bibnamefont
  {Amaro-Seoane}} \emph {et~al.},\ }\href
  {https://doi.org/10.48550/arXiv.1702.00786} {\bibinfo {title} {{Laser
  Interferometer Space Antenna}}} (\bibinfo {year} {2017}),\ \bibinfo {note}
  {{LISA} mission proposal},\ \Eprint {https://arxiv.org/abs/1702.00786}
  {arXiv:1702.00786 [astro-ph.IM]} \BibitemShut {NoStop}%
\bibitem [{\citenamefont {Colpi}\ \emph {et~al.}(2024)\citenamefont {Colpi}
  \emph {et~al.}}]{LISA2024}%
  \BibitemOpen
  \bibfield  {author} {\bibinfo {author} {\bibfnamefont {M.}~\bibnamefont
  {Colpi}} \emph {et~al.},\ }\href {https://doi.org/10.48550/arXiv.2402.07571}
  {\bibinfo {title} {{LISA Definition Study Report}}} (\bibinfo {year}
  {2024}),\ \Eprint {https://arxiv.org/abs/2402.07571} {arXiv:2402.07571
  [astro-ph.CO]} \BibitemShut {NoStop}%
\bibitem [{\citenamefont {Luo}\ \emph {et~al.}(2016)\citenamefont {Luo} \emph
  {et~al.}}]{TianQin:2015yph}%
  \BibitemOpen
  \bibfield  {author} {\bibinfo {author} {\bibfnamefont {J.}~\bibnamefont
  {Luo}} \emph {et~al.} (\bibinfo {collaboration} {TianQin}),\ }\bibfield
  {title} {\bibinfo {title} {{TianQin}: a space-borne gravitational wave
  detector},\ }\href {https://doi.org/10.1088/0264-9381/33/3/035010} {\bibfield
   {journal} {\bibinfo  {journal} {Classical and Quantum Gravity}\ }\textbf
  {\bibinfo {volume} {33}},\ \bibinfo {pages} {035010} (\bibinfo {year}
  {2016})},\ \Eprint {https://arxiv.org/abs/1512.02076} {arXiv:1512.02076
  [astro-ph.IM]} \BibitemShut {NoStop}%
\bibitem [{\citenamefont {Wu}\ \emph {et~al.}(2021)\citenamefont {Wu} \emph
  {et~al.}}]{TaijiScientific:2021qgx}%
  \BibitemOpen
  \bibfield  {author} {\bibinfo {author} {\bibfnamefont {Y.-L.}\ \bibnamefont
  {Wu}} \emph {et~al.} (\bibinfo {collaboration} {Taiji Scientific}),\
  }\bibfield  {title} {\bibinfo {title} {China's first step towards probing the
  expanding universe and the nature of gravity using a space borne
  gravitational wave antenna},\ }\href
  {https://doi.org/10.1038/s42005-021-00529-z} {\bibfield  {journal} {\bibinfo
  {journal} {Communications Physics}\ }\textbf {\bibinfo {volume} {4}},\
  \bibinfo {pages} {34} (\bibinfo {year} {2021})}\BibitemShut {NoStop}%
\bibitem [{\citenamefont {Ruan}\ \emph {et~al.}(2020)\citenamefont {Ruan},
  \citenamefont {Guo}, \citenamefont {Cai},\ and\ \citenamefont
  {Zhang}}]{Ruan2020}%
  \BibitemOpen
  \bibfield  {author} {\bibinfo {author} {\bibfnamefont {W.-H.}\ \bibnamefont
  {Ruan}}, \bibinfo {author} {\bibfnamefont {Z.-K.}\ \bibnamefont {Guo}},
  \bibinfo {author} {\bibfnamefont {R.-G.}\ \bibnamefont {Cai}},\ and\ \bibinfo
  {author} {\bibfnamefont {Y.-Z.}\ \bibnamefont {Zhang}},\ }\bibfield  {title}
  {\bibinfo {title} {{Taiji} program: Gravitational-wave sources},\ }\href
  {https://doi.org/10.1142/S0217751X2050075X} {\bibfield  {journal} {\bibinfo
  {journal} {International Journal of Modern Physics A}\ }\textbf {\bibinfo
  {volume} {35}},\ \bibinfo {pages} {2050075} (\bibinfo {year} {2020})},\
  \Eprint {https://arxiv.org/abs/1807.09495} {arXiv:1807.09495 [gr-qc]}
  \BibitemShut {NoStop}%
\bibitem [{\citenamefont {Rubbo}\ \emph {et~al.}(2006)\citenamefont {Rubbo},
  \citenamefont {Holley-Bockelmann},\ and\ \citenamefont {Finn}}]{Rubbo2006}%
  \BibitemOpen
  \bibfield  {author} {\bibinfo {author} {\bibfnamefont {L.~J.}\ \bibnamefont
  {Rubbo}}, \bibinfo {author} {\bibfnamefont {K.}~\bibnamefont
  {Holley-Bockelmann}},\ and\ \bibinfo {author} {\bibfnamefont {L.~S.}\
  \bibnamefont {Finn}},\ }\bibfield  {title} {\bibinfo {title} {Event rate for
  extreme mass ratio burst signals in the {Laser Interferometer Space Antenna}
  band},\ }\href {https://doi.org/10.1086/508326} {\bibfield  {journal}
  {\bibinfo  {journal} {The Astrophysical Journal}\ }\textbf {\bibinfo {volume}
  {649}},\ \bibinfo {pages} {L25} (\bibinfo {year} {2006})},\ \Eprint
  {https://arxiv.org/abs/astro-ph/0602445} {arXiv:astro-ph/0602445}
  \BibitemShut {NoStop}%
\bibitem [{\citenamefont {Berry}\ and\ \citenamefont
  {Gair}(2013)}]{BerryGair2013}%
  \BibitemOpen
  \bibfield  {author} {\bibinfo {author} {\bibfnamefont {C.~P.~L.}\
  \bibnamefont {Berry}}\ and\ \bibinfo {author} {\bibfnamefont {J.~R.}\
  \bibnamefont {Gair}},\ }\bibfield  {title} {\bibinfo {title} {Observing the
  {Galaxy}'s massive black hole with gravitational wave bursts},\ }\href
  {https://doi.org/10.1093/mnras/sts360} {\bibfield  {journal} {\bibinfo
  {journal} {Monthly Notices of the Royal Astronomical Society}\ }\textbf
  {\bibinfo {volume} {429}},\ \bibinfo {pages} {589} (\bibinfo {year}
  {2013})},\ \Eprint {https://arxiv.org/abs/1210.2778} {arXiv:1210.2778}
  \BibitemShut {NoStop}%
\bibitem [{\citenamefont {Ghez}\ \emph {et~al.}(2008)\citenamefont {Ghez} \emph
  {et~al.}}]{Ghez2008}%
  \BibitemOpen
  \bibfield  {author} {\bibinfo {author} {\bibfnamefont {A.~M.}\ \bibnamefont
  {Ghez}} \emph {et~al.},\ }\bibfield  {title} {\bibinfo {title} {Measuring
  distance and properties of the {Milky Way}'s central supermassive black hole
  with stellar orbits},\ }\href {https://doi.org/10.1086/592738} {\bibfield
  {journal} {\bibinfo  {journal} {The Astrophysical Journal}\ }\textbf
  {\bibinfo {volume} {689}},\ \bibinfo {pages} {1044} (\bibinfo {year}
  {2008})},\ \Eprint {https://arxiv.org/abs/0808.2870} {arXiv:0808.2870}
  \BibitemShut {NoStop}%
\bibitem [{\citenamefont {Gillessen}\ \emph {et~al.}(2009)\citenamefont
  {Gillessen}, \citenamefont {Eisenhauer}, \citenamefont {Trippe},
  \citenamefont {Alexander}, \citenamefont {Genzel}, \citenamefont {Martins},\
  and\ \citenamefont {Ott}}]{Gillessen2009}%
  \BibitemOpen
  \bibfield  {author} {\bibinfo {author} {\bibfnamefont {S.}~\bibnamefont
  {Gillessen}}, \bibinfo {author} {\bibfnamefont {F.}~\bibnamefont
  {Eisenhauer}}, \bibinfo {author} {\bibfnamefont {S.}~\bibnamefont {Trippe}},
  \bibinfo {author} {\bibfnamefont {T.}~\bibnamefont {Alexander}}, \bibinfo
  {author} {\bibfnamefont {R.}~\bibnamefont {Genzel}}, \bibinfo {author}
  {\bibfnamefont {F.}~\bibnamefont {Martins}},\ and\ \bibinfo {author}
  {\bibfnamefont {T.}~\bibnamefont {Ott}},\ }\bibfield  {title} {\bibinfo
  {title} {Monitoring stellar orbits around the massive black hole in the
  {Galactic Center}},\ }\href {https://doi.org/10.1088/0004-637X/692/2/1075}
  {\bibfield  {journal} {\bibinfo  {journal} {The Astrophysical Journal}\
  }\textbf {\bibinfo {volume} {692}},\ \bibinfo {pages} {1075} (\bibinfo {year}
  {2009})},\ \Eprint {https://arxiv.org/abs/0810.4674} {arXiv:0810.4674}
  \BibitemShut {NoStop}%
\bibitem [{\citenamefont {{GRAVITY Collaboration}}(2022)}]{GRAVITY2022Mass}%
  \BibitemOpen
  \bibfield  {author} {\bibinfo {author} {\bibnamefont {{GRAVITY
  Collaboration}}},\ }\bibfield  {title} {\bibinfo {title} {Mass distribution
  in the {Galactic Center} based on interferometric astrometry of multiple
  stellar orbits},\ }\href {https://doi.org/10.1051/0004-6361/202142465}
  {\bibfield  {journal} {\bibinfo  {journal} {Astronomy \& Astrophysics}\
  }\textbf {\bibinfo {volume} {657}},\ \bibinfo {pages} {L12} (\bibinfo {year}
  {2022})},\ \Eprint {https://arxiv.org/abs/2112.07478} {arXiv:2112.07478}
  \BibitemShut {NoStop}%
\bibitem [{\citenamefont {{GRAVITY
  Collaboration}}(2024)}]{GRAVITY2024Extended}%
  \BibitemOpen
  \bibfield  {author} {\bibinfo {author} {\bibnamefont {{GRAVITY
  Collaboration}}},\ }\bibfield  {title} {\bibinfo {title} {Improving
  constraints on the extended mass distribution in the {Galactic Center} with
  stellar orbits},\ }\href {https://doi.org/10.1051/0004-6361/202452274}
  {\bibfield  {journal} {\bibinfo  {journal} {Astronomy \& Astrophysics}\
  }\textbf {\bibinfo {volume} {692}},\ \bibinfo {pages} {A242} (\bibinfo {year}
  {2024})},\ \Eprint {https://arxiv.org/abs/2409.12261} {arXiv:2409.12261}
  \BibitemShut {NoStop}%
\bibitem [{\citenamefont {{GRAVITY
  Collaboration}}(2018)}]{GRAVITY2018Redshift}%
  \BibitemOpen
  \bibfield  {author} {\bibinfo {author} {\bibnamefont {{GRAVITY
  Collaboration}}},\ }\bibfield  {title} {\bibinfo {title} {Detection of the
  gravitational redshift in the orbit of the star {S2} near the {Galactic
  centre} massive black hole},\ }\href
  {https://doi.org/10.1051/0004-6361/201833718} {\bibfield  {journal} {\bibinfo
   {journal} {Astronomy \& Astrophysics}\ }\textbf {\bibinfo {volume} {615}},\
  \bibinfo {pages} {L15} (\bibinfo {year} {2018})},\ \Eprint
  {https://arxiv.org/abs/1807.09409} {arXiv:1807.09409} \BibitemShut {NoStop}%
\bibitem [{\citenamefont {{GRAVITY
  Collaboration}}(2020)}]{GRAVITY2020Precession}%
  \BibitemOpen
  \bibfield  {author} {\bibinfo {author} {\bibnamefont {{GRAVITY
  Collaboration}}},\ }\bibfield  {title} {\bibinfo {title} {Detection of the
  {Schwarzschild} precession in the orbit of the star {S2} near the {Galactic
  centre} massive black hole},\ }\href
  {https://doi.org/10.1051/0004-6361/202037813} {\bibfield  {journal} {\bibinfo
   {journal} {Astronomy \& Astrophysics}\ }\textbf {\bibinfo {volume} {636}},\
  \bibinfo {pages} {L5} (\bibinfo {year} {2020})},\ \Eprint
  {https://arxiv.org/abs/2004.07187} {arXiv:2004.07187} \BibitemShut {NoStop}%
\bibitem [{\citenamefont {{GRAVITY Collaboration}}(2021)}]{GRAVITY2021}%
  \BibitemOpen
  \bibfield  {author} {\bibinfo {author} {\bibnamefont {{GRAVITY
  Collaboration}}},\ }\bibfield  {title} {\bibinfo {title} {Improved {GRAVITY}
  astrometric accuracy from modeling optical aberrations},\ }\href
  {https://doi.org/10.1051/0004-6361/202040208} {\bibfield  {journal} {\bibinfo
   {journal} {Astronomy \& Astrophysics}\ }\textbf {\bibinfo {volume} {647}},\
  \bibinfo {pages} {A59} (\bibinfo {year} {2021})}\BibitemShut {NoStop}%
\bibitem [{\citenamefont {Reid}\ and\ \citenamefont
  {Brunthaler}(2004)}]{ReidBrunthaler2004}%
  \BibitemOpen
  \bibfield  {author} {\bibinfo {author} {\bibfnamefont {M.~J.}\ \bibnamefont
  {Reid}}\ and\ \bibinfo {author} {\bibfnamefont {A.}~\bibnamefont
  {Brunthaler}},\ }\bibfield  {title} {\bibinfo {title} {The proper motion of
  {Sagittarius A*}. {II}. {T}he mass of {Sagittarius A*}},\ }\href
  {https://doi.org/10.1086/424960} {\bibfield  {journal} {\bibinfo  {journal}
  {The Astrophysical Journal}\ }\textbf {\bibinfo {volume} {616}},\ \bibinfo
  {pages} {872} (\bibinfo {year} {2004})},\ \Eprint
  {https://arxiv.org/abs/astro-ph/0408107} {arXiv:astro-ph/0408107}
  \BibitemShut {NoStop}%
\bibitem [{\citenamefont {{Event Horizon Telescope
  Collaboration}}(2022{\natexlab{a}})}]{EHTSgrA2022I}%
  \BibitemOpen
  \bibfield  {author} {\bibinfo {author} {\bibnamefont {{Event Horizon
  Telescope Collaboration}}},\ }\bibfield  {title} {\bibinfo {title} {First
  {Sagittarius A*} {Event Horizon Telescope} results. {I}. {T}he shadow of the
  supermassive black hole in the center of the {Milky Way}},\ }\href
  {https://doi.org/10.3847/2041-8213/ac6674} {\bibfield  {journal} {\bibinfo
  {journal} {The Astrophysical Journal Letters}\ }\textbf {\bibinfo {volume}
  {930}},\ \bibinfo {pages} {L12} (\bibinfo {year}
  {2022}{\natexlab{a}})}\BibitemShut {NoStop}%
\bibitem [{\citenamefont {{Event Horizon Telescope
  Collaboration}}(2022{\natexlab{b}})}]{EHTSgrA2022VI}%
  \BibitemOpen
  \bibfield  {author} {\bibinfo {author} {\bibnamefont {{Event Horizon
  Telescope Collaboration}}},\ }\bibfield  {title} {\bibinfo {title} {First
  {Sagittarius A*} {Event Horizon Telescope} results. {VI}. {T}esting the black
  hole metric},\ }\href {https://doi.org/10.3847/2041-8213/ac6756} {\bibfield
  {journal} {\bibinfo  {journal} {The Astrophysical Journal Letters}\ }\textbf
  {\bibinfo {volume} {930}},\ \bibinfo {pages} {L17} (\bibinfo {year}
  {2022}{\natexlab{b}})}\BibitemShut {NoStop}%
\bibitem [{\citenamefont {Freitag}\ \emph {et~al.}(2006)\citenamefont
  {Freitag}, \citenamefont {Amaro-Seoane},\ and\ \citenamefont
  {Kalogera}}]{Freitag2006}%
  \BibitemOpen
  \bibfield  {author} {\bibinfo {author} {\bibfnamefont {M.}~\bibnamefont
  {Freitag}}, \bibinfo {author} {\bibfnamefont {P.}~\bibnamefont
  {Amaro-Seoane}},\ and\ \bibinfo {author} {\bibfnamefont {V.}~\bibnamefont
  {Kalogera}},\ }\bibfield  {title} {\bibinfo {title} {Stellar remnants in
  galactic nuclei: Mass segregation},\ }\href {https://doi.org/10.1086/506193}
  {\bibfield  {journal} {\bibinfo  {journal} {The Astrophysical Journal}\
  }\textbf {\bibinfo {volume} {649}},\ \bibinfo {pages} {91} (\bibinfo {year}
  {2006})},\ \Eprint {https://arxiv.org/abs/astro-ph/0603280}
  {arXiv:astro-ph/0603280} \BibitemShut {NoStop}%
\bibitem [{\citenamefont {Alexander}\ and\ \citenamefont
  {Hopman}(2009)}]{AlexanderHopman2009}%
  \BibitemOpen
  \bibfield  {author} {\bibinfo {author} {\bibfnamefont {T.}~\bibnamefont
  {Alexander}}\ and\ \bibinfo {author} {\bibfnamefont {C.}~\bibnamefont
  {Hopman}},\ }\bibfield  {title} {\bibinfo {title} {Strong mass segregation
  around a massive black hole},\ }\href
  {https://doi.org/10.1088/0004-637X/697/2/1861} {\bibfield  {journal}
  {\bibinfo  {journal} {The Astrophysical Journal}\ }\textbf {\bibinfo {volume}
  {697}},\ \bibinfo {pages} {1861} (\bibinfo {year} {2009})},\ \Eprint
  {https://arxiv.org/abs/0808.3150} {arXiv:0808.3150} \BibitemShut {NoStop}%
\bibitem [{\citenamefont {Hailey}\ \emph {et~al.}(2018)\citenamefont {Hailey},
  \citenamefont {Mori}, \citenamefont {Bauer}, \citenamefont {Berkowitz},
  \citenamefont {Hong},\ and\ \citenamefont {Hord}}]{Hailey2018}%
  \BibitemOpen
  \bibfield  {author} {\bibinfo {author} {\bibfnamefont {C.~J.}\ \bibnamefont
  {Hailey}}, \bibinfo {author} {\bibfnamefont {K.}~\bibnamefont {Mori}},
  \bibinfo {author} {\bibfnamefont {F.~E.}\ \bibnamefont {Bauer}}, \bibinfo
  {author} {\bibfnamefont {M.~E.}\ \bibnamefont {Berkowitz}}, \bibinfo {author}
  {\bibfnamefont {J.}~\bibnamefont {Hong}},\ and\ \bibinfo {author}
  {\bibfnamefont {B.~J.}\ \bibnamefont {Hord}},\ }\bibfield  {title} {\bibinfo
  {title} {A density cusp of quiescent {X-ray} binaries in the central parsec
  of the {Galaxy}},\ }\href {https://doi.org/10.1038/nature25029} {\bibfield
  {journal} {\bibinfo  {journal} {Nature}\ }\textbf {\bibinfo {volume} {556}},\
  \bibinfo {pages} {70} (\bibinfo {year} {2018})}\BibitemShut {NoStop}%
\bibitem [{\citenamefont {Mori}\ \emph {et~al.}(2021)\citenamefont {Mori},
  \citenamefont {Hailey}, \citenamefont {Schutt}, \citenamefont {Mandel},
  \citenamefont {Heuer}, \citenamefont {Grindlay}, \citenamefont {Hong},
  \citenamefont {Ponti},\ and\ \citenamefont {Tomsick}}]{Mori2021}%
  \BibitemOpen
  \bibfield  {author} {\bibinfo {author} {\bibfnamefont {K.}~\bibnamefont
  {Mori}}, \bibinfo {author} {\bibfnamefont {C.~J.}\ \bibnamefont {Hailey}},
  \bibinfo {author} {\bibfnamefont {T.}~\bibnamefont {Schutt}}, \bibinfo
  {author} {\bibfnamefont {S.}~\bibnamefont {Mandel}}, \bibinfo {author}
  {\bibfnamefont {K.}~\bibnamefont {Heuer}}, \bibinfo {author} {\bibfnamefont
  {J.~E.}\ \bibnamefont {Grindlay}}, \bibinfo {author} {\bibfnamefont
  {J.}~\bibnamefont {Hong}}, \bibinfo {author} {\bibfnamefont {G.}~\bibnamefont
  {Ponti}},\ and\ \bibinfo {author} {\bibfnamefont {J.~A.}\ \bibnamefont
  {Tomsick}},\ }\bibfield  {title} {\bibinfo {title} {The {X-ray} binary
  population in the {Galactic Center} revealed through multi-decade
  observations},\ }\href {https://doi.org/10.3847/1538-4357/ac1da5} {\bibfield
  {journal} {\bibinfo  {journal} {The Astrophysical Journal}\ }\textbf
  {\bibinfo {volume} {921}},\ \bibinfo {pages} {148} (\bibinfo {year}
  {2021})},\ \Eprint {https://arxiv.org/abs/2108.07312} {arXiv:2108.07312}
  \BibitemShut {NoStop}%
\bibitem [{\citenamefont {Barausse}\ \emph {et~al.}(2014)\citenamefont
  {Barausse}, \citenamefont {Cardoso},\ and\ \citenamefont
  {Pani}}]{Barausse2014}%
  \BibitemOpen
  \bibfield  {author} {\bibinfo {author} {\bibfnamefont {E.}~\bibnamefont
  {Barausse}}, \bibinfo {author} {\bibfnamefont {V.}~\bibnamefont {Cardoso}},\
  and\ \bibinfo {author} {\bibfnamefont {P.}~\bibnamefont {Pani}},\ }\bibfield
  {title} {\bibinfo {title} {Can environmental effects spoil precision
  gravitational-wave astrophysics?},\ }\href
  {https://doi.org/10.1103/PhysRevD.89.104059} {\bibfield  {journal} {\bibinfo
  {journal} {Physical Review D}\ }\textbf {\bibinfo {volume} {89}},\ \bibinfo
  {pages} {104059} (\bibinfo {year} {2014})},\ \Eprint
  {https://arxiv.org/abs/1404.7149} {arXiv:1404.7149} \BibitemShut {NoStop}%
\bibitem [{\citenamefont {Cardoso}\ \emph
  {et~al.}(2022{\natexlab{a}})\citenamefont {Cardoso}, \citenamefont
  {Destounis}, \citenamefont {Duque}, \citenamefont {Macedo},\ and\
  \citenamefont {Maselli}}]{Cardoso2022}%
  \BibitemOpen
  \bibfield  {author} {\bibinfo {author} {\bibfnamefont {V.}~\bibnamefont
  {Cardoso}}, \bibinfo {author} {\bibfnamefont {K.}~\bibnamefont {Destounis}},
  \bibinfo {author} {\bibfnamefont {F.}~\bibnamefont {Duque}}, \bibinfo
  {author} {\bibfnamefont {R.~P.}\ \bibnamefont {Macedo}},\ and\ \bibinfo
  {author} {\bibfnamefont {A.}~\bibnamefont {Maselli}},\ }\bibfield  {title}
  {\bibinfo {title} {Gravitational waves from extreme-mass-ratio systems in
  astrophysical environments},\ }\href
  {https://doi.org/10.1103/PhysRevLett.129.241103} {\bibfield  {journal}
  {\bibinfo  {journal} {Physical Review Letters}\ }\textbf {\bibinfo {volume}
  {129}},\ \bibinfo {pages} {241103} (\bibinfo {year} {2022}{\natexlab{a}})},\
  \Eprint {https://arxiv.org/abs/2210.01133} {arXiv:2210.01133} \BibitemShut
  {NoStop}%
\bibitem [{\citenamefont {Zwick}\ \emph {et~al.}(2024)\citenamefont {Zwick},
  \citenamefont {Tiede}, \citenamefont {Trani}, \citenamefont {Derdzinski},
  \citenamefont {Haiman}, \citenamefont {D'Orazio},\ and\ \citenamefont
  {Samsing}}]{Zwick:2024yzh}%
  \BibitemOpen
  \bibfield  {author} {\bibinfo {author} {\bibfnamefont {L.}~\bibnamefont
  {Zwick}}, \bibinfo {author} {\bibfnamefont {C.}~\bibnamefont {Tiede}},
  \bibinfo {author} {\bibfnamefont {A.~A.}\ \bibnamefont {Trani}}, \bibinfo
  {author} {\bibfnamefont {A.}~\bibnamefont {Derdzinski}}, \bibinfo {author}
  {\bibfnamefont {Z.}~\bibnamefont {Haiman}}, \bibinfo {author} {\bibfnamefont
  {D.~J.}\ \bibnamefont {D'Orazio}},\ and\ \bibinfo {author} {\bibfnamefont
  {J.}~\bibnamefont {Samsing}},\ }\bibfield  {title} {\bibinfo {title} {{Novel
  category of environmental effects on gravitational waves from binaries
  perturbed by periodic forces}},\ }\href
  {https://doi.org/10.1103/PhysRevD.110.103005} {\bibfield  {journal} {\bibinfo
   {journal} {Phys. Rev. D}\ }\textbf {\bibinfo {volume} {110}},\ \bibinfo
  {pages} {103005} (\bibinfo {year} {2024})},\ \Eprint
  {https://arxiv.org/abs/2405.05698} {arXiv:2405.05698 [gr-qc]} \BibitemShut
  {NoStop}%
\bibitem [{\citenamefont {Bonga}\ \emph {et~al.}(2019)\citenamefont {Bonga},
  \citenamefont {Yang},\ and\ \citenamefont {Hughes}}]{Bonga2019Tidal}%
  \BibitemOpen
  \bibfield  {author} {\bibinfo {author} {\bibfnamefont {B.}~\bibnamefont
  {Bonga}}, \bibinfo {author} {\bibfnamefont {H.}~\bibnamefont {Yang}},\ and\
  \bibinfo {author} {\bibfnamefont {S.~A.}\ \bibnamefont {Hughes}},\ }\bibfield
   {title} {\bibinfo {title} {Tidal resonance in extreme mass-ratio
  inspirals},\ }\href {https://doi.org/10.1103/PhysRevLett.123.101103}
  {\bibfield  {journal} {\bibinfo  {journal} {Phys. Rev. Lett.}\ }\textbf
  {\bibinfo {volume} {123}},\ \bibinfo {pages} {101103} (\bibinfo {year}
  {2019})},\ \Eprint {https://arxiv.org/abs/1905.00030} {arXiv:1905.00030}
  \BibitemShut {NoStop}%
\bibitem [{\citenamefont {Gupta}\ \emph {et~al.}(2021)\citenamefont {Gupta},
  \citenamefont {Bonga}, \citenamefont {Chua},\ and\ \citenamefont
  {Tanaka}}]{Gupta2021Tidal}%
  \BibitemOpen
  \bibfield  {author} {\bibinfo {author} {\bibfnamefont {P.}~\bibnamefont
  {Gupta}}, \bibinfo {author} {\bibfnamefont {B.}~\bibnamefont {Bonga}},
  \bibinfo {author} {\bibfnamefont {A.~J.~K.}\ \bibnamefont {Chua}},\ and\
  \bibinfo {author} {\bibfnamefont {T.}~\bibnamefont {Tanaka}},\ }\bibfield
  {title} {\bibinfo {title} {Importance of tidal resonances in
  extreme-mass-ratio inspirals},\ }\href
  {https://doi.org/10.1103/PhysRevD.104.044056} {\bibfield  {journal} {\bibinfo
   {journal} {Phys. Rev. D}\ }\textbf {\bibinfo {volume} {104}},\ \bibinfo
  {pages} {044056} (\bibinfo {year} {2021})},\ \Eprint
  {https://arxiv.org/abs/2104.03422} {arXiv:2104.03422} \BibitemShut {NoStop}%
\bibitem [{\citenamefont {Silva}\ \emph {et~al.}(2025)\citenamefont {Silva},
  \citenamefont {Blake-Goszyk},\ and\ \citenamefont {Hirata}}]{Silva2025Tidal}%
  \BibitemOpen
  \bibfield  {author} {\bibinfo {author} {\bibfnamefont {M.}~\bibnamefont
  {Silva}}, \bibinfo {author} {\bibfnamefont {H.~G.}\ \bibnamefont
  {Blake-Goszyk}},\ and\ \bibinfo {author} {\bibfnamefont {C.~M.}\ \bibnamefont
  {Hirata}},\ }\bibfield  {title} {\bibinfo {title} {Resonant interactions from
  dynamical perturbers on generic orbits around an extreme mass ratio
  inspiral},\ }\href {https://doi.org/10.1103/cfmw-qfmy} {\bibfield  {journal}
  {\bibinfo  {journal} {Phys. Rev. D}\ }\textbf {\bibinfo {volume} {112}},\
  \bibinfo {pages} {084012} (\bibinfo {year} {2025})},\ \Eprint
  {https://arxiv.org/abs/2507.22260} {arXiv:2507.22260} \BibitemShut {NoStop}%
\bibitem [{\citenamefont {Cocco}\ \emph {et~al.}(2026)\citenamefont {Cocco},
  \citenamefont {Grignani}, \citenamefont {Harmark}, \citenamefont {Orselli},
  \citenamefont {Pere{\~n}iguez},\ and\ \citenamefont {van~de
  Meent}}]{Cocco2026Tidal}%
  \BibitemOpen
  \bibfield  {author} {\bibinfo {author} {\bibfnamefont {M.}~\bibnamefont
  {Cocco}}, \bibinfo {author} {\bibfnamefont {G.}~\bibnamefont {Grignani}},
  \bibinfo {author} {\bibfnamefont {T.}~\bibnamefont {Harmark}}, \bibinfo
  {author} {\bibfnamefont {M.}~\bibnamefont {Orselli}}, \bibinfo {author}
  {\bibfnamefont {D.}~\bibnamefont {Pere{\~n}iguez}},\ and\ \bibinfo {author}
  {\bibfnamefont {M.}~\bibnamefont {van~de Meent}},\ }\bibfield  {title}
  {\bibinfo {title} {Tidal perturbations of an extreme mass ratio inspiral
  around a {Kerr} black hole},\ }\href
  {https://doi.org/10.1088/1361-6382/ae80b6} {\bibfield  {journal} {\bibinfo
  {journal} {Class. Quantum Grav.}\ }\textbf {\bibinfo {volume} {43}},\
  \bibinfo {pages} {145005} (\bibinfo {year} {2026})}\BibitemShut {NoStop}%
\bibitem [{\citenamefont {Merritt}\ \emph {et~al.}(2010)\citenamefont
  {Merritt}, \citenamefont {Alexander}, \citenamefont {Mikkola},\ and\
  \citenamefont {Will}}]{Merritt2010}%
  \BibitemOpen
  \bibfield  {author} {\bibinfo {author} {\bibfnamefont {D.}~\bibnamefont
  {Merritt}}, \bibinfo {author} {\bibfnamefont {T.}~\bibnamefont {Alexander}},
  \bibinfo {author} {\bibfnamefont {S.}~\bibnamefont {Mikkola}},\ and\ \bibinfo
  {author} {\bibfnamefont {C.~M.}\ \bibnamefont {Will}},\ }\bibfield  {title}
  {\bibinfo {title} {Testing properties of the {Galactic center} black hole
  using stellar orbits},\ }\href {https://doi.org/10.1103/PhysRevD.81.062002}
  {\bibfield  {journal} {\bibinfo  {journal} {Physical Review D}\ }\textbf
  {\bibinfo {volume} {81}},\ \bibinfo {pages} {062002} (\bibinfo {year}
  {2010})},\ \Eprint {https://arxiv.org/abs/0911.4718} {arXiv:0911.4718}
  \BibitemShut {NoStop}%
\bibitem [{\citenamefont {Amaro-Seoane}\ \emph {et~al.}(2012)\citenamefont
  {Amaro-Seoane}, \citenamefont {Brem}, \citenamefont {Cuadra},\ and\
  \citenamefont {Armitage}}]{AmaroSeoane2012}%
  \BibitemOpen
  \bibfield  {author} {\bibinfo {author} {\bibfnamefont {P.}~\bibnamefont
  {Amaro-Seoane}}, \bibinfo {author} {\bibfnamefont {P.}~\bibnamefont {Brem}},
  \bibinfo {author} {\bibfnamefont {J.}~\bibnamefont {Cuadra}},\ and\ \bibinfo
  {author} {\bibfnamefont {P.~J.}\ \bibnamefont {Armitage}},\ }\bibfield
  {title} {\bibinfo {title} {The butterfly effect in the extreme-mass ratio
  inspiral problem},\ }\href {https://doi.org/10.1088/2041-8205/744/2/L20}
  {\bibfield  {journal} {\bibinfo  {journal} {Astrophys. J. Lett.}\ }\textbf
  {\bibinfo {volume} {744}},\ \bibinfo {pages} {L20} (\bibinfo {year}
  {2012})},\ \Eprint {https://arxiv.org/abs/1108.5174} {arXiv:1108.5174}
  \BibitemShut {NoStop}%
\bibitem [{\citenamefont {Sadun~Bordoni}\ \emph {et~al.}(2025)\citenamefont
  {Sadun~Bordoni} \emph {et~al.}}]{Bordoni2025Granular}%
  \BibitemOpen
  \bibfield  {author} {\bibinfo {author} {\bibfnamefont {M.}~\bibnamefont
  {Sadun~Bordoni}} \emph {et~al.},\ }\bibfield  {title} {\bibinfo {title}
  {Impact of a granular mass distribution on the orbit of {S2} in the {Galactic
  center}},\ }\href {https://doi.org/10.1051/0004-6361/202554223} {\bibfield
  {journal} {\bibinfo  {journal} {Astronomy \& Astrophysics}\ }\textbf
  {\bibinfo {volume} {701}},\ \bibinfo {pages} {A89} (\bibinfo {year}
  {2025})},\ \Eprint {https://arxiv.org/abs/2507.01510} {arXiv:2507.01510}
  \BibitemShut {NoStop}%
\bibitem [{\citenamefont {Romero-Shaw}\ \emph {et~al.}(2023)\citenamefont
  {Romero-Shaw}, \citenamefont {Loutrel},\ and\ \citenamefont
  {Zevin}}]{Romero-Shaw:2022ppk}%
  \BibitemOpen
  \bibfield  {author} {\bibinfo {author} {\bibfnamefont {I.~M.}\ \bibnamefont
  {Romero-Shaw}}, \bibinfo {author} {\bibfnamefont {N.}~\bibnamefont
  {Loutrel}},\ and\ \bibinfo {author} {\bibfnamefont {M.}~\bibnamefont
  {Zevin}},\ }\bibfield  {title} {\bibinfo {title} {{Inferring interference:
  Identifying a perturbing tertiary with eccentric gravitational wave burst
  timing}},\ }\href {https://doi.org/10.1103/PhysRevD.107.122001} {\bibfield
  {journal} {\bibinfo  {journal} {Phys. Rev. D}\ }\textbf {\bibinfo {volume}
  {107}},\ \bibinfo {pages} {122001} (\bibinfo {year} {2023})},\ \bibinfo
  {note} {[Erratum: Phys.Rev.D 111, 029902 (2025)]},\ \Eprint
  {https://arxiv.org/abs/2211.07278} {arXiv:2211.07278 [gr-qc]} \BibitemShut
  {NoStop}%
\bibitem [{\citenamefont {Saini}\ \emph {et~al.}(2025)\citenamefont {Saini},
  \citenamefont {Zwick}, \citenamefont {Tak{\'a}tsy}, \citenamefont {Rowan},
  \citenamefont {Hendriks}, \citenamefont {Fabj}, \citenamefont {D'Orazio},\
  and\ \citenamefont {Samsing}}]{Saini:2025ncj}%
  \BibitemOpen
  \bibfield  {author} {\bibinfo {author} {\bibfnamefont {P.}~\bibnamefont
  {Saini}}, \bibinfo {author} {\bibfnamefont {L.}~\bibnamefont {Zwick}},
  \bibinfo {author} {\bibfnamefont {J.}~\bibnamefont {Tak{\'a}tsy}}, \bibinfo
  {author} {\bibfnamefont {C.}~\bibnamefont {Rowan}}, \bibinfo {author}
  {\bibfnamefont {K.}~\bibnamefont {Hendriks}}, \bibinfo {author}
  {\bibfnamefont {G.}~\bibnamefont {Fabj}}, \bibinfo {author} {\bibfnamefont
  {D.~J.}\ \bibnamefont {D'Orazio}},\ and\ \bibinfo {author} {\bibfnamefont
  {J.}~\bibnamefont {Samsing}},\ }\bibfield  {title} {\bibinfo {title}
  {{Importance of relativistic pericenter precession in identifying the
  presence of a third body near eccentric binaries}},\ }\href
  {https://doi.org/10.1103/8bt1-xgh4} {\bibfield  {journal} {\bibinfo
  {journal} {Phys. Rev. D}\ }\textbf {\bibinfo {volume} {112}},\ \bibinfo
  {pages} {103047} (\bibinfo {year} {2025})},\ \Eprint
  {https://arxiv.org/abs/2508.17348} {arXiv:2508.17348 [gr-qc]} \BibitemShut
  {NoStop}%
\bibitem [{\citenamefont {Hu}\ \emph {et~al.}(2026)\citenamefont {Hu},
  \citenamefont {Wang},\ and\ \citenamefont {Shao}}]{HuWangShaoTiming2026}%
  \BibitemOpen
  \bibfield  {author} {\bibinfo {author} {\bibfnamefont {Z.}~\bibnamefont
  {Hu}}, \bibinfo {author} {\bibfnamefont {Z.}~\bibnamefont {Wang}},\ and\
  \bibinfo {author} {\bibfnamefont {L.}~\bibnamefont {Shao}},\ }\bibfield
  {title} {\bibinfo {title} {A realistic pulsar--supermassive black hole timing
  model},\ }\href {https://doi.org/10.3847/1538-4365/ae8d23} {\bibfield
  {journal} {\bibinfo  {journal} {Astrophys. J. Suppl. Ser.}\ }\textbf
  {\bibinfo {volume} {286}},\ \bibinfo {pages} {41} (\bibinfo {year} {2026})},\
  \Eprint {https://arxiv.org/abs/2602.19546} {arXiv:2602.19546 [astro-ph.HE]}
  \BibitemShut {NoStop}%
\bibitem [{\citenamefont {Hu}\ and\ \citenamefont
  {Shao}(2026{\natexlab{a}})}]{HuShaoIMBH2026}%
  \BibitemOpen
  \bibfield  {author} {\bibinfo {author} {\bibfnamefont {Z.}~\bibnamefont
  {Hu}}\ and\ \bibinfo {author} {\bibfnamefont {L.}~\bibnamefont {Shao}},\
  }\href {https://doi.org/10.1360/s11433-026-3160-1} {\bibinfo {title} {Probing
  an intermediate-mass black hole companion of {Sagittarius A*} with pulsar
  timing}} (\bibinfo {year} {2026}{\natexlab{a}}),\ \Eprint
  {https://arxiv.org/abs/2607.24201} {arXiv:2607.24201 [astro-ph.HE]}
  \BibitemShut {NoStop}%
\bibitem [{\citenamefont {Hu}\ and\ \citenamefont
  {Shao}(2026{\natexlab{b}})}]{HuShao2026}%
  \BibitemOpen
  \bibfield  {author} {\bibinfo {author} {\bibfnamefont {Z.}~\bibnamefont
  {Hu}}\ and\ \bibinfo {author} {\bibfnamefont {L.}~\bibnamefont {Shao}},\
  }\bibfield  {title} {\bibinfo {title} {Granular mass perturbations on the
  pulsar-supermassive black hole system},\ }\href
  {https://doi.org/10.1103/r814-r99k} {\bibfield  {journal} {\bibinfo
  {journal} {Physical Review Letters}\ }\textbf {\bibinfo {volume} {137}},\
  \bibinfo {pages} {211401} (\bibinfo {year} {2026}{\natexlab{b}})},\ \Eprint
  {https://arxiv.org/abs/2606.04762} {arXiv:2606.04762} \BibitemShut {NoStop}%
\bibitem [{\citenamefont {Hu}(2026)}]{CuspCode}%
  \BibitemOpen
  \bibfield  {author} {\bibinfo {author} {\bibfnamefont {Z.}~\bibnamefont
  {Hu}},\ }\href
  {https://github.com/xxxzhxx/BHcusp-PSR-SMBH/tree/29c1e9bfe9763b4761bc8eefee635d604b0372fa}
  {\bibinfo {title} {{BHcusp-PSR-SMBH}}},\ \bibinfo {howpublished} {GitHub
  repository, commit {29c1e9b}} (\bibinfo {year} {2026})\BibitemShut {NoStop}%
\bibitem [{\citenamefont {Gair}\ \emph {et~al.}(2011)\citenamefont {Gair},
  \citenamefont {Flanagan}, \citenamefont {Drasco}, \citenamefont {Hinderer},\
  and\ \citenamefont {Babak}}]{Gair2011}%
  \BibitemOpen
  \bibfield  {author} {\bibinfo {author} {\bibfnamefont {J.~R.}\ \bibnamefont
  {Gair}}, \bibinfo {author} {\bibfnamefont {{\'E}.~{\'E}.}\ \bibnamefont
  {Flanagan}}, \bibinfo {author} {\bibfnamefont {S.}~\bibnamefont {Drasco}},
  \bibinfo {author} {\bibfnamefont {T.}~\bibnamefont {Hinderer}},\ and\
  \bibinfo {author} {\bibfnamefont {S.}~\bibnamefont {Babak}},\ }\bibfield
  {title} {\bibinfo {title} {Forced motion near black holes},\ }\href
  {https://doi.org/10.1103/PhysRevD.83.044037} {\bibfield  {journal} {\bibinfo
  {journal} {Physical Review D}\ }\textbf {\bibinfo {volume} {83}},\ \bibinfo
  {pages} {044037} (\bibinfo {year} {2011})},\ \Eprint
  {https://arxiv.org/abs/1012.5111} {arXiv:1012.5111} \BibitemShut {NoStop}%
\bibitem [{\citenamefont {Mino}(2003)}]{Mino2003}%
  \BibitemOpen
  \bibfield  {author} {\bibinfo {author} {\bibfnamefont {Y.}~\bibnamefont
  {Mino}},\ }\bibfield  {title} {\bibinfo {title} {Perturbative approach to an
  orbital evolution around a supermassive black hole},\ }\href
  {https://doi.org/10.1103/PhysRevD.67.084027} {\bibfield  {journal} {\bibinfo
  {journal} {Physical Review D}\ }\textbf {\bibinfo {volume} {67}},\ \bibinfo
  {pages} {084027} (\bibinfo {year} {2003})},\ \Eprint
  {https://arxiv.org/abs/gr-qc/0302075} {arXiv:gr-qc/0302075} \BibitemShut
  {NoStop}%
\bibitem [{\citenamefont {Sago}\ \emph {et~al.}(2006)\citenamefont {Sago},
  \citenamefont {Tanaka}, \citenamefont {Hikida}, \citenamefont {Ganz},\ and\
  \citenamefont {Nakano}}]{Sago2006}%
  \BibitemOpen
  \bibfield  {author} {\bibinfo {author} {\bibfnamefont {N.}~\bibnamefont
  {Sago}}, \bibinfo {author} {\bibfnamefont {T.}~\bibnamefont {Tanaka}},
  \bibinfo {author} {\bibfnamefont {W.}~\bibnamefont {Hikida}}, \bibinfo
  {author} {\bibfnamefont {K.}~\bibnamefont {Ganz}},\ and\ \bibinfo {author}
  {\bibfnamefont {H.}~\bibnamefont {Nakano}},\ }\bibfield  {title} {\bibinfo
  {title} {Adiabatic evolution of orbital parameters in {Kerr} spacetime},\
  }\href {https://doi.org/10.1143/PTP.115.873} {\bibfield  {journal} {\bibinfo
  {journal} {Progress of Theoretical Physics}\ }\textbf {\bibinfo {volume}
  {115}},\ \bibinfo {pages} {873} (\bibinfo {year} {2006})},\ \Eprint
  {https://arxiv.org/abs/gr-qc/0511151} {arXiv:gr-qc/0511151} \BibitemShut
  {NoStop}%
\bibitem [{\citenamefont {Isoyama}\ \emph {et~al.}(2019)\citenamefont
  {Isoyama}, \citenamefont {Fujita}, \citenamefont {Nakano}, \citenamefont
  {Sago},\ and\ \citenamefont {Tanaka}}]{Isoyama2019}%
  \BibitemOpen
  \bibfield  {author} {\bibinfo {author} {\bibfnamefont {S.}~\bibnamefont
  {Isoyama}}, \bibinfo {author} {\bibfnamefont {R.}~\bibnamefont {Fujita}},
  \bibinfo {author} {\bibfnamefont {H.}~\bibnamefont {Nakano}}, \bibinfo
  {author} {\bibfnamefont {N.}~\bibnamefont {Sago}},\ and\ \bibinfo {author}
  {\bibfnamefont {T.}~\bibnamefont {Tanaka}},\ }\bibfield  {title} {\bibinfo
  {title} {``flux-balance formulae'' for extreme mass-ratio inspirals},\ }\href
  {https://doi.org/10.1093/ptep/pty136} {\bibfield  {journal} {\bibinfo
  {journal} {Progress of Theoretical and Experimental Physics}\ }\textbf
  {\bibinfo {volume} {2019}},\ \bibinfo {pages} {013E01} (\bibinfo {year}
  {2019})},\ \Eprint {https://arxiv.org/abs/1809.11118} {arXiv:1809.11118}
  \BibitemShut {NoStop}%
\bibitem [{SupplementalMaterial()}]{SupplementalMaterial}%
  \BibitemOpen
  \bibinfo {note} {See the \hyperlink{supplement.0}{Supplemental Material} for
  details of cluster sampling, orbital evolution, waveform calculations, and
  convergence tests. References~\SupplementOnlyRefs{\cite} are cited
  exclusively in the Supplemental Material}\BibitemShut {NoStop}%
\bibitem [{\citenamefont {Galassi}\ \emph {et~al.}(2009)\citenamefont {Galassi}
  \emph {et~al.}}]{GSLManual}%
  \BibitemOpen
  \bibfield  {author} {\bibinfo {author} {\bibfnamefont {M.}~\bibnamefont
  {Galassi}} \emph {et~al.},\ }\href {https://www.gnu.org/software/gsl/} {\emph
  {\bibinfo {title} {{GNU Scientific Library Reference Manual}}}},\ \bibinfo
  {edition} {3rd}\ ed.\ (\bibinfo  {publisher} {Network Theory Ltd.},\ \bibinfo
  {year} {2009})\BibitemShut {NoStop}%
\bibitem [{\citenamefont {{The pandas development team}}(2026)}]{Pandas312}%
  \BibitemOpen
  \bibfield  {author} {\bibinfo {author} {\bibnamefont {{The pandas development
  team}}},\ }\href {https://doi.org/10.5281/zenodo.24692789} {\bibinfo {title}
  {{pandas-dev/pandas}: {Pandas}, version {3.1.2}}},\ \bibinfo {howpublished}
  {Zenodo} (\bibinfo {year} {2026})\BibitemShut {NoStop}%
\bibitem [{\citenamefont {McKinney}(2010)}]{McKinney2010}%
  \BibitemOpen
  \bibfield  {author} {\bibinfo {author} {\bibfnamefont {W.}~\bibnamefont
  {McKinney}},\ }\bibfield  {title} {\bibinfo {title} {Data structures for
  statistical computing in {Python}},\ }in\ \href
  {https://doi.org/10.25080/Majora-92bf1922-00a} {\emph {\bibinfo {booktitle}
  {Proceedings of the 9th Python in Science Conference}}},\ \bibinfo {editor}
  {edited by\ \bibinfo {editor} {\bibfnamefont {S.}~\bibnamefont {van~der
  Walt}}\ and\ \bibinfo {editor} {\bibfnamefont {J.}~\bibnamefont {Millman}}}\
  (\bibinfo {year} {2010})\ pp.\ \bibinfo {pages} {56--61}\BibitemShut
  {NoStop}%
\bibitem [{\citenamefont {Harris}\ \emph {et~al.}(2020)\citenamefont {Harris},
  \citenamefont {Millman}, \citenamefont {van~der Walt}, \citenamefont
  {Gommers}, \citenamefont {Virtanen}, \citenamefont {Cournapeau},
  \citenamefont {Wieser}, \citenamefont {Taylor}, \citenamefont {Berg},
  \citenamefont {Smith}, \citenamefont {Kern}, \citenamefont {Picus},
  \citenamefont {Hoyer}, \citenamefont {van Kerkwijk}, \citenamefont {Brett},
  \citenamefont {Haldane}, \citenamefont {del R{\'{\i}}o}, \citenamefont
  {Wiebe}, \citenamefont {Peterson}, \citenamefont {G{\'e}rard-Marchant},
  \citenamefont {Sheppard}, \citenamefont {Reddy}, \citenamefont {Weckesser},
  \citenamefont {Abbasi}, \citenamefont {Gohlke},\ and\ \citenamefont
  {Oliphant}}]{NumPy2020}%
  \BibitemOpen
  \bibfield  {author} {\bibinfo {author} {\bibfnamefont {C.~R.}\ \bibnamefont
  {Harris}}, \bibinfo {author} {\bibfnamefont {K.~J.}\ \bibnamefont {Millman}},
  \bibinfo {author} {\bibfnamefont {S.~J.}\ \bibnamefont {van~der Walt}},
  \bibinfo {author} {\bibfnamefont {R.}~\bibnamefont {Gommers}}, \bibinfo
  {author} {\bibfnamefont {P.}~\bibnamefont {Virtanen}}, \bibinfo {author}
  {\bibfnamefont {D.}~\bibnamefont {Cournapeau}}, \bibinfo {author}
  {\bibfnamefont {E.}~\bibnamefont {Wieser}}, \bibinfo {author} {\bibfnamefont
  {J.}~\bibnamefont {Taylor}}, \bibinfo {author} {\bibfnamefont
  {S.}~\bibnamefont {Berg}}, \bibinfo {author} {\bibfnamefont {N.~J.}\
  \bibnamefont {Smith}}, \bibinfo {author} {\bibfnamefont {R.}~\bibnamefont
  {Kern}}, \bibinfo {author} {\bibfnamefont {M.}~\bibnamefont {Picus}},
  \bibinfo {author} {\bibfnamefont {S.}~\bibnamefont {Hoyer}}, \bibinfo
  {author} {\bibfnamefont {M.~H.}\ \bibnamefont {van Kerkwijk}}, \bibinfo
  {author} {\bibfnamefont {M.}~\bibnamefont {Brett}}, \bibinfo {author}
  {\bibfnamefont {A.}~\bibnamefont {Haldane}}, \bibinfo {author} {\bibfnamefont
  {J.~F.}\ \bibnamefont {del R{\'{\i}}o}}, \bibinfo {author} {\bibfnamefont
  {M.}~\bibnamefont {Wiebe}}, \bibinfo {author} {\bibfnamefont
  {P.}~\bibnamefont {Peterson}}, \bibinfo {author} {\bibfnamefont
  {P.}~\bibnamefont {G{\'e}rard-Marchant}}, \bibinfo {author} {\bibfnamefont
  {K.}~\bibnamefont {Sheppard}}, \bibinfo {author} {\bibfnamefont
  {T.}~\bibnamefont {Reddy}}, \bibinfo {author} {\bibfnamefont
  {W.}~\bibnamefont {Weckesser}}, \bibinfo {author} {\bibfnamefont
  {H.}~\bibnamefont {Abbasi}}, \bibinfo {author} {\bibfnamefont
  {C.}~\bibnamefont {Gohlke}},\ and\ \bibinfo {author} {\bibfnamefont {T.~E.}\
  \bibnamefont {Oliphant}},\ }\bibfield  {title} {\bibinfo {title} {Array
  programming with {NumPy}},\ }\href
  {https://doi.org/10.1038/s41586-020-2649-2} {\bibfield  {journal} {\bibinfo
  {journal} {Nature}\ }\textbf {\bibinfo {volume} {585}},\ \bibinfo {pages}
  {357} (\bibinfo {year} {2020})}\BibitemShut {NoStop}%
\bibitem [{\citenamefont {Hunter}(2007)}]{Matplotlib2007}%
  \BibitemOpen
  \bibfield  {author} {\bibinfo {author} {\bibfnamefont {J.~D.}\ \bibnamefont
  {Hunter}},\ }\bibfield  {title} {\bibinfo {title} {{Matplotlib}: A {2D}
  graphics environment},\ }\href {https://doi.org/10.1109/MCSE.2007.55}
  {\bibfield  {journal} {\bibinfo  {journal} {Comput. Sci. Eng.}\ }\textbf
  {\bibinfo {volume} {9}},\ \bibinfo {pages} {90} (\bibinfo {year}
  {2007})}\BibitemShut {NoStop}%
\bibitem [{\citenamefont {Bapat}\ \emph {et~al.}(2020)\citenamefont {Bapat}
  \emph {et~al.}}]{EinsteinPy}%
  \BibitemOpen
  \bibfield  {author} {\bibinfo {author} {\bibfnamefont {S.}~\bibnamefont
  {Bapat}} \emph {et~al.},\ }\href {https://arxiv.org/abs/2005.11288} {\bibinfo
  {title} {{EinsteinPy}: A community {Python} package for general relativity}}
  (\bibinfo {year} {2020}),\ \Eprint {https://arxiv.org/abs/2005.11288}
  {arXiv:2005.11288 [gr-qc]} \BibitemShut {NoStop}%
\bibitem [{\citenamefont {Meurer}\ \emph {et~al.}(2017)\citenamefont {Meurer},
  \citenamefont {Smith}, \citenamefont {Paprocki}, \citenamefont {{\v
  C}ert{\'{\i}}k}, \citenamefont {Kirpichev}, \citenamefont {Rocklin},
  \citenamefont {Kumar}, \citenamefont {Ivanov}, \citenamefont {Moore},
  \citenamefont {Singh}, \citenamefont {Rathnayake}, \citenamefont {Vig},
  \citenamefont {Granger}, \citenamefont {Muller}, \citenamefont {Bonazzi},
  \citenamefont {Gupta}, \citenamefont {Vats}, \citenamefont {Johansson},
  \citenamefont {Pedregosa}, \citenamefont {Curry}, \citenamefont {Terrel},
  \citenamefont {Rou{\v c}ka}, \citenamefont {Saboo}, \citenamefont {Fernando},
  \citenamefont {Kulal}, \citenamefont {Cimrman},\ and\ \citenamefont
  {Scopatz}}]{SymPy2017}%
  \BibitemOpen
  \bibfield  {author} {\bibinfo {author} {\bibfnamefont {A.}~\bibnamefont
  {Meurer}}, \bibinfo {author} {\bibfnamefont {C.~P.}\ \bibnamefont {Smith}},
  \bibinfo {author} {\bibfnamefont {M.}~\bibnamefont {Paprocki}}, \bibinfo
  {author} {\bibfnamefont {O.}~\bibnamefont {{\v C}ert{\'{\i}}k}}, \bibinfo
  {author} {\bibfnamefont {S.~B.}\ \bibnamefont {Kirpichev}}, \bibinfo {author}
  {\bibfnamefont {M.}~\bibnamefont {Rocklin}}, \bibinfo {author} {\bibfnamefont
  {A.}~\bibnamefont {Kumar}}, \bibinfo {author} {\bibfnamefont
  {S.}~\bibnamefont {Ivanov}}, \bibinfo {author} {\bibfnamefont {J.~K.}\
  \bibnamefont {Moore}}, \bibinfo {author} {\bibfnamefont {S.}~\bibnamefont
  {Singh}}, \bibinfo {author} {\bibfnamefont {T.}~\bibnamefont {Rathnayake}},
  \bibinfo {author} {\bibfnamefont {S.}~\bibnamefont {Vig}}, \bibinfo {author}
  {\bibfnamefont {B.~E.}\ \bibnamefont {Granger}}, \bibinfo {author}
  {\bibfnamefont {R.~P.}\ \bibnamefont {Muller}}, \bibinfo {author}
  {\bibfnamefont {F.}~\bibnamefont {Bonazzi}}, \bibinfo {author} {\bibfnamefont
  {H.}~\bibnamefont {Gupta}}, \bibinfo {author} {\bibfnamefont
  {S.}~\bibnamefont {Vats}}, \bibinfo {author} {\bibfnamefont {F.}~\bibnamefont
  {Johansson}}, \bibinfo {author} {\bibfnamefont {F.}~\bibnamefont
  {Pedregosa}}, \bibinfo {author} {\bibfnamefont {M.~J.}\ \bibnamefont
  {Curry}}, \bibinfo {author} {\bibfnamefont {A.~R.}\ \bibnamefont {Terrel}},
  \bibinfo {author} {\bibfnamefont {{\v S}.}~\bibnamefont {Rou{\v c}ka}},
  \bibinfo {author} {\bibfnamefont {A.}~\bibnamefont {Saboo}}, \bibinfo
  {author} {\bibfnamefont {I.}~\bibnamefont {Fernando}}, \bibinfo {author}
  {\bibfnamefont {S.}~\bibnamefont {Kulal}}, \bibinfo {author} {\bibfnamefont
  {R.}~\bibnamefont {Cimrman}},\ and\ \bibinfo {author} {\bibfnamefont
  {A.}~\bibnamefont {Scopatz}},\ }\bibfield  {title} {\bibinfo {title}
  {{SymPy}: symbolic computing in {Python}},\ }\href
  {https://doi.org/10.7717/peerj-cs.103} {\bibfield  {journal} {\bibinfo
  {journal} {PeerJ Comput. Sci.}\ }\textbf {\bibinfo {volume} {3}},\ \bibinfo
  {pages} {e103} (\bibinfo {year} {2017})}\BibitemShut {NoStop}%
\bibitem [{\citenamefont {Schmidt}(2002)}]{Schmidt2002}%
  \BibitemOpen
  \bibfield  {author} {\bibinfo {author} {\bibfnamefont {W.}~\bibnamefont
  {Schmidt}},\ }\bibfield  {title} {\bibinfo {title} {Celestial mechanics in
  {Kerr} spacetime},\ }\href {https://doi.org/10.1088/0264-9381/19/10/314}
  {\bibfield  {journal} {\bibinfo  {journal} {Classical and Quantum Gravity}\
  }\textbf {\bibinfo {volume} {19}},\ \bibinfo {pages} {2743} (\bibinfo {year}
  {2002})},\ \Eprint {https://arxiv.org/abs/gr-qc/0202090}
  {arXiv:gr-qc/0202090} \BibitemShut {NoStop}%
\bibitem [{\citenamefont {Drasco}\ and\ \citenamefont
  {Hughes}(2004)}]{DrascoHughes2004}%
  \BibitemOpen
  \bibfield  {author} {\bibinfo {author} {\bibfnamefont {S.}~\bibnamefont
  {Drasco}}\ and\ \bibinfo {author} {\bibfnamefont {S.~A.}\ \bibnamefont
  {Hughes}},\ }\bibfield  {title} {\bibinfo {title} {Rotating black hole orbit
  functionals in the frequency domain},\ }\href
  {https://doi.org/10.1103/PhysRevD.69.044015} {\bibfield  {journal} {\bibinfo
  {journal} {Physical Review D}\ }\textbf {\bibinfo {volume} {69}},\ \bibinfo
  {pages} {044015} (\bibinfo {year} {2004})},\ \Eprint
  {https://arxiv.org/abs/astro-ph/0308479} {arXiv:astro-ph/0308479}
  \BibitemShut {NoStop}%
\bibitem [{\citenamefont {Fujita}\ and\ \citenamefont
  {Hikida}(2009)}]{FujitaHikida2009}%
  \BibitemOpen
  \bibfield  {author} {\bibinfo {author} {\bibfnamefont {R.}~\bibnamefont
  {Fujita}}\ and\ \bibinfo {author} {\bibfnamefont {W.}~\bibnamefont
  {Hikida}},\ }\bibfield  {title} {\bibinfo {title} {Analytical solutions of
  bound timelike geodesic orbits in {Kerr} spacetime},\ }\href
  {https://doi.org/10.1088/0264-9381/26/13/135002} {\bibfield  {journal}
  {\bibinfo  {journal} {Classical and Quantum Gravity}\ }\textbf {\bibinfo
  {volume} {26}},\ \bibinfo {pages} {135002} (\bibinfo {year} {2009})},\
  \Eprint {https://arxiv.org/abs/0906.1420} {arXiv:0906.1420} \BibitemShut
  {NoStop}%
\bibitem [{\citenamefont {Park}\ and\ \citenamefont
  {Nasipak}(2024)}]{KerrGeoPy}%
  \BibitemOpen
  \bibfield  {author} {\bibinfo {author} {\bibfnamefont {S.}~\bibnamefont
  {Park}}\ and\ \bibinfo {author} {\bibfnamefont {Z.}~\bibnamefont {Nasipak}},\
  }\bibfield  {title} {\bibinfo {title} {{KerrGeoPy}: A {Python} package for
  computing timelike geodesics in {Kerr} spacetime},\ }\href
  {https://doi.org/10.21105/joss.06587} {\bibfield  {journal} {\bibinfo
  {journal} {Journal of Open Source Software}\ }\textbf {\bibinfo {volume}
  {9}},\ \bibinfo {pages} {6587} (\bibinfo {year} {2024})},\ \Eprint
  {https://arxiv.org/abs/2406.01413} {arXiv:2406.01413} \BibitemShut {NoStop}%
\bibitem [{\citenamefont {Nasipak}(2026{\natexlab{a}})}]{pybhpt}%
  \BibitemOpen
  \bibfield  {author} {\bibinfo {author} {\bibfnamefont {Z.}~\bibnamefont
  {Nasipak}},\ }\href {https://doi.org/10.5281/zenodo.24181089} {\bibinfo
  {title} {{pybhpt}, version {1.1.1}}},\ \bibinfo {howpublished} {Zenodo}
  (\bibinfo {year} {2026}{\natexlab{a}})\BibitemShut {NoStop}%
\bibitem [{\citenamefont {Flanagan}\ and\ \citenamefont
  {Hinderer}(2012)}]{FlanaganHinderer2012}%
  \BibitemOpen
  \bibfield  {author} {\bibinfo {author} {\bibfnamefont {{\'E}.~{\'E}.}\
  \bibnamefont {Flanagan}}\ and\ \bibinfo {author} {\bibfnamefont
  {T.}~\bibnamefont {Hinderer}},\ }\bibfield  {title} {\bibinfo {title}
  {Transient resonances in the inspirals of point particles into black holes},\
  }\href {https://doi.org/10.1103/PhysRevLett.109.071102} {\bibfield  {journal}
  {\bibinfo  {journal} {Physical Review Letters}\ }\textbf {\bibinfo {volume}
  {109}},\ \bibinfo {pages} {071102} (\bibinfo {year} {2012})},\ \Eprint
  {https://arxiv.org/abs/1009.4923} {arXiv:1009.4923} \BibitemShut {NoStop}%
\bibitem [{\citenamefont {Nasipak}(2026{\natexlab{b}})}]{Nasipak2026}%
  \BibitemOpen
  \bibfield  {author} {\bibinfo {author} {\bibfnamefont {Z.}~\bibnamefont
  {Nasipak}},\ }\bibfield  {title} {\bibinfo {title} {Metric reconstruction and
  the {Hamiltonian} for eccentric, precessing binaries in the small-mass-ratio
  limit},\ }\href {https://doi.org/10.1103/7zkx-vbg9} {\bibfield  {journal}
  {\bibinfo  {journal} {Physical Review D}\ }\textbf {\bibinfo {volume}
  {113}},\ \bibinfo {pages} {124051} (\bibinfo {year} {2026}{\natexlab{b}})},\
  \Eprint {https://arxiv.org/abs/2507.07746} {arXiv:2507.07746} \BibitemShut
  {NoStop}%
\bibitem [{\citenamefont {Warburton}\ \emph {et~al.}(2021)\citenamefont
  {Warburton}, \citenamefont {Pound}, \citenamefont {Wardell}, \citenamefont
  {Miller},\ and\ \citenamefont {Durkan}}]{Warburton:2021kwk}%
  \BibitemOpen
  \bibfield  {author} {\bibinfo {author} {\bibfnamefont {N.}~\bibnamefont
  {Warburton}}, \bibinfo {author} {\bibfnamefont {A.}~\bibnamefont {Pound}},
  \bibinfo {author} {\bibfnamefont {B.}~\bibnamefont {Wardell}}, \bibinfo
  {author} {\bibfnamefont {J.}~\bibnamefont {Miller}},\ and\ \bibinfo {author}
  {\bibfnamefont {L.}~\bibnamefont {Durkan}},\ }\bibfield  {title} {\bibinfo
  {title} {{Gravitational-Wave Energy Flux for Compact Binaries through Second
  Order in the Mass Ratio}},\ }\href
  {https://doi.org/10.1103/PhysRevLett.127.151102} {\bibfield  {journal}
  {\bibinfo  {journal} {Phys. Rev. Lett.}\ }\textbf {\bibinfo {volume} {127}},\
  \bibinfo {pages} {151102} (\bibinfo {year} {2021})},\ \Eprint
  {https://arxiv.org/abs/2107.01298} {arXiv:2107.01298 [gr-qc]} \BibitemShut
  {NoStop}%
\bibitem [{\citenamefont {Drasco}\ and\ \citenamefont
  {Hughes}(2006)}]{DrascoHughes2006}%
  \BibitemOpen
  \bibfield  {author} {\bibinfo {author} {\bibfnamefont {S.}~\bibnamefont
  {Drasco}}\ and\ \bibinfo {author} {\bibfnamefont {S.~A.}\ \bibnamefont
  {Hughes}},\ }\bibfield  {title} {\bibinfo {title} {Gravitational wave
  snapshots of generic extreme mass ratio inspirals},\ }\href
  {https://doi.org/10.1103/PhysRevD.73.024027} {\bibfield  {journal} {\bibinfo
  {journal} {Physical Review D}\ }\textbf {\bibinfo {volume} {73}},\ \bibinfo
  {pages} {024027} (\bibinfo {year} {2006})},\ \Eprint
  {https://arxiv.org/abs/gr-qc/0509101} {arXiv:gr-qc/0509101} \BibitemShut
  {NoStop}%
\bibitem [{\citenamefont {Fujita}\ \emph {et~al.}(2009)\citenamefont {Fujita},
  \citenamefont {Hikida},\ and\ \citenamefont
  {Tagoshi}}]{FujitaHikidaTagoshi2009}%
  \BibitemOpen
  \bibfield  {author} {\bibinfo {author} {\bibfnamefont {R.}~\bibnamefont
  {Fujita}}, \bibinfo {author} {\bibfnamefont {W.}~\bibnamefont {Hikida}},\
  and\ \bibinfo {author} {\bibfnamefont {H.}~\bibnamefont {Tagoshi}},\
  }\bibfield  {title} {\bibinfo {title} {An efficient numerical method for
  computing gravitational waves induced by a particle moving on eccentric
  inclined orbits around a {Kerr} black hole},\ }\href
  {https://doi.org/10.1143/PTP.121.843} {\bibfield  {journal} {\bibinfo
  {journal} {Progress of Theoretical Physics}\ }\textbf {\bibinfo {volume}
  {121}},\ \bibinfo {pages} {843} (\bibinfo {year} {2009})},\ \Eprint
  {https://arxiv.org/abs/0904.3810} {arXiv:0904.3810} \BibitemShut {NoStop}%
\bibitem [{BHP(nd)}]{BHPToolkit}%
  \BibitemOpen
  \href {https://bhptoolkit.org/} {\bibinfo {title} {{Black Hole Perturbation
  Toolkit}}},\ \bibinfo {howpublished}
  {(\href{https://bhptoolkit.org/}{bhptoolkit.org})} (\bibinfo {year}
  {{n.d.}})\BibitemShut {NoStop}%
\bibitem [{\citenamefont {Bradbury}\ \emph {et~al.}(2018)\citenamefont
  {Bradbury}, \citenamefont {Frostig}, \citenamefont {Hawkins}, \citenamefont
  {Johnson}, \citenamefont {Katariya}, \citenamefont {Leary}, \citenamefont
  {Maclaurin}, \citenamefont {Necula}, \citenamefont {Paszke}, \citenamefont
  {VanderPlas}, \citenamefont {Wanderman-Milne},\ and\ \citenamefont
  {Zhang}}]{JAX}%
  \BibitemOpen
  \bibfield  {author} {\bibinfo {author} {\bibfnamefont {J.}~\bibnamefont
  {Bradbury}}, \bibinfo {author} {\bibfnamefont {R.}~\bibnamefont {Frostig}},
  \bibinfo {author} {\bibfnamefont {P.}~\bibnamefont {Hawkins}}, \bibinfo
  {author} {\bibfnamefont {M.~J.}\ \bibnamefont {Johnson}}, \bibinfo {author}
  {\bibfnamefont {Y.}~\bibnamefont {Katariya}}, \bibinfo {author}
  {\bibfnamefont {C.}~\bibnamefont {Leary}}, \bibinfo {author} {\bibfnamefont
  {D.}~\bibnamefont {Maclaurin}}, \bibinfo {author} {\bibfnamefont
  {G.}~\bibnamefont {Necula}}, \bibinfo {author} {\bibfnamefont
  {A.}~\bibnamefont {Paszke}}, \bibinfo {author} {\bibfnamefont
  {J.}~\bibnamefont {VanderPlas}}, \bibinfo {author} {\bibfnamefont
  {S.}~\bibnamefont {Wanderman-Milne}},\ and\ \bibinfo {author} {\bibfnamefont
  {Q.}~\bibnamefont {Zhang}},\ }\href {https://github.com/jax-ml/jax} {\bibinfo
  {title} {{JAX}: Composable transformations of {Python+NumPy} programs}}
  (\bibinfo {year} {2018})\BibitemShut {NoStop}%
\bibitem [{\citenamefont {Virtanen}\ \emph {et~al.}(2020)\citenamefont
  {Virtanen}, \citenamefont {Gommers}, \citenamefont {Oliphant}, \citenamefont
  {Haberland}, \citenamefont {Reddy}, \citenamefont {Cournapeau}, \citenamefont
  {Burovski}, \citenamefont {Peterson}, \citenamefont {Weckesser},
  \citenamefont {Bright}, \citenamefont {van~der Walt}, \citenamefont {Brett},
  \citenamefont {Wilson}, \citenamefont {Millman}, \citenamefont {Mayorov},
  \citenamefont {Nelson}, \citenamefont {Jones}, \citenamefont {Kern},
  \citenamefont {Larson}, \citenamefont {Carey}, \citenamefont {Polat},
  \citenamefont {Feng}, \citenamefont {Moore}, \citenamefont {VanderPlas},
  \citenamefont {Laxalde}, \citenamefont {Perktold}, \citenamefont {Cimrman},
  \citenamefont {Henriksen}, \citenamefont {Quintero}, \citenamefont {Harris},
  \citenamefont {Archibald}, \citenamefont {Ribeiro}, \citenamefont
  {Pedregosa}, \citenamefont {van Mulbregt},\ and\ \citenamefont {{SciPy 1.0
  Contributors}}}]{SciPy2020}%
  \BibitemOpen
  \bibfield  {author} {\bibinfo {author} {\bibfnamefont {P.}~\bibnamefont
  {Virtanen}}, \bibinfo {author} {\bibfnamefont {R.}~\bibnamefont {Gommers}},
  \bibinfo {author} {\bibfnamefont {T.~E.}\ \bibnamefont {Oliphant}}, \bibinfo
  {author} {\bibfnamefont {M.}~\bibnamefont {Haberland}}, \bibinfo {author}
  {\bibfnamefont {T.}~\bibnamefont {Reddy}}, \bibinfo {author} {\bibfnamefont
  {D.}~\bibnamefont {Cournapeau}}, \bibinfo {author} {\bibfnamefont
  {E.}~\bibnamefont {Burovski}}, \bibinfo {author} {\bibfnamefont
  {P.}~\bibnamefont {Peterson}}, \bibinfo {author} {\bibfnamefont
  {W.}~\bibnamefont {Weckesser}}, \bibinfo {author} {\bibfnamefont
  {J.}~\bibnamefont {Bright}}, \bibinfo {author} {\bibfnamefont {S.~J.}\
  \bibnamefont {van~der Walt}}, \bibinfo {author} {\bibfnamefont
  {M.}~\bibnamefont {Brett}}, \bibinfo {author} {\bibfnamefont
  {J.}~\bibnamefont {Wilson}}, \bibinfo {author} {\bibfnamefont {K.~J.}\
  \bibnamefont {Millman}}, \bibinfo {author} {\bibfnamefont {N.}~\bibnamefont
  {Mayorov}}, \bibinfo {author} {\bibfnamefont {A.~R.~J.}\ \bibnamefont
  {Nelson}}, \bibinfo {author} {\bibfnamefont {E.}~\bibnamefont {Jones}},
  \bibinfo {author} {\bibfnamefont {R.}~\bibnamefont {Kern}}, \bibinfo {author}
  {\bibfnamefont {E.}~\bibnamefont {Larson}}, \bibinfo {author} {\bibfnamefont
  {C.~J.}\ \bibnamefont {Carey}}, \bibinfo {author} {\bibfnamefont
  {{\.I}.}~\bibnamefont {Polat}}, \bibinfo {author} {\bibfnamefont
  {Y.}~\bibnamefont {Feng}}, \bibinfo {author} {\bibfnamefont {E.~W.}\
  \bibnamefont {Moore}}, \bibinfo {author} {\bibfnamefont {J.}~\bibnamefont
  {VanderPlas}}, \bibinfo {author} {\bibfnamefont {D.}~\bibnamefont {Laxalde}},
  \bibinfo {author} {\bibfnamefont {J.}~\bibnamefont {Perktold}}, \bibinfo
  {author} {\bibfnamefont {R.}~\bibnamefont {Cimrman}}, \bibinfo {author}
  {\bibfnamefont {I.}~\bibnamefont {Henriksen}}, \bibinfo {author}
  {\bibfnamefont {E.~A.}\ \bibnamefont {Quintero}}, \bibinfo {author}
  {\bibfnamefont {C.~R.}\ \bibnamefont {Harris}}, \bibinfo {author}
  {\bibfnamefont {A.~M.}\ \bibnamefont {Archibald}}, \bibinfo {author}
  {\bibfnamefont {A.~H.}\ \bibnamefont {Ribeiro}}, \bibinfo {author}
  {\bibfnamefont {F.}~\bibnamefont {Pedregosa}}, \bibinfo {author}
  {\bibfnamefont {P.}~\bibnamefont {van Mulbregt}},\ and\ \bibinfo {author}
  {\bibnamefont {{SciPy 1.0 Contributors}}},\ }\bibfield  {title} {\bibinfo
  {title} {{SciPy} 1.0: fundamental algorithms for scientific computing in
  {Python}},\ }\href {https://doi.org/10.1038/s41592-019-0686-2} {\bibfield
  {journal} {\bibinfo  {journal} {Nature Methods}\ }\textbf {\bibinfo {volume}
  {17}},\ \bibinfo {pages} {261} (\bibinfo {year} {2020})},\ \Eprint
  {https://arxiv.org/abs/1907.10121} {arXiv:1907.10121} \BibitemShut {NoStop}%
\bibitem [{\citenamefont {Teukolsky}(1973)}]{Teukolsky1973}%
  \BibitemOpen
  \bibfield  {author} {\bibinfo {author} {\bibfnamefont {S.~A.}\ \bibnamefont
  {Teukolsky}},\ }\bibfield  {title} {\bibinfo {title} {Perturbations of a
  rotating black hole. {I}. {F}undamental equations for gravitational,
  electromagnetic, and neutrino-field perturbations},\ }\href
  {https://doi.org/10.1086/152444} {\bibfield  {journal} {\bibinfo  {journal}
  {The Astrophysical Journal}\ }\textbf {\bibinfo {volume} {185}},\ \bibinfo
  {pages} {635} (\bibinfo {year} {1973})}\BibitemShut {NoStop}%
\bibitem [{\citenamefont {Sundararajan}\ \emph {et~al.}(2007)\citenamefont
  {Sundararajan}, \citenamefont {Khanna},\ and\ \citenamefont
  {Hughes}}]{Sundararajan2007}%
  \BibitemOpen
  \bibfield  {author} {\bibinfo {author} {\bibfnamefont {P.~A.}\ \bibnamefont
  {Sundararajan}}, \bibinfo {author} {\bibfnamefont {G.}~\bibnamefont
  {Khanna}},\ and\ \bibinfo {author} {\bibfnamefont {S.~A.}\ \bibnamefont
  {Hughes}},\ }\bibfield  {title} {\bibinfo {title} {Towards adiabatic
  waveforms for inspiral into {Kerr} black holes: A new model of the source for
  the time domain perturbation equation},\ }\href
  {https://doi.org/10.1103/PhysRevD.76.104005} {\bibfield  {journal} {\bibinfo
  {journal} {Physical Review D}\ }\textbf {\bibinfo {volume} {76}},\ \bibinfo
  {pages} {104005} (\bibinfo {year} {2007})},\ \Eprint
  {https://arxiv.org/abs/gr-qc/0703028} {arXiv:gr-qc/0703028} \BibitemShut
  {NoStop}%
\bibitem [{\citenamefont {Sundararajan}\ \emph {et~al.}(2008)\citenamefont
  {Sundararajan}, \citenamefont {Khanna}, \citenamefont {Hughes},\ and\
  \citenamefont {Drasco}}]{Sundararajan2008}%
  \BibitemOpen
  \bibfield  {author} {\bibinfo {author} {\bibfnamefont {P.~A.}\ \bibnamefont
  {Sundararajan}}, \bibinfo {author} {\bibfnamefont {G.}~\bibnamefont
  {Khanna}}, \bibinfo {author} {\bibfnamefont {S.~A.}\ \bibnamefont {Hughes}},\
  and\ \bibinfo {author} {\bibfnamefont {S.}~\bibnamefont {Drasco}},\
  }\bibfield  {title} {\bibinfo {title} {Towards adiabatic waveforms for
  inspiral into {Kerr} black holes. {II}. {D}ynamical sources and generic
  orbits},\ }\href {https://doi.org/10.1103/PhysRevD.78.024022} {\bibfield
  {journal} {\bibinfo  {journal} {Physical Review D}\ }\textbf {\bibinfo
  {volume} {78}},\ \bibinfo {pages} {024022} (\bibinfo {year} {2008})},\
  \Eprint {https://arxiv.org/abs/0803.0317} {arXiv:0803.0317} \BibitemShut
  {NoStop}%
\bibitem [{\citenamefont {Cardoso}\ \emph
  {et~al.}(2022{\natexlab{b}})\citenamefont {Cardoso}, \citenamefont
  {Destounis}, \citenamefont {Duque}, \citenamefont {Macedo},\ and\
  \citenamefont {Maselli}}]{Cardoso:2021wlq}%
  \BibitemOpen
  \bibfield  {author} {\bibinfo {author} {\bibfnamefont {V.}~\bibnamefont
  {Cardoso}}, \bibinfo {author} {\bibfnamefont {K.}~\bibnamefont {Destounis}},
  \bibinfo {author} {\bibfnamefont {F.}~\bibnamefont {Duque}}, \bibinfo
  {author} {\bibfnamefont {R.~P.}\ \bibnamefont {Macedo}},\ and\ \bibinfo
  {author} {\bibfnamefont {A.}~\bibnamefont {Maselli}},\ }\bibfield  {title}
  {\bibinfo {title} {{Black holes in galaxies: Environmental impact on
  gravitational-wave generation and propagation}},\ }\href
  {https://doi.org/10.1103/PhysRevD.105.L061501} {\bibfield  {journal}
  {\bibinfo  {journal} {Physical Review D}\ }\textbf {\bibinfo {volume}
  {105}},\ \bibinfo {pages} {L061501} (\bibinfo {year} {2022}{\natexlab{b}})},\
  \Eprint {https://arxiv.org/abs/2109.00005} {arXiv:2109.00005 [gr-qc]}
  \BibitemShut {NoStop}%
\bibitem [{\citenamefont {Dyson}\ \emph {et~al.}(2025)\citenamefont {Dyson},
  \citenamefont {Spieksma}, \citenamefont {Brito}, \citenamefont {{van de
  Meent}},\ and\ \citenamefont {Dolan}}]{Dyson2025}%
  \BibitemOpen
  \bibfield  {author} {\bibinfo {author} {\bibfnamefont {C.}~\bibnamefont
  {Dyson}}, \bibinfo {author} {\bibfnamefont {T.~F.~M.}\ \bibnamefont
  {Spieksma}}, \bibinfo {author} {\bibfnamefont {R.}~\bibnamefont {Brito}},
  \bibinfo {author} {\bibfnamefont {M.}~\bibnamefont {{van de Meent}}},\ and\
  \bibinfo {author} {\bibfnamefont {S.}~\bibnamefont {Dolan}},\ }\bibfield
  {title} {\bibinfo {title} {Environmental effects in extreme-mass-ratio
  inspirals: Perturbations to the environment in {Kerr} spacetimes},\ }\href
  {https://doi.org/10.1103/PhysRevLett.134.211403} {\bibfield  {journal}
  {\bibinfo  {journal} {Phys. Rev. Lett.}\ }\textbf {\bibinfo {volume} {134}},\
  \bibinfo {pages} {211403} (\bibinfo {year} {2025})},\ \Eprint
  {https://arxiv.org/abs/2501.09806} {arXiv:2501.09806 [gr-qc]} \BibitemShut
  {NoStop}%
\bibitem [{\citenamefont {Ripley}(2022)}]{Ripley2022}%
  \BibitemOpen
  \bibfield  {author} {\bibinfo {author} {\bibfnamefont {J.~L.}\ \bibnamefont
  {Ripley}},\ }\bibfield  {title} {\bibinfo {title} {Computing the quasinormal
  modes and eigenfunctions for the {Teukolsky} equation using horizon
  penetrating, hyperboloidally compactified coordinates},\ }\href
  {https://doi.org/10.1088/1361-6382/ac776d} {\bibfield  {journal} {\bibinfo
  {journal} {Classical and Quantum Gravity}\ }\textbf {\bibinfo {volume}
  {39}},\ \bibinfo {pages} {145009} (\bibinfo {year} {2022})},\ \Eprint
  {https://arxiv.org/abs/2202.03837} {arXiv:2202.03837} \BibitemShut {NoStop}%
\bibitem [{\citenamefont {Vaswani}\ \emph {et~al.}(2026)\citenamefont
  {Vaswani}, \citenamefont {Barack}, \citenamefont {Long},\ and\ \citenamefont
  {Macedo}}]{Vaswani2026}%
  \BibitemOpen
  \bibfield  {author} {\bibinfo {author} {\bibfnamefont {A.}~\bibnamefont
  {Vaswani}}, \bibinfo {author} {\bibfnamefont {L.}~\bibnamefont {Barack}},
  \bibinfo {author} {\bibfnamefont {O.}~\bibnamefont {Long}},\ and\ \bibinfo
  {author} {\bibfnamefont {R.~P.}\ \bibnamefont {Macedo}},\ }\bibfield  {title}
  {\bibinfo {title} {Time-domain framework for the {Teukolsky} equation with a
  particle source using comoving hyperboloidal coordinates},\ }\href
  {https://doi.org/10.1103/2t8s-g9h3} {\bibfield  {journal} {\bibinfo
  {journal} {Physical Review D}\ }\textbf {\bibinfo {volume} {114}},\ \bibinfo
  {pages} {084073} (\bibinfo {year} {2026})},\ \Eprint
  {https://arxiv.org/abs/2606.26339} {arXiv:2606.26339} \BibitemShut {NoStop}%
\bibitem [{\citenamefont {Mano}\ \emph {et~al.}(1996)\citenamefont {Mano},
  \citenamefont {Suzuki},\ and\ \citenamefont
  {Takasugi}}]{ManoSuzukiTakasugi1996}%
  \BibitemOpen
  \bibfield  {author} {\bibinfo {author} {\bibfnamefont {S.}~\bibnamefont
  {Mano}}, \bibinfo {author} {\bibfnamefont {H.}~\bibnamefont {Suzuki}},\ and\
  \bibinfo {author} {\bibfnamefont {E.}~\bibnamefont {Takasugi}},\ }\bibfield
  {title} {\bibinfo {title} {Analytic solutions of the {Teukolsky} equation and
  their low frequency expansions},\ }\href
  {https://doi.org/10.1143/PTP.95.1079} {\bibfield  {journal} {\bibinfo
  {journal} {Progress of Theoretical Physics}\ }\textbf {\bibinfo {volume}
  {95}},\ \bibinfo {pages} {1079} (\bibinfo {year} {1996})},\ \Eprint
  {https://arxiv.org/abs/gr-qc/9603020} {arXiv:gr-qc/9603020} \BibitemShut
  {NoStop}%
\bibitem [{\citenamefont {Fujita}\ and\ \citenamefont
  {Tagoshi}(2004)}]{FujitaTagoshi2004}%
  \BibitemOpen
  \bibfield  {author} {\bibinfo {author} {\bibfnamefont {R.}~\bibnamefont
  {Fujita}}\ and\ \bibinfo {author} {\bibfnamefont {H.}~\bibnamefont
  {Tagoshi}},\ }\bibfield  {title} {\bibinfo {title} {New numerical methods to
  evaluate homogeneous solutions of the {Teukolsky} equation},\ }\href
  {https://doi.org/10.1143/PTP.112.415} {\bibfield  {journal} {\bibinfo
  {journal} {Progress of Theoretical Physics}\ }\textbf {\bibinfo {volume}
  {112}},\ \bibinfo {pages} {415} (\bibinfo {year} {2004})},\ \Eprint
  {https://arxiv.org/abs/gr-qc/0410018} {arXiv:gr-qc/0410018} \BibitemShut
  {NoStop}%
\bibitem [{\citenamefont {Teukolsky}\ and\ \citenamefont
  {Press}(1974)}]{TeukolskyPress1974}%
  \BibitemOpen
  \bibfield  {author} {\bibinfo {author} {\bibfnamefont {S.~A.}\ \bibnamefont
  {Teukolsky}}\ and\ \bibinfo {author} {\bibfnamefont {W.~H.}\ \bibnamefont
  {Press}},\ }\bibfield  {title} {\bibinfo {title} {Perturbations of a rotating
  black hole. {III}. {I}nteraction of the hole with gravitational and
  electromagnetic radiation},\ }\href {https://doi.org/10.1086/153180}
  {\bibfield  {journal} {\bibinfo  {journal} {The Astrophysical Journal}\
  }\textbf {\bibinfo {volume} {193}},\ \bibinfo {pages} {443} (\bibinfo {year}
  {1974})}\BibitemShut {NoStop}%
\bibitem [{\citenamefont {Ripley}(2023)}]{TeukEvolution}%
  \BibitemOpen
  \bibfield  {author} {\bibinfo {author} {\bibfnamefont {J.~L.}\ \bibnamefont
  {Ripley}},\ }\href {https://github.com/JLRipley314/TeukEvolution.jl}
  {\bibinfo {title} {{TeukEvolution.jl}}} (\bibinfo {year} {2023})\BibitemShut
  {NoStop}%
\bibitem [{\citenamefont {Zhu}\ \emph {et~al.}(2024)\citenamefont {Zhu},
  \citenamefont {Ripley}, \citenamefont {C{\'a}rdenas-Avenda{\~n}o},\ and\
  \citenamefont {Pretorius}}]{Zhu:2023mzv}%
  \BibitemOpen
  \bibfield  {author} {\bibinfo {author} {\bibfnamefont {H.}~\bibnamefont
  {Zhu}}, \bibinfo {author} {\bibfnamefont {J.~L.}\ \bibnamefont {Ripley}},
  \bibinfo {author} {\bibfnamefont {A.}~\bibnamefont
  {C{\'a}rdenas-Avenda{\~n}o}},\ and\ \bibinfo {author} {\bibfnamefont
  {F.}~\bibnamefont {Pretorius}},\ }\bibfield  {title} {\bibinfo {title}
  {{Challenges in quasinormal mode extraction: Perspectives from numerical
  solutions to the Teukolsky equation}},\ }\href
  {https://doi.org/10.1103/PhysRevD.109.044010} {\bibfield  {journal} {\bibinfo
   {journal} {Phys. Rev. D}\ }\textbf {\bibinfo {volume} {109}},\ \bibinfo
  {pages} {044010} (\bibinfo {year} {2024})},\ \Eprint
  {https://arxiv.org/abs/2309.13204} {arXiv:2309.13204 [gr-qc]} \BibitemShut
  {NoStop}%
\bibitem [{\citenamefont {Bezanson}\ \emph {et~al.}(2017)\citenamefont
  {Bezanson}, \citenamefont {Edelman}, \citenamefont {Karpinski},\ and\
  \citenamefont {Shah}}]{Julia2017}%
  \BibitemOpen
  \bibfield  {author} {\bibinfo {author} {\bibfnamefont {J.}~\bibnamefont
  {Bezanson}}, \bibinfo {author} {\bibfnamefont {A.}~\bibnamefont {Edelman}},
  \bibinfo {author} {\bibfnamefont {S.}~\bibnamefont {Karpinski}},\ and\
  \bibinfo {author} {\bibfnamefont {V.~B.}\ \bibnamefont {Shah}},\ }\bibfield
  {title} {\bibinfo {title} {{Julia}: A fresh approach to numerical
  computing},\ }\href {https://doi.org/10.1137/141000671} {\bibfield  {journal}
  {\bibinfo  {journal} {SIAM Rev.}\ }\textbf {\bibinfo {volume} {59}},\
  \bibinfo {pages} {65} (\bibinfo {year} {2017})}\BibitemShut {NoStop}%
\bibitem [{\citenamefont {{FastGaussQuadrature.jl
  contributors}}(2023)}]{FastGaussQuadrature}%
  \BibitemOpen
  \bibfield  {author} {\bibinfo {author} {\bibnamefont {{FastGaussQuadrature.jl
  contributors}}},\ }\href
  {https://github.com/JuliaApproximation/FastGaussQuadrature.jl/releases/tag/v0.5.1}
  {\bibinfo {title} {{FastGaussQuadrature.jl}, version {0.5.1}}},\ \bibinfo
  {howpublished} {GitHub release} (\bibinfo {year} {2023})\BibitemShut
  {NoStop}%
\bibitem [{\citenamefont {Clopper}\ and\ \citenamefont
  {Pearson}(1934)}]{ClopperPearson1934}%
  \BibitemOpen
  \bibfield  {author} {\bibinfo {author} {\bibfnamefont {C.~J.}\ \bibnamefont
  {Clopper}}\ and\ \bibinfo {author} {\bibfnamefont {E.~S.}\ \bibnamefont
  {Pearson}},\ }\bibfield  {title} {\bibinfo {title} {The use of confidence or
  fiducial limits illustrated in the case of the binomial},\ }\href
  {https://doi.org/10.1093/biomet/26.4.404} {\bibfield  {journal} {\bibinfo
  {journal} {Biometrika}\ }\textbf {\bibinfo {volume} {26}},\ \bibinfo {pages}
  {404} (\bibinfo {year} {1934})}\BibitemShut {NoStop}%
\bibitem [{\citenamefont {Barack}\ and\ \citenamefont
  {Cutler}(2004)}]{BarackCutler2004}%
  \BibitemOpen
  \bibfield  {author} {\bibinfo {author} {\bibfnamefont {L.}~\bibnamefont
  {Barack}}\ and\ \bibinfo {author} {\bibfnamefont {C.}~\bibnamefont
  {Cutler}},\ }\bibfield  {title} {\bibinfo {title} {{LISA} capture sources:
  Approximate waveforms, signal-to-noise ratios, and parameter estimation
  accuracy},\ }\href {https://doi.org/10.1103/PhysRevD.69.082005} {\bibfield
  {journal} {\bibinfo  {journal} {Physical Review D}\ }\textbf {\bibinfo
  {volume} {69}},\ \bibinfo {pages} {082005} (\bibinfo {year} {2004})},\
  \Eprint {https://arxiv.org/abs/gr-qc/0310125} {arXiv:gr-qc/0310125}
  \BibitemShut {NoStop}%
\bibitem [{\citenamefont {Chua}\ and\ \citenamefont
  {Gair}(2015)}]{ChuaGair2015}%
  \BibitemOpen
  \bibfield  {author} {\bibinfo {author} {\bibfnamefont {A.~J.~K.}\
  \bibnamefont {Chua}}\ and\ \bibinfo {author} {\bibfnamefont {J.~R.}\
  \bibnamefont {Gair}},\ }\bibfield  {title} {\bibinfo {title} {Improved
  analytic extreme-mass-ratio inspiral model for scoping out {eLISA} data
  analysis},\ }\href {https://doi.org/10.1088/0264-9381/32/23/232002}
  {\bibfield  {journal} {\bibinfo  {journal} {Classical and Quantum Gravity}\
  }\textbf {\bibinfo {volume} {32}},\ \bibinfo {pages} {232002} (\bibinfo
  {year} {2015})},\ \Eprint {https://arxiv.org/abs/1510.06245}
  {arXiv:1510.06245} \BibitemShut {NoStop}%
\bibitem [{\citenamefont {Chua}\ \emph {et~al.}(2021)\citenamefont {Chua},
  \citenamefont {Katz}, \citenamefont {Warburton},\ and\ \citenamefont
  {Hughes}}]{Chua2021}%
  \BibitemOpen
  \bibfield  {author} {\bibinfo {author} {\bibfnamefont {A.~J.~K.}\
  \bibnamefont {Chua}}, \bibinfo {author} {\bibfnamefont {M.~L.}\ \bibnamefont
  {Katz}}, \bibinfo {author} {\bibfnamefont {N.}~\bibnamefont {Warburton}},\
  and\ \bibinfo {author} {\bibfnamefont {S.~A.}\ \bibnamefont {Hughes}},\
  }\bibfield  {title} {\bibinfo {title} {Rapid generation of fully relativistic
  extreme-mass-ratio-inspiral waveform templates for {LISA} data analysis},\
  }\href {https://doi.org/10.1103/PhysRevLett.126.051102} {\bibfield  {journal}
  {\bibinfo  {journal} {Physical Review Letters}\ }\textbf {\bibinfo {volume}
  {126}},\ \bibinfo {pages} {051102} (\bibinfo {year} {2021})},\ \Eprint
  {https://arxiv.org/abs/2008.06071} {arXiv:2008.06071} \BibitemShut {NoStop}%
\bibitem [{\citenamefont {Katz}\ \emph {et~al.}(2021)\citenamefont {Katz},
  \citenamefont {Chua}, \citenamefont {Speri}, \citenamefont {Warburton},\ and\
  \citenamefont {Hughes}}]{Katz2021}%
  \BibitemOpen
  \bibfield  {author} {\bibinfo {author} {\bibfnamefont {M.~L.}\ \bibnamefont
  {Katz}}, \bibinfo {author} {\bibfnamefont {A.~J.~K.}\ \bibnamefont {Chua}},
  \bibinfo {author} {\bibfnamefont {L.}~\bibnamefont {Speri}}, \bibinfo
  {author} {\bibfnamefont {N.}~\bibnamefont {Warburton}},\ and\ \bibinfo
  {author} {\bibfnamefont {S.~A.}\ \bibnamefont {Hughes}},\ }\bibfield  {title}
  {\bibinfo {title} {Fast extreme-mass-ratio-inspiral waveforms: New tools for
  millihertz gravitational-wave data analysis},\ }\href
  {https://doi.org/10.1103/PhysRevD.104.064047} {\bibfield  {journal} {\bibinfo
   {journal} {Physical Review D}\ }\textbf {\bibinfo {volume} {104}},\ \bibinfo
  {pages} {064047} (\bibinfo {year} {2021})},\ \Eprint
  {https://arxiv.org/abs/2104.04582} {arXiv:2104.04582} \BibitemShut {NoStop}%
\bibitem [{\citenamefont {Hughes}\ \emph {et~al.}(2021)\citenamefont {Hughes},
  \citenamefont {Warburton}, \citenamefont {Khanna}, \citenamefont {Chua},\
  and\ \citenamefont {Katz}}]{Hughes2021}%
  \BibitemOpen
  \bibfield  {author} {\bibinfo {author} {\bibfnamefont {S.~A.}\ \bibnamefont
  {Hughes}}, \bibinfo {author} {\bibfnamefont {N.}~\bibnamefont {Warburton}},
  \bibinfo {author} {\bibfnamefont {G.}~\bibnamefont {Khanna}}, \bibinfo
  {author} {\bibfnamefont {A.~J.~K.}\ \bibnamefont {Chua}},\ and\ \bibinfo
  {author} {\bibfnamefont {M.~L.}\ \bibnamefont {Katz}},\ }\bibfield  {title}
  {\bibinfo {title} {Adiabatic waveforms for extreme mass-ratio inspirals via
  multivoice decomposition in time and frequency},\ }\href
  {https://doi.org/10.1103/PhysRevD.103.104014} {\bibfield  {journal} {\bibinfo
   {journal} {Physical Review D}\ }\textbf {\bibinfo {volume} {103}},\ \bibinfo
  {pages} {104014} (\bibinfo {year} {2021})},\ \Eprint
  {https://arxiv.org/abs/2102.02713} {arXiv:2102.02713} \BibitemShut {NoStop}%
\bibitem [{\citenamefont {Nasipak}(2024)}]{Nasipak2024}%
  \BibitemOpen
  \bibfield  {author} {\bibinfo {author} {\bibfnamefont {Z.}~\bibnamefont
  {Nasipak}},\ }\bibfield  {title} {\bibinfo {title} {Adiabatic gravitational
  waveform model for compact objects undergoing quasicircular inspirals into
  rotating massive black holes},\ }\href
  {https://doi.org/10.1103/PhysRevD.109.044020} {\bibfield  {journal} {\bibinfo
   {journal} {Physical Review D}\ }\textbf {\bibinfo {volume} {109}},\ \bibinfo
  {pages} {044020} (\bibinfo {year} {2024})},\ \Eprint
  {https://arxiv.org/abs/2310.19706} {arXiv:2310.19706} \BibitemShut {NoStop}%
\bibitem [{\citenamefont {Khalvati}\ \emph {et~al.}(2025)\citenamefont
  {Khalvati}, \citenamefont {Santini}, \citenamefont {Duque}, \citenamefont
  {Speri}, \citenamefont {Gair}, \citenamefont {Yang},\ and\ \citenamefont
  {Brito}}]{Khalvati:2024tzz}%
  \BibitemOpen
  \bibfield  {author} {\bibinfo {author} {\bibfnamefont {H.}~\bibnamefont
  {Khalvati}}, \bibinfo {author} {\bibfnamefont {A.}~\bibnamefont {Santini}},
  \bibinfo {author} {\bibfnamefont {F.}~\bibnamefont {Duque}}, \bibinfo
  {author} {\bibfnamefont {L.}~\bibnamefont {Speri}}, \bibinfo {author}
  {\bibfnamefont {J.}~\bibnamefont {Gair}}, \bibinfo {author} {\bibfnamefont
  {H.}~\bibnamefont {Yang}},\ and\ \bibinfo {author} {\bibfnamefont
  {R.}~\bibnamefont {Brito}},\ }\bibfield  {title} {\bibinfo {title} {{Impact
  of relativistic waveforms in LISA{\textquoteright}s science objectives with
  extreme-mass-ratio inspirals}},\ }\href
  {https://doi.org/10.1103/PhysRevD.111.082010} {\bibfield  {journal} {\bibinfo
   {journal} {Phys. Rev. D}\ }\textbf {\bibinfo {volume} {111}},\ \bibinfo
  {pages} {082010} (\bibinfo {year} {2025})},\ \Eprint
  {https://arxiv.org/abs/2410.17310} {arXiv:2410.17310 [gr-qc]} \BibitemShut
  {NoStop}%
\bibitem [{\citenamefont {Barausse}\ and\ \citenamefont
  {Rezzolla}(2008)}]{Barausse:2007dy}%
  \BibitemOpen
  \bibfield  {author} {\bibinfo {author} {\bibfnamefont {E.}~\bibnamefont
  {Barausse}}\ and\ \bibinfo {author} {\bibfnamefont {L.}~\bibnamefont
  {Rezzolla}},\ }\bibfield  {title} {\bibinfo {title} {{Influence of the
  hydrodynamic drag from an accretion torus on extreme mass-ratio inspirals}},\
  }\href {https://doi.org/10.1103/PhysRevD.77.104027} {\bibfield  {journal}
  {\bibinfo  {journal} {Phys. Rev. D}\ }\textbf {\bibinfo {volume} {77}},\
  \bibinfo {pages} {104027} (\bibinfo {year} {2008})},\ \Eprint
  {https://arxiv.org/abs/0711.4558} {arXiv:0711.4558 [gr-qc]} \BibitemShut
  {NoStop}%
\bibitem [{\citenamefont {Yunes}\ \emph {et~al.}(2011)\citenamefont {Yunes},
  \citenamefont {Kocsis}, \citenamefont {Loeb},\ and\ \citenamefont
  {Haiman}}]{Yunes2011}%
  \BibitemOpen
  \bibfield  {author} {\bibinfo {author} {\bibfnamefont {N.}~\bibnamefont
  {Yunes}}, \bibinfo {author} {\bibfnamefont {B.}~\bibnamefont {Kocsis}},
  \bibinfo {author} {\bibfnamefont {A.}~\bibnamefont {Loeb}},\ and\ \bibinfo
  {author} {\bibfnamefont {Z.}~\bibnamefont {Haiman}},\ }\bibfield  {title}
  {\bibinfo {title} {Imprint of accretion disk-induced migration on
  gravitational waves from extreme mass ratio inspirals},\ }\href
  {https://doi.org/10.1103/PhysRevLett.107.171103} {\bibfield  {journal}
  {\bibinfo  {journal} {Physical Review Letters}\ }\textbf {\bibinfo {volume}
  {107}},\ \bibinfo {pages} {171103} (\bibinfo {year} {2011})},\ \Eprint
  {https://arxiv.org/abs/1103.4609} {arXiv:1103.4609} \BibitemShut {NoStop}%
\bibitem [{\citenamefont {Kocsis}\ \emph {et~al.}(2011)\citenamefont {Kocsis},
  \citenamefont {Yunes},\ and\ \citenamefont {Loeb}}]{Kocsis2011}%
  \BibitemOpen
  \bibfield  {author} {\bibinfo {author} {\bibfnamefont {B.}~\bibnamefont
  {Kocsis}}, \bibinfo {author} {\bibfnamefont {N.}~\bibnamefont {Yunes}},\ and\
  \bibinfo {author} {\bibfnamefont {A.}~\bibnamefont {Loeb}},\ }\bibfield
  {title} {\bibinfo {title} {Observable signatures of extreme mass-ratio
  inspiral black hole binaries embedded in thin accretion disks},\ }\href
  {https://doi.org/10.1103/PhysRevD.84.024032} {\bibfield  {journal} {\bibinfo
  {journal} {Physical Review D}\ }\textbf {\bibinfo {volume} {84}},\ \bibinfo
  {pages} {024032} (\bibinfo {year} {2011})},\ \bibinfo {note} {erratum: Phys.
  Rev. D 86, 049907 (2012)},\ \Eprint {https://arxiv.org/abs/1104.2322}
  {arXiv:1104.2322} \BibitemShut {NoStop}%
\bibitem [{\citenamefont {Derdzinski}\ \emph {et~al.}(2019)\citenamefont
  {Derdzinski}, \citenamefont {D'Orazio}, \citenamefont {Duffell},
  \citenamefont {Haiman},\ and\ \citenamefont
  {MacFadyen}}]{Derdzinski:2018qzv}%
  \BibitemOpen
  \bibfield  {author} {\bibinfo {author} {\bibfnamefont {A.~M.}\ \bibnamefont
  {Derdzinski}}, \bibinfo {author} {\bibfnamefont {D.}~\bibnamefont
  {D'Orazio}}, \bibinfo {author} {\bibfnamefont {P.}~\bibnamefont {Duffell}},
  \bibinfo {author} {\bibfnamefont {Z.}~\bibnamefont {Haiman}},\ and\ \bibinfo
  {author} {\bibfnamefont {A.}~\bibnamefont {MacFadyen}},\ }\bibfield  {title}
  {\bibinfo {title} {{Probing gas disc physics with LISA: simulations of an
  intermediate mass ratio inspiral in an accretion disc}},\ }\href
  {https://doi.org/10.1093/mnras/stz1026} {\bibfield  {journal} {\bibinfo
  {journal} {Mon. Not. Roy. Astron. Soc.}\ }\textbf {\bibinfo {volume} {486}},\
  \bibinfo {pages} {2754} (\bibinfo {year} {2019})},\ \bibinfo {note}
  {[Erratum: Mon. Not. Roy. Astron. Soc. 489, 4860--4861 (2019),
  doi:10.1093/mnras/stz2435]},\ \Eprint {https://arxiv.org/abs/1810.03623}
  {arXiv:1810.03623 [astro-ph.HE]} \BibitemShut {NoStop}%
\bibitem [{\citenamefont {Derdzinski}\ \emph {et~al.}(2021)\citenamefont
  {Derdzinski}, \citenamefont {D'Orazio}, \citenamefont {Duffell},
  \citenamefont {Haiman},\ and\ \citenamefont
  {MacFadyen}}]{Derdzinski:2020wlw}%
  \BibitemOpen
  \bibfield  {author} {\bibinfo {author} {\bibfnamefont {A.}~\bibnamefont
  {Derdzinski}}, \bibinfo {author} {\bibfnamefont {D.}~\bibnamefont
  {D'Orazio}}, \bibinfo {author} {\bibfnamefont {P.}~\bibnamefont {Duffell}},
  \bibinfo {author} {\bibfnamefont {Z.}~\bibnamefont {Haiman}},\ and\ \bibinfo
  {author} {\bibfnamefont {A.}~\bibnamefont {MacFadyen}},\ }\bibfield  {title}
  {\bibinfo {title} {{Evolution of gas disc{\textendash}embedded intermediate
  mass ratio inspirals in the $LISA$ band}},\ }\href
  {https://doi.org/10.1093/mnras/staa3976} {\bibfield  {journal} {\bibinfo
  {journal} {Mon. Not. Roy. Astron. Soc.}\ }\textbf {\bibinfo {volume} {501}},\
  \bibinfo {pages} {3540} (\bibinfo {year} {2021})},\ \Eprint
  {https://arxiv.org/abs/2005.11333} {arXiv:2005.11333 [astro-ph.HE]}
  \BibitemShut {NoStop}%
\bibitem [{\citenamefont {Speri}\ \emph {et~al.}(2023)\citenamefont {Speri},
  \citenamefont {Antonelli}, \citenamefont {Sberna}, \citenamefont {Babak},
  \citenamefont {Barausse}, \citenamefont {Gair},\ and\ \citenamefont
  {Katz}}]{Speri:2022upm}%
  \BibitemOpen
  \bibfield  {author} {\bibinfo {author} {\bibfnamefont {L.}~\bibnamefont
  {Speri}}, \bibinfo {author} {\bibfnamefont {A.}~\bibnamefont {Antonelli}},
  \bibinfo {author} {\bibfnamefont {L.}~\bibnamefont {Sberna}}, \bibinfo
  {author} {\bibfnamefont {S.}~\bibnamefont {Babak}}, \bibinfo {author}
  {\bibfnamefont {E.}~\bibnamefont {Barausse}}, \bibinfo {author}
  {\bibfnamefont {J.~R.}\ \bibnamefont {Gair}},\ and\ \bibinfo {author}
  {\bibfnamefont {M.~L.}\ \bibnamefont {Katz}},\ }\bibfield  {title} {\bibinfo
  {title} {{Probing Accretion Physics with Gravitational Waves}},\ }\href
  {https://doi.org/10.1103/PhysRevX.13.021035} {\bibfield  {journal} {\bibinfo
  {journal} {Phys. Rev. X}\ }\textbf {\bibinfo {volume} {13}},\ \bibinfo
  {pages} {021035} (\bibinfo {year} {2023})},\ \Eprint
  {https://arxiv.org/abs/2207.10086} {arXiv:2207.10086 [gr-qc]} \BibitemShut
  {NoStop}%
\bibitem [{\citenamefont {Duque}\ \emph {et~al.}(2025)\citenamefont {Duque},
  \citenamefont {Kejriwal}, \citenamefont {Sberna}, \citenamefont {Speri},\
  and\ \citenamefont {Gair}}]{Duque:2024mfw}%
  \BibitemOpen
  \bibfield  {author} {\bibinfo {author} {\bibfnamefont {F.}~\bibnamefont
  {Duque}}, \bibinfo {author} {\bibfnamefont {S.}~\bibnamefont {Kejriwal}},
  \bibinfo {author} {\bibfnamefont {L.}~\bibnamefont {Sberna}}, \bibinfo
  {author} {\bibfnamefont {L.}~\bibnamefont {Speri}},\ and\ \bibinfo {author}
  {\bibfnamefont {J.}~\bibnamefont {Gair}},\ }\bibfield  {title} {\bibinfo
  {title} {{Constraining accretion physics with gravitational waves from
  eccentric extreme-mass-ratio inspirals}},\ }\href
  {https://doi.org/10.1103/PhysRevD.111.084006} {\bibfield  {journal} {\bibinfo
   {journal} {Phys. Rev. D}\ }\textbf {\bibinfo {volume} {111}},\ \bibinfo
  {pages} {084006} (\bibinfo {year} {2025})},\ \Eprint
  {https://arxiv.org/abs/2411.03436} {arXiv:2411.03436 [gr-qc]} \BibitemShut
  {NoStop}%
\bibitem [{\citenamefont {Pan}\ and\ \citenamefont {Yang}(2021)}]{Pan:2021ksp}%
  \BibitemOpen
  \bibfield  {author} {\bibinfo {author} {\bibfnamefont {Z.}~\bibnamefont
  {Pan}}\ and\ \bibinfo {author} {\bibfnamefont {H.}~\bibnamefont {Yang}},\
  }\bibfield  {title} {\bibinfo {title} {{Formation Rate of Extreme Mass Ratio
  Inspirals in Active Galactic Nuclei}},\ }\href
  {https://doi.org/10.1103/PhysRevD.103.103018} {\bibfield  {journal} {\bibinfo
   {journal} {Phys. Rev. D}\ }\textbf {\bibinfo {volume} {103}},\ \bibinfo
  {pages} {103018} (\bibinfo {year} {2021})},\ \Eprint
  {https://arxiv.org/abs/2101.09146} {arXiv:2101.09146 [astro-ph.HE]}
  \BibitemShut {NoStop}%
\bibitem [{\citenamefont {Pan}\ \emph {et~al.}(2021)\citenamefont {Pan},
  \citenamefont {Lyu},\ and\ \citenamefont {Yang}}]{Pan:2021oob}%
  \BibitemOpen
  \bibfield  {author} {\bibinfo {author} {\bibfnamefont {Z.}~\bibnamefont
  {Pan}}, \bibinfo {author} {\bibfnamefont {Z.}~\bibnamefont {Lyu}},\ and\
  \bibinfo {author} {\bibfnamefont {H.}~\bibnamefont {Yang}},\ }\bibfield
  {title} {\bibinfo {title} {{Wet extreme mass ratio inspirals may be more
  common for spaceborne gravitational wave detection}},\ }\href
  {https://doi.org/10.1103/PhysRevD.104.063007} {\bibfield  {journal} {\bibinfo
   {journal} {Phys. Rev. D}\ }\textbf {\bibinfo {volume} {104}},\ \bibinfo
  {pages} {063007} (\bibinfo {year} {2021})},\ \Eprint
  {https://arxiv.org/abs/2104.01208} {arXiv:2104.01208 [astro-ph.HE]}
  \BibitemShut {NoStop}%
\bibitem [{\citenamefont {Derdzinski}\ and\ \citenamefont
  {Mayer}(2023)}]{Derdzinski:2022ltb}%
  \BibitemOpen
  \bibfield  {author} {\bibinfo {author} {\bibfnamefont {A.}~\bibnamefont
  {Derdzinski}}\ and\ \bibinfo {author} {\bibfnamefont {L.}~\bibnamefont
  {Mayer}},\ }\bibfield  {title} {\bibinfo {title} {{In situ extreme mass ratio
  inspirals via subparsec formation and migration of stars in thin,
  gravitationally unstable AGN discs}},\ }\href
  {https://doi.org/10.1093/mnras/stad749} {\bibfield  {journal} {\bibinfo
  {journal} {Monthly Notices of the Royal Astronomical Society}\ }\textbf
  {\bibinfo {volume} {521}},\ \bibinfo {pages} {4522} (\bibinfo {year}
  {2023})},\ \Eprint {https://arxiv.org/abs/2205.10382} {arXiv:2205.10382
  [astro-ph.GA]} \BibitemShut {NoStop}%
\bibitem [{\citenamefont {Macedo}\ \emph {et~al.}(2013)\citenamefont {Macedo},
  \citenamefont {Pani}, \citenamefont {Cardoso},\ and\ \citenamefont
  {Crispino}}]{Macedo:2013qea}%
  \BibitemOpen
  \bibfield  {author} {\bibinfo {author} {\bibfnamefont {C.~F.~B.}\
  \bibnamefont {Macedo}}, \bibinfo {author} {\bibfnamefont {P.}~\bibnamefont
  {Pani}}, \bibinfo {author} {\bibfnamefont {V.}~\bibnamefont {Cardoso}},\ and\
  \bibinfo {author} {\bibfnamefont {L.~C.~B.}\ \bibnamefont {Crispino}},\
  }\bibfield  {title} {\bibinfo {title} {{Into the lair: gravitational-wave
  signatures of dark matter}},\ }\href
  {https://doi.org/10.1088/0004-637X/774/1/48} {\bibfield  {journal} {\bibinfo
  {journal} {Astrophysical Journal}\ }\textbf {\bibinfo {volume} {774}},\
  \bibinfo {pages} {48} (\bibinfo {year} {2013})},\ \Eprint
  {https://arxiv.org/abs/1302.2646} {arXiv:1302.2646 [gr-qc]} \BibitemShut
  {NoStop}%
\bibitem [{\citenamefont {Eda}\ \emph {et~al.}(2013)\citenamefont {Eda},
  \citenamefont {Itoh}, \citenamefont {Kuroyanagi},\ and\ \citenamefont
  {Silk}}]{Eda2013}%
  \BibitemOpen
  \bibfield  {author} {\bibinfo {author} {\bibfnamefont {K.}~\bibnamefont
  {Eda}}, \bibinfo {author} {\bibfnamefont {Y.}~\bibnamefont {Itoh}}, \bibinfo
  {author} {\bibfnamefont {S.}~\bibnamefont {Kuroyanagi}},\ and\ \bibinfo
  {author} {\bibfnamefont {J.}~\bibnamefont {Silk}},\ }\bibfield  {title}
  {\bibinfo {title} {New probe of dark-matter properties: Gravitational waves
  from an intermediate-mass black hole embedded in a dark-matter minispike},\
  }\href {https://doi.org/10.1103/PhysRevLett.110.221101} {\bibfield  {journal}
  {\bibinfo  {journal} {Physical Review Letters}\ }\textbf {\bibinfo {volume}
  {110}},\ \bibinfo {pages} {221101} (\bibinfo {year} {2013})},\ \Eprint
  {https://arxiv.org/abs/1301.5971} {arXiv:1301.5971} \BibitemShut {NoStop}%
\bibitem [{\citenamefont {Eda}\ \emph {et~al.}(2015)\citenamefont {Eda},
  \citenamefont {Itoh}, \citenamefont {Kuroyanagi},\ and\ \citenamefont
  {Silk}}]{Eda:2014kra}%
  \BibitemOpen
  \bibfield  {author} {\bibinfo {author} {\bibfnamefont {K.}~\bibnamefont
  {Eda}}, \bibinfo {author} {\bibfnamefont {Y.}~\bibnamefont {Itoh}}, \bibinfo
  {author} {\bibfnamefont {S.}~\bibnamefont {Kuroyanagi}},\ and\ \bibinfo
  {author} {\bibfnamefont {J.}~\bibnamefont {Silk}},\ }\bibfield  {title}
  {\bibinfo {title} {{Gravitational waves as a probe of dark matter
  minispikes}},\ }\href {https://doi.org/10.1103/PhysRevD.91.044045} {\bibfield
   {journal} {\bibinfo  {journal} {Physical Review D}\ }\textbf {\bibinfo
  {volume} {91}},\ \bibinfo {pages} {044045} (\bibinfo {year} {2015})},\
  \Eprint {https://arxiv.org/abs/1408.3534} {arXiv:1408.3534 [gr-qc]}
  \BibitemShut {NoStop}%
\bibitem [{\citenamefont {Hannuksela}\ \emph {et~al.}(2020)\citenamefont
  {Hannuksela}, \citenamefont {Ng},\ and\ \citenamefont
  {Li}}]{Hannuksela:2019vip}%
  \BibitemOpen
  \bibfield  {author} {\bibinfo {author} {\bibfnamefont {O.~A.}\ \bibnamefont
  {Hannuksela}}, \bibinfo {author} {\bibfnamefont {K.~C.~Y.}\ \bibnamefont
  {Ng}},\ and\ \bibinfo {author} {\bibfnamefont {T.~G.~F.}\ \bibnamefont
  {Li}},\ }\bibfield  {title} {\bibinfo {title} {{Extreme dark matter tests
  with extreme mass ratio inspirals}},\ }\href
  {https://doi.org/10.1103/PhysRevD.102.103022} {\bibfield  {journal} {\bibinfo
   {journal} {Physical Review D}\ }\textbf {\bibinfo {volume} {102}},\ \bibinfo
  {pages} {103022} (\bibinfo {year} {2020})},\ \Eprint
  {https://arxiv.org/abs/1906.11845} {arXiv:1906.11845 [astro-ph.CO]}
  \BibitemShut {NoStop}%
\bibitem [{\citenamefont {Coogan}\ \emph {et~al.}(2022)\citenamefont {Coogan},
  \citenamefont {Bertone}, \citenamefont {Gaggero}, \citenamefont {Kavanagh},\
  and\ \citenamefont {Nichols}}]{Coogan2022}%
  \BibitemOpen
  \bibfield  {author} {\bibinfo {author} {\bibfnamefont {A.}~\bibnamefont
  {Coogan}}, \bibinfo {author} {\bibfnamefont {G.}~\bibnamefont {Bertone}},
  \bibinfo {author} {\bibfnamefont {D.}~\bibnamefont {Gaggero}}, \bibinfo
  {author} {\bibfnamefont {B.~J.}\ \bibnamefont {Kavanagh}},\ and\ \bibinfo
  {author} {\bibfnamefont {D.~A.}\ \bibnamefont {Nichols}},\ }\bibfield
  {title} {\bibinfo {title} {Measuring the dark matter environments of black
  hole binaries with gravitational waves},\ }\href
  {https://doi.org/10.1103/PhysRevD.105.043009} {\bibfield  {journal} {\bibinfo
   {journal} {Physical Review D}\ }\textbf {\bibinfo {volume} {105}},\ \bibinfo
  {pages} {043009} (\bibinfo {year} {2022})},\ \Eprint
  {https://arxiv.org/abs/2108.04154} {arXiv:2108.04154} \BibitemShut {NoStop}%
\bibitem [{\citenamefont {Kavanagh}\ \emph {et~al.}(2020)\citenamefont
  {Kavanagh}, \citenamefont {Nichols}, \citenamefont {Bertone},\ and\
  \citenamefont {Gaggero}}]{Kavanagh2020}%
  \BibitemOpen
  \bibfield  {author} {\bibinfo {author} {\bibfnamefont {B.~J.}\ \bibnamefont
  {Kavanagh}}, \bibinfo {author} {\bibfnamefont {D.~A.}\ \bibnamefont
  {Nichols}}, \bibinfo {author} {\bibfnamefont {G.}~\bibnamefont {Bertone}},\
  and\ \bibinfo {author} {\bibfnamefont {D.}~\bibnamefont {Gaggero}},\
  }\bibfield  {title} {\bibinfo {title} {Detecting dark matter around black
  holes with gravitational waves: Effects of dark-matter dynamics on the
  gravitational waveform},\ }\href
  {https://doi.org/10.1103/PhysRevD.102.083006} {\bibfield  {journal} {\bibinfo
   {journal} {Physical Review D}\ }\textbf {\bibinfo {volume} {102}},\ \bibinfo
  {pages} {083006} (\bibinfo {year} {2020})},\ \Eprint
  {https://arxiv.org/abs/2002.12811} {arXiv:2002.12811} \BibitemShut {NoStop}%
\bibitem [{\citenamefont {Kavanagh}\ \emph {et~al.}(2025)\citenamefont
  {Kavanagh}, \citenamefont {Karydas}, \citenamefont {Bertone}, \citenamefont
  {Di~Cintio},\ and\ \citenamefont {Pasquato}}]{Kavanagh:2024lgq}%
  \BibitemOpen
  \bibfield  {author} {\bibinfo {author} {\bibfnamefont {B.~J.}\ \bibnamefont
  {Kavanagh}}, \bibinfo {author} {\bibfnamefont {T.~K.}\ \bibnamefont
  {Karydas}}, \bibinfo {author} {\bibfnamefont {G.}~\bibnamefont {Bertone}},
  \bibinfo {author} {\bibfnamefont {P.}~\bibnamefont {Di~Cintio}},\ and\
  \bibinfo {author} {\bibfnamefont {M.}~\bibnamefont {Pasquato}},\ }\bibfield
  {title} {\bibinfo {title} {{Sharpening the dark matter signature in
  gravitational waveforms. II. Numerical simulations}},\ }\href
  {https://doi.org/10.1103/PhysRevD.111.063071} {\bibfield  {journal} {\bibinfo
   {journal} {Physical Review D}\ }\textbf {\bibinfo {volume} {111}},\ \bibinfo
  {pages} {063071} (\bibinfo {year} {2025})},\ \Eprint
  {https://arxiv.org/abs/2402.13762} {arXiv:2402.13762 [gr-qc]} \BibitemShut
  {NoStop}%
\bibitem [{\citenamefont {Speeney}\ \emph {et~al.}(2022)\citenamefont
  {Speeney}, \citenamefont {Antonelli}, \citenamefont {Baibhav},\ and\
  \citenamefont {Berti}}]{Speeney:2022ryg}%
  \BibitemOpen
  \bibfield  {author} {\bibinfo {author} {\bibfnamefont {N.}~\bibnamefont
  {Speeney}}, \bibinfo {author} {\bibfnamefont {A.}~\bibnamefont {Antonelli}},
  \bibinfo {author} {\bibfnamefont {V.}~\bibnamefont {Baibhav}},\ and\ \bibinfo
  {author} {\bibfnamefont {E.}~\bibnamefont {Berti}},\ }\bibfield  {title}
  {\bibinfo {title} {{Impact of relativistic corrections on the detectability
  of dark-matter spikes with gravitational waves}},\ }\href
  {https://doi.org/10.1103/PhysRevD.106.044027} {\bibfield  {journal} {\bibinfo
   {journal} {Physical Review D}\ }\textbf {\bibinfo {volume} {106}},\ \bibinfo
  {pages} {044027} (\bibinfo {year} {2022})},\ \Eprint
  {https://arxiv.org/abs/2204.12508} {arXiv:2204.12508 [gr-qc]} \BibitemShut
  {NoStop}%
\bibitem [{\citenamefont {Karydas}\ \emph {et~al.}(2025)\citenamefont
  {Karydas}, \citenamefont {Kavanagh},\ and\ \citenamefont
  {Bertone}}]{Karydas:2024fcn}%
  \BibitemOpen
  \bibfield  {author} {\bibinfo {author} {\bibfnamefont {T.~K.}\ \bibnamefont
  {Karydas}}, \bibinfo {author} {\bibfnamefont {B.~J.}\ \bibnamefont
  {Kavanagh}},\ and\ \bibinfo {author} {\bibfnamefont {G.}~\bibnamefont
  {Bertone}},\ }\bibfield  {title} {\bibinfo {title} {{Sharpening the dark
  matter signature in gravitational waveforms. I. Accretion and eccentricity
  evolution}},\ }\href {https://doi.org/10.1103/PhysRevD.111.063070} {\bibfield
   {journal} {\bibinfo  {journal} {Physical Review D}\ }\textbf {\bibinfo
  {volume} {111}},\ \bibinfo {pages} {063070} (\bibinfo {year} {2025})},\
  \Eprint {https://arxiv.org/abs/2402.13053} {arXiv:2402.13053 [gr-qc]}
  \BibitemShut {NoStop}%
\bibitem [{\citenamefont {Ferreira}\ \emph {et~al.}(2017)\citenamefont
  {Ferreira}, \citenamefont {Macedo},\ and\ \citenamefont
  {Cardoso}}]{Ferreira:2017pth}%
  \BibitemOpen
  \bibfield  {author} {\bibinfo {author} {\bibfnamefont {M.~C.}\ \bibnamefont
  {Ferreira}}, \bibinfo {author} {\bibfnamefont {C.~F.~B.}\ \bibnamefont
  {Macedo}},\ and\ \bibinfo {author} {\bibfnamefont {V.}~\bibnamefont
  {Cardoso}},\ }\bibfield  {title} {\bibinfo {title} {{Orbital fingerprints of
  ultralight scalar fields around black holes}},\ }\href
  {https://doi.org/10.1103/PhysRevD.96.083017} {\bibfield  {journal} {\bibinfo
  {journal} {Physical Review D}\ }\textbf {\bibinfo {volume} {96}},\ \bibinfo
  {pages} {083017} (\bibinfo {year} {2017})},\ \Eprint
  {https://arxiv.org/abs/1710.00830} {arXiv:1710.00830 [gr-qc]} \BibitemShut
  {NoStop}%
\bibitem [{\citenamefont {Becker}\ and\ \citenamefont
  {Sagunski}(2023)}]{Becker:2022wlo}%
  \BibitemOpen
  \bibfield  {author} {\bibinfo {author} {\bibfnamefont {N.}~\bibnamefont
  {Becker}}\ and\ \bibinfo {author} {\bibfnamefont {L.}~\bibnamefont
  {Sagunski}},\ }\bibfield  {title} {\bibinfo {title} {{Comparing accretion
  disks and dark matter spikes in intermediate mass ratio inspirals}},\ }\href
  {https://doi.org/10.1103/PhysRevD.107.083003} {\bibfield  {journal} {\bibinfo
   {journal} {Physical Review D}\ }\textbf {\bibinfo {volume} {107}},\ \bibinfo
  {pages} {083003} (\bibinfo {year} {2023})},\ \Eprint
  {https://arxiv.org/abs/2211.05145} {arXiv:2211.05145 [gr-qc]} \BibitemShut
  {NoStop}%
\bibitem [{\citenamefont {Cole}\ \emph {et~al.}(2023)\citenamefont {Cole},
  \citenamefont {Bertone}, \citenamefont {Coogan}, \citenamefont {Gaggero},
  \citenamefont {Karydas}, \citenamefont {Kavanagh}, \citenamefont {Spieksma},\
  and\ \citenamefont {Tomaselli}}]{Cole2023}%
  \BibitemOpen
  \bibfield  {author} {\bibinfo {author} {\bibfnamefont {P.~S.}\ \bibnamefont
  {Cole}}, \bibinfo {author} {\bibfnamefont {G.}~\bibnamefont {Bertone}},
  \bibinfo {author} {\bibfnamefont {A.}~\bibnamefont {Coogan}}, \bibinfo
  {author} {\bibfnamefont {D.}~\bibnamefont {Gaggero}}, \bibinfo {author}
  {\bibfnamefont {T.}~\bibnamefont {Karydas}}, \bibinfo {author} {\bibfnamefont
  {B.~J.}\ \bibnamefont {Kavanagh}}, \bibinfo {author} {\bibfnamefont
  {T.~F.~M.}\ \bibnamefont {Spieksma}},\ and\ \bibinfo {author} {\bibfnamefont
  {G.~M.}\ \bibnamefont {Tomaselli}},\ }\bibfield  {title} {\bibinfo {title}
  {Distinguishing environmental effects on binary black hole gravitational
  waveforms},\ }\href {https://doi.org/10.1038/s41550-023-01990-2} {\bibfield
  {journal} {\bibinfo  {journal} {Nature Astronomy}\ }\textbf {\bibinfo
  {volume} {7}},\ \bibinfo {pages} {943} (\bibinfo {year} {2023})}\BibitemShut
  {NoStop}%
\end{thebibliography}%

\clearpage
\linespread{1}\selectfont
\setcounter{section}{0}
\setcounter{equation}{0}
\setcounter{figure}{0}
\setcounter{table}{0}
\renewcommand{\theHsection}{S\arabic{section}}
\renewcommand{\theHequation}{S\arabic{equation}}
\renewcommand{\theHfigure}{S\arabic{figure}}
\renewcommand{\theHtable}{S\arabic{table}}
\renewcommand{\thesection}{S\arabic{section}}
\renewcommand{\theequation}{S\arabic{equation}}
\renewcommand{\thefigure}{S\arabic{figure}}
\renewcommand{\thetable}{S\arabic{table}}

\pdfbookmark[0]{Supplemental Material}{supplement}
\begin{center}
  {\large\bfseries Supplemental Material\par}
  \medskip
  Gravitational Perturbations on Eccentric Extreme-Mass-Ratio Inspirals from Granular Stellar-Mass Black Holes\par
  \smallskip
  \hyperlink{Doc-Start}{Return to Main Text}
\end{center}

\section{Cluster Sampling and Statistical Distributions}
\label{app:geometry}

\subsection{Sampling Groups and References}
\label{sec:sampling}

Physical parameters and sampling groups are listed in Tables~\ref{tab:setup} and~\ref{tab:sample}. We sample the cluster members using the MT19937 random number generator in the GNU Scientific Library (version 2.8)~\cite{GSLManual}. Each base realization fixes the orbits, initial phases, and epochs of the cluster members; comparisons across member numbers take the first $N$ members of the same base realization and redistribute the total mass as $m_\star=M_{\rm cl}/N$. The 200 base realizations used for geometric statistics, the 16 subsamples used for dynamical evolutions over four days, and the longer cases drawn from them overlap, so the independent statistical unit is the base realization.

\begin{table}[!htbp]
	\caption{\label{tab:setup} Parameter setup and notation conventions. Initial radial turning points are $p r_g/(1\pm e)$, giving $6.67r_g$ and $60r_g$ for the fiducial orbit $(p,e)=(12,0.8)$.}
	\centering
	\begin{tabular}{ll}
		\toprule
		Quantity / Symbol & Definition and value \\
		\midrule
		Central black hole $M,\chi$ & $4.3\times10^6M_\odot$, $\chi=a/M=0.6$ \\
		Length and time units & $r_g=GM/c^2$, $t_g=GM/c^3=21.18\,\mathrm{s}$ \\
		Secondary black hole $\eta$ & $\mu/M=10^{-5}$ (nonspinning) \\
		Inclination parameter $x$ & $\operatorname{sgn}(L_z)\sin\theta_{\min}=0.85$ \\
		Orbital parameters $(p,e)$ & Initial semi-latus rectum and eccentricity; fiducial $(12,0.8)$ \\
		Shared physical initial state & $\phi=0$, pericenter and minimum polar angle ($\theta=\theta_{\min}$) \\
		\midrule
		Total cluster mass $M_{\rm cl}$ & $Nm_\star$; fiducial $10^4M_\odot$ ($2.33\times10^{-3}M$) \\
		Cluster scale $a_{\max}$ & $10r_0\simeq4.57\times10^5 r_g$ ($r_0=9.4\,\mathrm{mpc}$) \\
		Member eccentricity $e_\star$ & $0\le e_\star\le e_{\max}=0.9$, density $2e_\star/e_{\max}^2$ \\
		Member positions $\bm R_i(t)$ & Instantaneous positions of $N$ independently moving members \\
		\bottomrule
	\end{tabular}
\end{table}

\begin{table}[!htbp]
	\small
	\caption{\label{tab:sample}Cluster and target orbit sampling under direct gravity K0. Here $K_{\rm orb}$ and $K_H$ are the numbers of independent cluster realizations used for perturbed orbits and waveforms in each group. Groups spanning four days are paired across rows; dashes indicate that waveforms or numerical controls (R1--R6) were not computed. All rows use $\chi=0.6$, $x=0.85$, and $\eta=10^{-5}$. The bottom two rows list independent large samples spanning two pericenter passages, with the two parameter pairs in each row corresponding in order.}
	\centering
	\setlength{\tabcolsep}{6pt}
	\begin{tabular}{lcccccc l}
		\toprule
		Group & $M_{\rm cl}/M_\odot$ & $N$ & $m_\star/M_\odot$ & $(p,e)$ & $K_{\rm orb}$ & $K_H$ & Controls and realizations\\
		\midrule
		C002 & $10^4$ & 200 & 50 & $(12,0.8)$ & 16 & 16 & R1 / EnvM016,\quad R2 / EnvM106\\
		& & & & & & & R3 / EnvM058,\quad R6 / EnvM185\\
		P02N400 & $10^4$ & 400 & 25 & $(12,0.8)$ & 16 & --- & ---\\
		C003 & $10^4$ & 500 & 20 & $(12,0.8)$ & 16 & --- & ---\\
		C004 & $10^4$ & 1000 & 10 & $(12,0.8)$ & 16 & 16 & R5 / EnvM185\\
		C009 & $10^4$ & 200 & 50 & $(10,0.2)$ & 16 & 8 & ---\\
		C012 & $10^4$ & 200 & 50 & $(12,0.2)$ & 16 & 8 & ---\\
		C014 & $10^4$ & 200 & 50 & $(20,0.2)$ & 16 & 8 & ---\\
		C015 & $10^4$ & 200 & 50 & $(20,0.8)$ & 16 & 8 & ---\\
		C016 & $10^4$ & 200 & 50 & $(20,0.9)$ & 16 & 8 & R4 / EnvM106\\
		\midrule
		Two passages & $10^3$ & 20, 100 & 50, 10 & $(12,0.8)$ & $2\times200$ & $2\times200$ & ---\\
		Two passages & $10^4$ & 200, 1000 & 50, 10 & $(12,0.8)$ & $2\times200$ & $2\times200$ & ---\\
		\bottomrule
	\end{tabular}
\end{table}

The granular orbits and waveforms spanning four days in Table~\ref{tab:sample} are counted under Keplerian member trajectories and direct gravity K0 with a fixed center, totaling 144 orbits and 72 waveforms. The fiducial groups C002 and C004 each include 16 additional trajectories under differential gravity T and 16 under differential gravity TP with member precession, yielding 136 configurations spanning four days that can be compared directly with the smooth reference. For all 64 fiducial T and TP configurations, waveforms across all 77 modes are recomputed on coarse and fine grids using the finite difference between point-particle sources while keeping the same smooth reference. The 8 waveforms listed for C014 and C016 in Table~\ref{tab:sample} correspond to K0; for the eccentricity test in the main text, model T is computed separately on all 16 base realizations in both groups (comparing only T against V) over the same window of four days (Sec.~\ref{app:weak}).

Another 800 independent realizations are used for comparisons over two pericenter passages, including a pair at total mass $10^3M_\odot$, each group analyzed separately. From the first 8 realizations spanning four days, we select \texttt{EnvM016}, \texttt{EnvM106}, and \texttt{EnvM058} (representing weak, intermediate, and strong responses) for evolutions spanning thirty days, supplemented by independent cases to test the close flyby mechanism. Controls spanning ninety days use \texttt{EnvM136}/C002 under T and \texttt{EnvM016}/C016 under K0 and T, giving two realizations and three perturbed orbits; the run of \texttt{EnvM016} spanning thirty days uses C002, whereas its run spanning ninety days starts from C016, so the two are independent. These evolutions spanning thirty and ninety days are not used to estimate encounter rates. Labels such as \texttt{EnvM058} denote base realizations, while \texttt{k0002} and \texttt{000004} are two additional independent realizations; in parameter scan figures, results labeled only D correspond to K0.

For Fig.~\ref{fig:sorting} of the main text, we use \texttt{pandas}~\cite{Pandas312,McKinney2010} to match the waveform data to the corresponding cluster realizations. We use NumPy~\cite{NumPy2020} for array operations and Matplotlib~\cite{Matplotlib2007} for plotting.

\subsection{Trajectory Models for Cluster Members}
Below, D denotes a granular cluster in general, with subscripts or legends specifying the force and member trajectory model. Model K0 uses Keplerian member trajectories and the direct acceleration $\bm a_D$, while T retains the same member trajectories and uses the differential acceleration $\bm a_{\rm T}$. To test the effect of changing member orbital orientations, we keep the Keplerian radial motion and advance the argument of pericenter at the rate
\begin{equation}
	\dot\omega_\star=3n_\star/p_\star,\qquad
	p_\star=a_\star(1-e_\star^2)/r_g,\qquad n_\star=2\pi/P_\star ,
	\label{eq:member}
\end{equation}
where $P_\star$ is the member's Keplerian period. Equation~\eqref{eq:member} produces a precession of $6\pi/p_\star$ per orbit; the resulting precessing models under direct and differential gravity are denoted P and TP, respectively. This approximation preserves the initial position and radial phase while increasing the tangential speed, capturing only weak-field Schwarzschild pericenter precession. For the member dominating a close flyby, we separately match its initial position and coordinate velocity to a bound Kerr geodesic (keeping all other members Keplerian), denoting these models G and TG; this replacement alters both the radial period and the orbital plane evolution of that member, so the difference cannot be attributed solely to pericenter precession. For the Kerr trajectories in G and TG, we use EinsteinPy~\cite{EinsteinPy} and SymPy~\cite{SymPy2017} to derive symbolic expressions for the metric and Christoffel symbols.

The smooth model S yields zero acceleration at the origin by spherical symmetry. Because the distribution of semimajor axes has no inner cutoff, the expected magnitude of a single member's acceleration at the origin involves the divergent integral $\int_0 \mathrm dR/R^2$, so S cannot be viewed simply as the unconditional arithmetic average of Eq.~\eqref{eq:differential} in the main text. If all members remain outside $60r_g$ throughout the evolution, the shell theorem implies that the exterior force averaged over orientations vanishes at both the secondary and the central black hole, in contrast to the finite mean mass placed inside the orbit by S. Comparing granular models with S therefore measures the bias of replacing an individual realization with the ensemble mean density.

\subsection{Radial Distribution of Members and Closest Distances}

Writing a member's instantaneous radius as \(R=a_\star s\) with \(s=1-e_\star\cos E_\star\), a uniform mean anomaly \(E_\star-e_\star\sin E_\star\) corresponds to an eccentric anomaly density \(s/(2\pi)\). Combining the eccentricity density \(f_e(e_\star)=2e_\star/e_{\max}^2\) on \([0,e_{\max}]\) with a uniform distribution of \(a_\star\) on \((0,a_{\max})\) and integrating over \(a_\star\) first yields the cumulative radial distribution
\begin{align}
	F_R(R)&=\int_0^{e_{\max}}\! f_e(e_\star)\,\mathrm{d}e_\star
	\int_0^{2\pi}\!\frac{s\,\mathrm{d}E_\star}{2\pi}
	\min\!\left\{\frac{R}{a_{\max}s},1\right\}.
	\label{eq:app-cdf-full}
\end{align}
In the inner region \(R\leq R_{\rm in}=a_{\max}(1-e_{\max})\), the factor \(s\) cancels pointwise, giving \(F_R(R)=R/a_{\max}\), a position density per member \(f_{\bm R}(\bm R)=1/(4\pi a_{\max}R^2)\), and a mean enclosed mass \(M_{\rm cl}R/a_{\max}\). Because Keplerian evolution preserves a uniform mean anomaly, this distribution holds at any Boyer--Lindquist (BL) time \(t_{\rm BL}\).

The probability that all \(N\) independent members lie outside radius \(R\) is \([1-F_R(R)]^N\). When the median closest distance to the center falls in the inner region,
\begin{equation}
	R_{\min,50}=a_{\max}\bigl(1-2^{-1/N}\bigr)
	\simeq \frac{a_{\max}\ln 2}{N}.
	\label{eq:app-median}
\end{equation}
Across the 200 base realizations, numerical statistics give medians of \(1607.7r_g\) for \(N=200\) and \(332.9r_g\) for \(N=1000\). For \(r\ll R_{\min,50}\), the typical direct acceleration from the innermost member with a fixed center scales as \(G(M_{\rm cl}/N)/R_{\min,50}^2\propto N\), though the net acceleration also depends on member orientations and vector cancellation.

\subsection{Radial Overlap and Close Approach Probability}

The target orbit has initial turning radii \(r_{\rm p}=r_gp/(1+e)\) and \(r_{\rm a}=r_gp/(1-e)\). A member can enter this radial interval if and only if
\begin{equation}
	\frac{r_{\rm p}}{1+e_\star}\leq a_\star
	\leq\frac{r_{\rm a}}{1-e_\star}.
\end{equation}
Integrating the allowed interval length \(L(e_\star)\) gives the radial overlap probability for a single member:
\begin{align}
	L(e_\star)&=\left[\min\left(a_{\max},
	\frac{r_{\rm a}}{1-e_\star}\right)
	-\frac{r_{\rm p}}{1+e_\star}\right]_+,\nonumber\\
	\pi_{\rm rad}&=\frac{1}{a_{\max}}
	\int_0^{e_{\max}}f_e(e_\star)L(e_\star)\,\mathrm{d}e_\star ,
	\label{eq:app-overlap-full}
\end{align}
where \([x]_+=\max(x,0)\). Whenever \(r_{\rm a}/(1-e_{\max})\leq a_{\max}\) (satisfied by all 9 configurations here), this has the closed form
\begin{align}
	\pi_{\rm rad}&=\frac{C_-r_{\rm a}-C_+r_{\rm p}}{a_{\max}},\nonumber\\
	C_-&=\frac{2[-e_{\max}-\ln(1-e_{\max})]}{e_{\max}^{2}},\nonumber\\
	C_+&=\frac{2[e_{\max}-\ln(1+e_{\max})]}{e_{\max}^{2}} .
	\label{eq:app-overlap}
\end{align}
Because \(C_\pm>0\), the overlap probability increases linearly with \(p\) at fixed \(e\) and monotonically with \(e\) at fixed \(p\); the probability that at least one member overlaps radially is \(1-(1-\pi_{\rm rad})^N\).

Along a fixed vacuum trajectory \(\bm X_{\rm V}(t)\), define a close approach event by \(\min_{0\leq t\leq T}|\bm R(t)-\bm X_{\rm V}(t)|<b\). Letting \(\pi_b(T)\) be the probability that a single member triggers this event, the expected number of members entering within \(b\) is \(N\pi_b(T)\), and the probability of at least one approach along with its marginal increment per added member are
\begin{align}
	P_{\geq1}(N)&=1-[1-\pi_b(T)]^N,\nonumber\\
	P_{\geq1}(N+1)-P_{\geq1}(N)
	&=\pi_b(T)[1-\pi_b(T)]^N .
	\label{eq:app-fixed-encounter}
\end{align}
Here independence holds between distinct members, while each member's trajectory is governed by its full Keplerian orbit. Comparisons across \(N\) take the first \(N\) members of the same realization; for a perturbed orbit, the target position itself depends on the realization, so Eq.~\eqref{eq:app-fixed-encounter} no longer applies directly.

\subsection{Geometric Probability of Relative Direct Force}

Place the target at \(|\bm X|=r\) and draw a sphere of radius \(b\) centered on it, assuming \(r+b\leq R_{\rm in}\). On a shell of radius \(R\), the condition \(d=|\bm R-\bm X|<b\) is equivalent to \(\cos\gamma>(R^2+r^2-b^2)/(2Rr)\). When \(b>r\) and \(R<b-r\), the entire shell lies inside the sphere; over the partial intersection \(|r-b|<R<r+b\), the solid-angle fraction is \([b^2-(R-r)^2]/(4rR)\). Integrating against \(\mathrm{d}F_R=\mathrm{d}R/a_{\max}\) gives
\begin{align}
	a_{\max}\pi(r,b)&=(b-r)_+
	+\int_{|r-b|}^{r+b}
	\frac{b^2-(R-r)^2}{4rR}\,\mathrm{d}R\nonumber\\
	&=\frac b2+\frac{b^2-r^2}{4r}
	\ln\!\frac{r+b}{|r-b|},\qquad r>0.
	\label{eq:app-sphere}
\end{align}
The limits are \(\pi(0,b)=b/a_{\max}\) and \(\pi(r,r)=r/(2a_{\max})\), with \(\pi(r,b)=b^3/(3a_{\max}r^2)+O[b^5/(a_{\max}r^4)]\) for \(b/r\ll1\). Independent numerical quadrature across 17 ratios including \(b/r=1\) agrees to better than \(2.7\times10^{-15}\) in absolute difference.

A relative direct force threshold \(\epsilon_i=(m_\star/M)(r/d_i)^2>\epsilon_{\rm cut}\) is equivalent to \(d_i<\kappa r\), where \(\kappa=[m_\star/(\epsilon_{\rm cut} M)]^{1/2}\). For \(r(1+\kappa)\leq R_{\rm in}\),
\begin{align}
	\pi_{\epsilon_{\rm cut}}(r)&=\frac{r}{a_{\max}}\mathcal F(\kappa),\nonumber\\
	\mathcal F(\kappa)&=\frac{\kappa}{2}
	+\frac{\kappa^2-1}{4}\ln\!\frac{1+\kappa}{|1-\kappa|},
	\qquad \mathcal F(1)=\tfrac12 .
	\label{eq:app-force-factor}
\end{align}
Defining \(K_{\epsilon_{\rm cut}}(t)=\sum_i \mathbf{1}_{\epsilon_i(t)>\epsilon_{\rm cut}}\), stationarity of the distribution and linearity of expectation give
\begin{align}
	\mathbb E\left[\frac1T\int_0^T K_{\epsilon_{\rm cut}}(t)\,\mathrm{d}t\right]
	&=\frac{N\mathcal F(\kappa)}{a_{\max}}\langle r_{\rm V}\rangle_T,
	\nonumber\\
	\langle r_{\rm V}\rangle_T
	&=\frac1T\int_0^T r_{\rm V}(t)\,\mathrm{d}t .
	\label{eq:app-occupancy}
\end{align}
The numerical time average is evaluated as \(T^{-1}\sum_i\sum_k(t^{\rm out}_{ik}-t^{\rm in}_{ik})\), truncated to the BL window. Along the vacuum orbit over four days (\(0\leq t_{\rm BL}/t_g\leq16317.58009\)) at \(N=200\), \(\epsilon_{\rm cut}=10^{-6}\), and \(p=20\), raising \(e\) from \(0.2\) to \(0.9\) increases the sample mean from \(0.01539\) to \(0.18559\) (Eq.~\eqref{eq:app-occupancy} predicts \(0.03072\) and \(0.20748\)), with a paired mean increment across 200 realizations of \(0.17020\) (95\% bootstrap interval \([0.12404,0.21972]\)). Checking 12 realizations with step sizes of \(4t_g\) and \(1t_g\) yields identical counts of entering members and entry events.

\subsection{Orbital Time Averages and Period Scaling}

For a Keplerian orbit of semimajor axis \(a_{\rm orb}=r_gp/(1-e^2)\), using \(r=a_{\rm orb}(1-e\cos E_{\rm K})\) and \(\mathrm{d}t/P_{\rm K}=(1-e\cos E_{\rm K})\mathrm{d}E_{\rm K}/(2\pi)\) yields the orbital radial moments and period
\begin{align}
	\langle r\rangle_{\rm K}&=a_{\rm orb}(1+e^2/2),\nonumber\\
	\langle r^2\rangle_{\rm K}&=a_{\rm orb}^2(1+3e^2/2),\nonumber\\
	P_{\rm K}&=2\pi t_g\bigl[p/(1-e^2)\bigr]^{3/2}.
	\label{eq:app-kepler-moments}
\end{align}
At \(p=20\) as \(e\) increases from \(0.2\) to \(0.9\), the Keplerian second moment grows by a factor of \(53.35\), compared with \(50.88\) for the Kerr vacuum orbit over four days. For a slowly varying external acceleration of scale \(g_0\), taking length scale \(r_gp\) and timescale \(t_p=t_gp^{3/2}\) gives the first-order period shift scaling
\begin{equation}
	\delta P\sim \mathcal K_P\,t_p\,\frac{g_0(r_gp)^2}{GM}
	=\mathcal K_P\,t_g\frac{g_0r_g}{c^2}p^{7/2}.
	\label{eq:app-period-scale}
\end{equation}
The signed coefficient \(\mathcal K_P\) depends on phase, orientation, and force history; period shifts in the strong field are determined directly from actual pericenter passages of the perturbed orbit.

\section{Details of Orbital Evolution and Waveform Computation}
\label{app:paired-method}

\subsection{Kerr Geodesic Frequencies}

For an instantaneous osculating geodesic, Mino time $\lambda_{\rm M}$ satisfies $\mathrm{d}\tau_{\rm prop}/\mathrm{d}\lambda_{\rm M}=\Sigma=r^2+\chi^2\cos^2\theta$, where $\tau_{\rm prop}$ is proper time in units of $t_g$ and $\langle\cdot\rangle_\lambda$ denotes an average over Mino angles. The BL orbital frequencies are~\cite{Schmidt2002,DrascoHughes2004,FujitaHikida2009,KerrGeoPy}
\begin{align}
	\bm\Omega&=\frac{1}{\Gamma}
	\left(\frac{2\pi}{\Lambda_r},\frac{2\pi}{\Lambda_\theta},
	\left\langle\frac{\mathrm{d}\phi}{\mathrm{d}\lambda_{\rm M}}\right\rangle_\lambda\right),
	\nonumber\\[-1pt]
	\Gamma&=\left\langle\frac{\mathrm{d} t}{\mathrm{d}\lambda_{\rm M}}\right\rangle_\lambda,\qquad
	\Upsilon_\theta=\frac{2\pi}{\Lambda_\theta}.
	\label{eq:prd-omega}
\end{align}
With $\Delta_K=r^2-2r+\chi^2$ and $P=E(r^2+\chi^2)-\chi L_z$, the radial and polar effective potentials and Mino periods are
\begin{align}
	V_r&=P^2-\Delta_K\!\left[r^2+(L_z-\chi E)^2+\mathcal Q_{\rm C}\right],\nonumber\\
	V_\theta&=\mathcal Q_{\rm C}-\chi^2(1-E^2)\cos^2\theta-L_z^2\cot^2\theta,\nonumber\\
	\Lambda_r&=2\int_{r_{\rm p}}^{r_{\rm a}}\frac{\mathrm{d} r}{\sqrt{V_r}},\qquad
	\Lambda_\theta=4\int_{\theta_{\min}}^{\pi/2}
	\frac{\mathrm{d}\theta}{\sqrt{V_\theta}}.
	\label{eq:prd-mino-periods}
\end{align}
The coordinate rates entering the orbital averages are
\begin{align}
	\frac{\mathrm{d} t}{\mathrm{d}\lambda_{\rm M}}
	&=\frac{(r^2+\chi^2)P}{\Delta_K}
	+\chi L_z-\chi^2 E\sin^2\theta,\nonumber\\
	\frac{\mathrm{d}\phi}{\mathrm{d}\lambda_{\rm M}}
	&=\frac{\chi P}{\Delta_K}+L_z\csc^2\theta-\chi E .
	\label{eq:prd-mino-rates}
\end{align}

\subsection{Radiation Reaction Averaged Over Orbits}
Converting the frequencies $\bm\Upsilon$ in Mino time to BL coordinate time gives $\bm\Omega=\bm\Upsilon/\Gamma$, where $\Gamma$ is the orbital average of $\mathrm dt/\mathrm d\lambda_{\rm M}$ in Eq.~\eqref{eq:prd-mino-rates}. The osculating equations retain the instantaneous external force in Eq.~\eqref{eq:accelerations} or~\eqref{eq:differential} of the main text, while the radiation reaction averaged over orbits is evaluated on each model's instantaneous osculating geodesic. For $\nu=(\ell,m,k,n)$ and $\omega_\nu=m\Omega_\phi+k\Omega_\theta+n\Omega_r$, the rates obey~\cite{Mino2003,Sago2006,Isoyama2019,pybhpt}
\begin{align}
	\bm{\mathcal R}
	&=-2\eta\sum_{\nu\in\mathcal S_+}
	\left(\bar F^\infty_{E,\nu}+\bar F^H_{E,\nu}\right)
	\begin{pmatrix}1\\ m/\omega_\nu\\2 B_\nu/\omega_\nu\end{pmatrix},
	\label{eq:prd-rr}\\
	B_\nu
	&=mL_z\langle\cot^2\theta\rangle_\lambda
	-\chi^2 E\omega_\nu\langle\cos^2\theta\rangle_\lambda
	+k\Upsilon_\theta ,\nonumber
\end{align}
where $\mathcal S_+$ selects one mode from each conjugate pair and excludes static modes. The energy fluxes per unit particle mass at infinity and down the horizon are
\begin{equation}
	\bar F^\infty_{E,\nu}=\frac{|\bar Z^\infty_\nu|^2}{4\pi\omega_\nu^2},
	\qquad \bar F^H_{E,\nu}=\frac{\alpha_\nu|\bar Z^H_\nu|^2}{4\pi\omega_\nu^2},
\end{equation}
where the sign of $\alpha_\nu$ is set by $\omega_\nu(\omega_\nu-m\Omega_H)$, with $\Omega_H=\chi/(2r_+)$ and $r_+=1+\sqrt{1-\chi^2}$. We include only nonresonant radiation reaction averaged over orbits, omitting transient resonances, local conservative self-force, and second-order radiation reaction~\cite{FlanaganHinderer2012,Nasipak2026,Warburton:2021kwk}.

\subsection{Integration of Perturbed Orbits}

In the units of Sec.~\ref{sec:model} of the main text, the physical BL initial state of the fiducial orbit $(12,0.8,0.85)$ is
\begin{align}
	(r,\theta,\phi)_0 &= (6.66666667,1.01598529,0),\nonumber\\
	(\dot r,\dot\theta,\dot\phi)_0 &= (0,0,0.07864848).
	\label{eq:method-state}
\end{align}
In an auxiliary Euclidean space, the matrix $\mathsf U=R_z(100^\circ)R_y(30^\circ)$ rotates the Kerr basis into the cluster frame: we evaluate the acceleration from Eq.~\eqref{eq:accelerations} or~\eqref{eq:differential} at $\mathsf U(r\bm e_r)$, rotate back via $\mathsf U^{\mathsf T}$, and project onto the orthonormal spherical basis of the auxiliary Euclidean space. The resulting components $A_r,A_\theta,A_\phi$ (in units of $c^2/r_g$) enter the BL coordinate equations of motion as
\begin{equation}
	\bm b=\bigl(A_r,\; A_\theta/r,\; A_\phi/(r\sin\theta)\bigr).
	\label{eq:method-force}
\end{equation}

Let $\bm s=(p,e,x)$, let $\bm q$ be the three Mino angle variables of the osculating geodesic, write $\bm z=(\bm s,\bm q)$ and $X=(r,\theta,\phi)$, and denote the map to BL phase space by $Y(\bm z)=(X,V_K)$. The phases advancing uniformly in BL time are $\bm\psi=\bm q+\bm\Omega(\Delta t_r+\Delta t_\theta)$, where $\Delta t_r$ and $\Delta t_\theta$ are the periodic radial and polar contributions to coordinate time~\cite{Schmidt2002,DrascoHughes2004,KerrGeoPy}. Analytic Kerr geodesic solutions fix the radial and polar maps from the turning points~\cite{FujitaHikida2009}, and the method of osculating geodesics converts the auxiliary acceleration into instantaneous rates for the orbital elements and phases~\cite{Gair2011}:
\begin{equation}
	(D_{\bm z}Y)B_{\rm env}=(0,\bm b).
	\label{eq:method-osculation}
\end{equation}
The secular drift $B_{\rm RR}$ from radiation reaction is determined by the orbital constants $\bm I=(E,L_z,\mathcal Q_{\rm C})$ together with fixed uniform phases:
\begin{align}
	(D_{\bm z}\bm I)B_{\rm RR}&=\bm{\mathcal R}(\bm I(\bm s)),\nonumber\\
	(D_{\bm z}\bm\psi)B_{\rm RR}&=0.
	\label{eq:method-rr-chart}
\end{align}
The full evolution rate $\dot{\bm z}$ is the sum of the geodesic flow, $B_{\rm RR}$, and $B_{\rm env}$.

The radiation reaction averaged over orbits sums over radiative modes of the osculating geodesic. Writing the truncation as $(\ell_{\max},|k|_{\max},|n|_{\max})$, the five orbital groups with $e\le0.8$ use $(7,8,110)$ for local interpolation and $(9,12,170)$ at the center and independent check points; the $(20,0.9)$ orbit spans a wider radial spectrum and uses $(8,8,320)$ and $(10,14,400)$. On the fiducial orbit, frequency domain calculations~\cite{DrascoHughes2006,FujitaHikidaTagoshi2009,BHPToolkit} give the three components of Eq.~\eqref{eq:prd-rr} as approximately $(-1.994\times10^{-10},-3.710\times10^{-9},-8.905\times10^{-9})$ (with time in units of $t_g$), and every evaluation checks that the state lies within the interpolation domain.

Because Eq.~\eqref{eq:method-osculation} gives $(D_{\bm z}X)B_{\rm env}=0$, the actual coordinate velocity follows directly as
\begin{equation}
	v=\frac{\mathrm{d} X}{\mathrm{d} t}=V_K+(D_{\bm z}X)B_{\rm RR}.
	\label{eq:method-velocity}
\end{equation}
Six-dimensional root finding matches the initial $(X,v)$, and normalizing $(1,v)$ with the Kerr metric gives the timelike four-velocity $\hat u^\alpha$. Initial turning conditions are imposed on the actual worldline rather than forcing all three Mino angles to zero. The external force is evaluated along the osculating orbit, while the radiation source uses the actual tangent velocity. Automatic differentiation~\cite{JAX} of Eq.~\eqref{eq:method-velocity} along the full right-hand side retains the time derivative of the external force due to member motion. Because the radiation reaction also varies with the state, $\bm b$ enters through the osculating equations and is not added a second time to the resulting acceleration.

We integrate the shared vacuum solution and the full nonlinear displacement with DOP853~\cite{SciPy2020}. In the fiducial differential gravity and member trajectory controls, the vacuum reference uses relative tolerance $10^{-13}$ and maximum step $1.5t_g$, while the perturbed displacement uses $2\times10^{-12}$ and $5t_g$ as the primary setting and $5\times10^{-13}$ with $2.5t_g$ (or $10^{-13}$ with $1.5t_g$) as tightened settings. Trajectories are output every $0.25t_g$, and upward zero crossings of $\dot r$ are interpolated using $\ddot r$. On each source slice, the corresponding BL event is solved separately for each model, and member positions are evaluated at that event's BL time.

For Eq.~\eqref{eq:app-variation}, we integrate the fundamental matrix $\dot{\mathsf U}_0=\mathsf A\mathsf U_0$ with $\mathsf U_0(0)=\mathsf 1$ along the vacuum solution. At each sample time we solve $\mathsf U_0(s)\bm v_s=\mathsf B(s)\bm b_V(s)$, integrate a cubic spline of $\bm v_s$ piecewise, and left-multiply by $\mathsf U_0(t)$. Tightening the time grids of the variational matrix and external force over four days from $0.5t_g$ and $t_g$ to $0.25t_g$ and $0.5t_g$ changes the estimated period shifts per orbit by at most $6.06\times10^{-9}$ and $4.48\times10^{-7}$ in relative terms. First-order tidal tests use independent sampling of the tidal tensor every $32t_g$ and $64t_g$, while the perturbed reference events always come from the full external force.

\subsection{Computation of Gravitational Wave Differences}

Along each actual worldline we construct the moving point-particle source $S_{-2}$~\cite{Teukolsky1973,Sundararajan2007,Sundararajan2008}. All models share zero initial field data and turn on the particle source smoothly over the first $200t_g$. Linearity of the Kerr propagation operator $\mathcal P_K$ allows direct propagation of the difference between two sources into the waveform difference:
\begin{equation}
	\Delta H_{D|B}=\mathcal P_K\!\left[S_{-2}[z_D]-S_{-2}[z_B]\right],
	\label{eq:prd-diff-source}
\end{equation}
where $\mathcal P_K$ includes wave propagation with the shared turn-on history and double time integration. The source difference retains the full displacement and velocity shift of the perturbed worldline without first-order truncation in the external force; we include only environmental effects entering the radiation through the altered worldline of the secondary~\cite{Cardoso:2021wlq,Dyson2025}.

In BL coordinates, with mass in units of $M$, the point-particle stress-energy tensor is
\begin{align}
	T^{\alpha\beta}&=
	\frac{\eta\,\hat u^\alpha\hat u^\beta}
	{\Sigma\sin\theta\,\hat u^t}\,\delta_{\rm pp}^{(3)},\nonumber\\
	\delta_{\rm pp}^{(3)}&=\delta(r-r_{\rm pp})\delta(\theta-\theta_{\rm pp})\delta(\phi-\phi_{\rm pp}),
	\label{eq:method-stress}
\end{align}
where $\Sigma=r^2+\chi^2\cos^2\theta$ and the subscript $\mathrm{pp}$ denotes the particle position. Projecting onto the Kinnersley tetrad yields $T_{nn},T_{n\bar m},T_{\bar m\bar m}$, from which the spin-weight $-2$ source operator constructs the moving Teukolsky source $S_{-2}[z]$~\cite{Teukolsky1973,Sundararajan2007,Sundararajan2008}. Source coordinates use horizon-penetrating hyperboloidal compactification~\cite{Ripley2022} (see Ref.~\cite{Vaswani2026} for a time-domain formulation following the particle): $R=1/r$, $y=-\cos\theta$, $\Phi=\phi+g(r)$, and $\tau=t+k(r)$, with $g'=\chi/\Delta_K$ and $k'=2r/\Delta_K-1-4/r$. The azimuthal Fourier weight is $\exp(-im\Phi_{\rm pp})/(2\pi)$, transforming to $\tau$ brings the Jacobian factor $R_{\rm pp}^2\sin\theta_{\rm pp}/[1+k'(r_{\rm pp})\dot r_{\rm pp}]$, and the coefficients of the six spatial distributions $\partial_R^i\partial_y^j[\delta(R-R_{\rm pp})\delta(y-y_{\rm pp})]$ ($i+j\leq2$) contain time derivatives of the projected stress, depending directly on the particle acceleration and jerk.

Using stationarity of the Kerr wave operator, we solve for the waveform from the nonperiodic source over the full orbit via the retarded Green's function: the radial factor is built from homogeneous ingoing and outgoing solutions and their Wronskian (analytic expansions and evaluation follow Refs.~\cite{ManoSuzukiTakasugi1996,FujitaTagoshi2004}), the angular factor uses spin-weighted spheroidal harmonics projected onto spherical harmonics~\cite{TeukolskyPress1974,pybhpt}, and spatial derivatives of the $\delta$ function act weakly on the Green's function kernel. Denoting the source coefficients by $c$ and the Green's function kernel by $K$, the waveform difference obeys the exact identity
\begin{equation}
	c_D K_D-c_V K_V=(c_D-c_V)K_D+c_V(K_D-K_V),
	\label{eq:green-product}
\end{equation}
whose two terms preserve changes in the projected coefficients and the source position, respectively. Performing the same computation for the smooth model gives
\begin{equation}
	\Delta H_{D|S}=\Delta H_{D|V}-\Delta H_{S|V},\qquad
	H_S=H_V+\Delta H_{S|V}.
	\label{eq:three-strains}
\end{equation}
Initial fields are set to zero, and the source turns on smoothly over the first $200t_g$. Writing $\bar u=u/t_g$, double time integration of the interpolated Weyl scalar $W=r_g r\psi_{4,22}$ (with $r$ as physical length) gives the normalized strain $H=(D_{\rm obs}/r_g)h_{22}$:
\begin{equation}
	H(\bar u)=-2\int_0^{\bar u}(\bar u-v')\,W(v')\,\mathrm{d} v',
	\qquad H(0)=H'(0)=0 .
	\label{eq:method-causal}
\end{equation}
The following settings apply to the $(2,+2)$ mode, while multimode settings are given in Sec.~\ref{app:mode-test}. Time interpolation uses cubic splines, and spatial interpolation of the Green's function uses seventh-order polynomials. Fiducial runs spanning four days use source step $0.5t_g$, Fourier period $65536t_g$, frequency cutoff $|\omega|t_g\leq1.9$, $m=2$ spheroidal harmonics up to $j\leq7$, and output step $0.5t_g$, tapering smoothly to zero after the analysis window. Runs spanning thirty days extend the taper to $380t_g$ with frequency spacing $2\pi/(262144t_g)$, keeping $j\leq7$ and $|\omega|t_g\leq1.9$, 109 polar points, and 641 radial points for $(12,0.8)$ and $(20,0.2)$ or 2427 for $(20,0.9)$. The monthly control grid uses period $196608t_g$, $j\leq6$, $|\omega|t_g\leq1.5$, source step $1t_g$, 81 polar points, and 385 or 1457 radial points.

To compare single modes across different member trajectory models, all models share a common wave propagation grid (Secs.~\ref{app:encounter} and~\ref{sec:dependence}). Windows spanning four days share $385\times81$ radial and polar points, source step $1t_g$, period $32768t_g$, $j\le6$, and $|\omega|t_g\le1.5$, checked against $641\times109$ points and the fiducial parameters above; windows spanning thirty days use the monthly control grid above. Independent decompositions over thirty days and parameter scans for K0 use their own finer grids. When switching settings, every model evolves from the same zero initial field to the original endpoint without resetting at the start of the comparison window.

For the 6 K0 control cases spanning four days, we simultaneously refine orbital integration, radiation reaction, and wave propagation (source step $0.125t_g$, period $131072t_g$, $|\omega|t_g\leq2.3$, $j\leq9$). We also select 22 of the 800 realizations spanning two pericenter passages for cross-checking with an independent time domain grid solver~\cite{TeukEvolution,Zhu:2023mzv} over $800\le u/t_g\le2876$: the relative difference in the complex D--V waveform difference is $0.3285\%$ at the strong end ($N=200$, realization 000073) and $10.10\%$ at the weak end ($N=20$, realization 000019), where the scalar $Q_{D|V}$ differs by only $0.44\%$, showing that comparing norms alone can mask time domain waveform details. For this check, we add the orbital source to \texttt{TeukEvolution.jl} in Julia~\cite{Julia2017} and use \texttt{FastGaussQuadrature.jl}~\cite{FastGaussQuadrature} for angular quadrature.

\subsection{Moving Source Test on an Eccentric Inclined Orbit}
\label{app:inclined-source}

Waveform differences on a shared time basis are highly sensitive to phase; if the source projection omits a phase derivative from the coordinate transformation, grid refinement alone will not expose the error. We test the vacuum limit on the physical initial state of Eq.~\eqref{eq:method-state}: $\chi=0.6$, $(p,e,x)=(12,0.8,0.85)$, and $\eta=10^{-5}$, with pericenter and minimum polar angle ($\theta=\theta_{\min}$) coinciding at $\phi_0=0$. Only in this test do we turn off cluster gravity and radiation reaction while keeping the point-particle source, enabling line-by-line comparison of complex curvature amplitudes at infinity without turn-on or windowing effects.

In the spatial projection of Eq.~\eqref{eq:green-product}, $\delta'$ and $\delta''$ act on the full Green's function. Omitting factors independent of $r$, the radial kernel and its first derivative are
\begin{equation}
	F=r\,\mathcal R^{\rm in}_{jm\omega}(r)\,e^{i[mg(r)-\omega k(r)]},
	\qquad
	\partial_R F=-r^2 e^{i[mg-\omega k]}
	\left[\partial_r(r\mathcal R^{\rm in})+i(mg'-\omega k')r\mathcal R^{\rm in}\right],
	\label{eq:inclined-kernel}
\end{equation}
where $\mathcal R^{\rm in}$ is the homogeneous radial solution purely ingoing at the horizon, and the second derivative differentiates Eq.~\eqref{eq:inclined-kernel} once more. To isolate the role of the phase derivative, we run a control that keeps the factor $e^{-i\omega k(r)}$ itself but treats it as constant in the first and second spatial derivatives of the kernel, leaving the azimuthal phase, trajectory, and source coefficients unchanged.

When the secondary returns to pericenter, its polar motion is generally at a different phase. Denoting the polar harmonic index by $b$ to distinguish it from the slicing function $k(r)$, averaging over the two independent Mino angles~\cite{DrascoHughes2006,FujitaHikidaTagoshi2009} yields
\begin{equation}
	Z^\infty_{jmbn}=\frac{1}{\Gamma}
	\left\langle \frac{\mathrm d\tau}{\mathrm d\lambda_{\rm M}}\,
	\mathcal I_{jm\omega}\,
	e^{i[nq_r+bq_\theta+\omega(\Delta t_r+\Delta t_\theta+k(r))]}
	\right\rangle_{q_r,q_\theta},
	\qquad \omega=m\Omega_\phi+b\Omega_\theta+n\Omega_r .
	\label{eq:inclined-lines}
\end{equation}
Here $\mathcal I_{jm\omega}$ sums the pairings of the six spatial distributions with their corresponding kernels, including the signs $(-1)^{i+j^\prime}$ from weak differentiation (where $i,j^\prime$ are the derivative orders in $R,y$) and the periodic azimuthal factor $e^{-im(\phi-\Upsilon_\phi\lambda_{\rm M}+g)}$. The weight $\mathrm d\tau/\mathrm d\lambda_{\rm M}=(1+k^\prime\dot r)\,\mathrm dt/\mathrm d\lambda_{\rm M}$ converts the integral on the source slice to Mino time. Using $4096\times128$ radial and polar angle nodes, we evaluate the kernel directly at each spectral frequency; the reference $Z_{\rm ref}$ is the outgoing complex geodesic point-particle amplitude from \texttt{pybhpt} 1.1.1 (\texttt{Up} solution of \texttt{TeukolskyMode} with 4096 sample points) multiplied by $\eta$~\cite{pybhpt}. Both calculations share homogeneous solutions and angular functions while constructing the source projection independently, comparing complex amplitudes for the same spheroidal harmonic before projecting onto spherical harmonics, without adjusting magnitude, time origin, or phase.

\begin{table}[!htbp]
	\caption{\label{tab:inclined-lines}Fifteen spheroidal spectral lines ($j=2$) for the eccentric inclined vacuum orbit. Relative errors $\epsilon_Z=|Z^\infty-Z_{\rm ref}|/|Z_{\rm ref}|$ are computed for complex amplitudes; parentheses give radial and polar spatial grid sizes, and the final column omits the spatial derivative of the time phase on the fine grid. All three error columns are dimensionless ratios.}
	\centering\small
	\begin{tabular*}{0.95\linewidth}{@{\extracolsep{\fill}}rrrcrrrr@{}}
		\toprule
		$m$ & $b$ & $n$ & $M\omega$ & $|Z_{\rm ref}|$ & $\epsilon_Z\ (385\times81)$ & $\epsilon_Z\ (641\times109)$ & $\epsilon_Z^{\rm omit}$\\
		\midrule
		$1$ & $0$ & $0$ & $0.006173$ & $2.92\times10^{-13}$ & $4.20\times10^{-12}$ & $1.38\times10^{-13}$ & $0.2785$ \\
		$1$ & $0$ & $1$ & $0.010879$ & $1.53\times10^{-12}$ & $1.95\times10^{-12}$ & $6.61\times10^{-14}$ & $0.2318$ \\
		$1$ & $0$ & $2$ & $0.015585$ & $3.93\times10^{-12}$ & $1.13\times10^{-12}$ & $3.82\times10^{-14}$ & $0.1951$ \\
		\addlinespace[2pt]
		$2$ & $0$ & $0$ & $0.012347$ & $4.22\times10^{-11}$ & $1.00\times10^{-14}$ & $1.04\times10^{-14}$ & $0.02885$ \\
		$2$ & $0$ & $1$ & $0.017052$ & $5.83\times10^{-11}$ & $9.34\times10^{-14}$ & $9.09\times10^{-14}$ & $0.04072$ \\
		$2$ & $0$ & $2$ & $0.021758$ & $5.33\times10^{-11}$ & $2.33\times10^{-13}$ & $2.38\times10^{-13}$ & $0.05658$ \\
		$2$ & $0$ & $22$ & $0.115870$ & $2.12\times10^{-9}$ & $6.01\times10^{-13}$ & $5.63\times10^{-13}$ & $0.2112$ \\
		\addlinespace[2pt]
		$2$ & $-1$ & $0$ & $0.006348$ & $3.14\times10^{-13}$ & $6.38\times10^{-14}$ & $6.30\times10^{-14}$ & $0.2287$ \\
		$2$ & $1$ & $0$ & $0.018346$ & $1.65\times10^{-14}$ & $1.30\times10^{-12}$ & $1.59\times10^{-12}$ & $10.16$ \\
		$2$ & $-1$ & $2$ & $0.015759$ & $4.50\times10^{-12}$ & $9.72\times10^{-15}$ & $1.02\times10^{-14}$ & $0.1603$ \\
		$2$ & $1$ & $2$ & $0.027757$ & $5.52\times10^{-15}$ & $2.98\times10^{-11}$ & $2.88\times10^{-11}$ & $54.09$ \\
		$2$ & $-2$ & $-18$ & $-0.084352$ & $4.44\times10^{-12}$ & $1.90\times10^{-11}$ & $2.51\times10^{-11}$ & $0.3328$ \\
		\addlinespace[2pt]
		$2$ & $-1$ & $24$ & $0.119282$ & $7.09\times10^{-11}$ & $1.78\times10^{-11}$ & $9.11\times10^{-12}$ & $0.342$ \\
		$2$ & $0$ & $50$ & $0.247626$ & $4.71\times10^{-10}$ & $5.18\times10^{-10}$ & $2.20\times10^{-10}$ & $0.1467$ \\
		$2$ & $0$ & $100$ & $0.482905$ & $1.96\times10^{-12}$ & $5.66\times10^{-5}$ & $4.88\times10^{-7}$ & $1.048$ \\
		\bottomrule
	\end{tabular*}
\end{table}

Among all 15 lines, the complex amplitude of $(m,b,n)=(1,0,2)$ agrees with the reference to $3.82\times10^{-14}$ on the fine grid, whereas omitting the time phase derivative raises the error to $19.5\%$ (Table~\ref{tab:inclined-lines}). The strongest line of $(m,b)=(2,0)$ within $|n|\le168$ is $n=22$, where the full projection agrees to $5.63\times10^{-13}$ and omission produces a $21.1\%$ error. Because the reference amplitude of $(m,b,n)=(2,1,2)$ is roughly $4\times10^5$ times smaller than that strong line, omission yields a relative error of $54$, which should not be read as an error of the full waveform.

As a control, on an equatorial orbit with $p=12$, $e=0.4$, and $x=1$ at $\chi=0$ and $0.6$, all six lines with $(j,m,b)=(2,1,0)$ and $n=0,1,2$ agree to better than $6\times10^{-12}$ under the full projection, while omitting the phase derivative raises the error to $2.72\%$--$17.7\%$.

High eccentricity produces sharp variations near pericenter, making high radial sidebands sensitive to angular sampling. On the inclined orbit, all 14 lines except $n=100$ have errors at most $2.20\times10^{-10}$ on the fine grid. For $n=100$ at fixed 128 polar nodes, raising radial nodes from 1024 to 2048 and 4096 yields errors of $2.06\times10^{-6}$, $2.61\times10^{-6}$, and $4.88\times10^{-7}$, with the last two differing by $2.13\times10^{-6}$ of the reference amplitude, so that line is stable only at the parts-per-million level. The reference itself fails to resolve that line at 512 points; increasing its sampling from 2048 to 4096 points reduces the maximum relative change across all 15 lines to $2.09\times10^{-9}$.

This comparison verifies the signs, normalization, and phase derivatives of the tested lines, though it neither bounds truncation across all sidebands nor serves directly as an error bound for finite waveform differences with radiation reaction and external forces (tested numerically in Sec.~\ref{sec:validation}).

\section{Exterior Tides and Estimation of Pericenter Timing}
\label{app:response}

\subsection{Effect of Reference Position on Far-Field Forces}
\begin{figure}[!htbp]
	\centering
	\includegraphics[width=.96\linewidth]{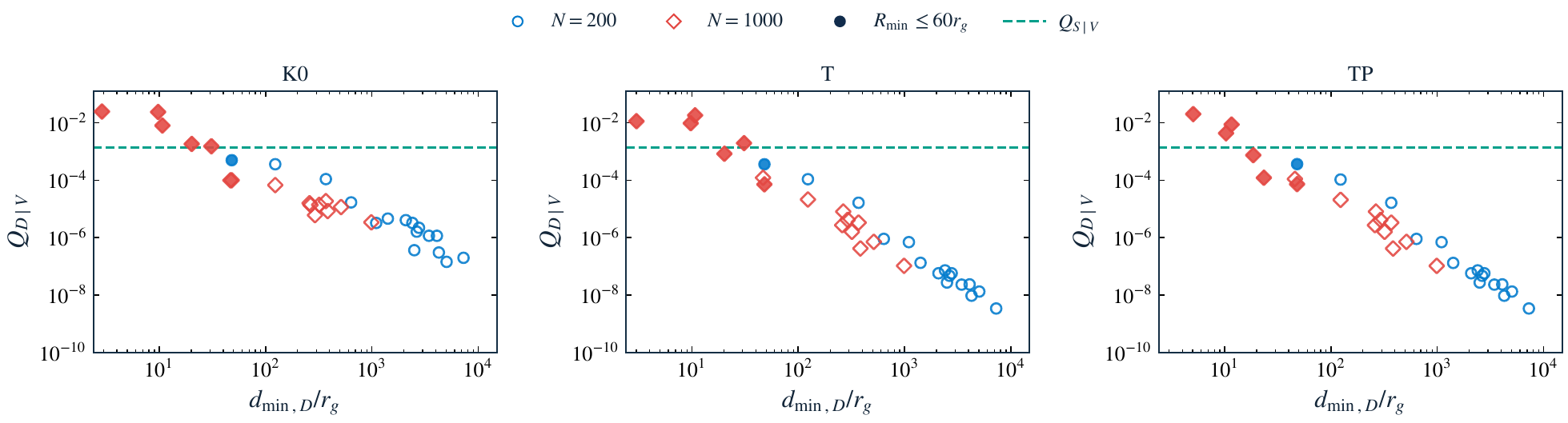}
	\caption{\label{fig:population}Closest separations and complex strain differences from vacuum over four days. Left to right: direct gravity K0, differential gravity T, and differential gravity TP with member precession, using the same 16 paired realizations. Filled symbols indicate that a member enters the $60r_g$ sphere, and open symbols indicate that all members stay outside; the horizontal axis shows the closest distance to the secondary, while the fill encodes the closest distance to the central black hole. The smooth reference is identical at both values of $N$.}
\end{figure}

\begin{figure}[!htbp]
	\centering
	\includegraphics[width=.80\linewidth]{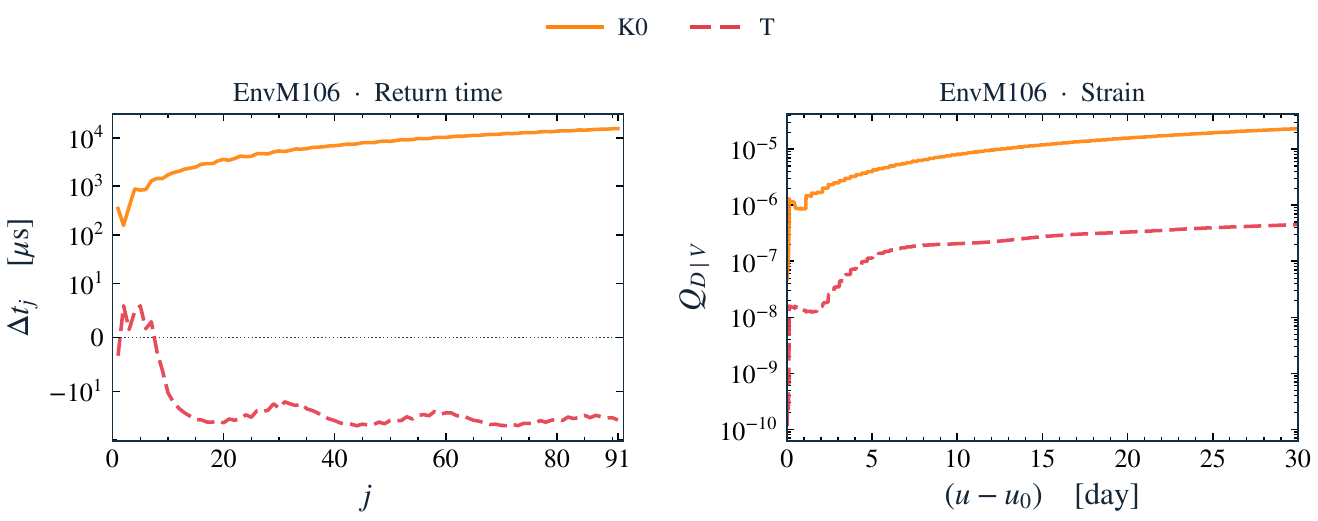}
	\caption{\label{fig:weak}Comparison over thirty days for the distant realization \texttt{EnvM106}. Left: signed timing shift at matching pericenter passages, using a linear scale near zero to show sign crossings. Right: cumulative relative waveform deviation from the same retarded time origin. Models K0 and T share all Keplerian member trajectories and the same vacuum reference.}
\end{figure}

Waveforms in Figs.~\ref{fig:population}, \ref{fig:weak}, and~\ref{fig:rank} use the single $(2,+2)$ mode, while orbital events are independent of mode choice. Closest separations and waveform deviations over four days for the fiducial samples appear in Fig.~\ref{fig:population}; the smooth reference gives $Q_{S|V}=1.4044\times10^{-3}$ in $(2,+2)$ and $1.4856\times10^{-3}$ across all 77 modes.

When comparing environments, deviations from vacuum must be distinguished from deviations from the smooth waveform. By the triangle inequality,
\begin{equation}
	\left|\frac{\|H_D-H_S\|}{\|H_S-H_V\|}-1\right|\leq\mathcal A .
	\label{eq:triangle-main}
\end{equation}
Whenever $\mathcal A\ll1$, the difference between D and S nearly equals that between S and V, so a large $Q_{D|S}$ mainly reflects the smooth reference itself. Across all 16 paired TP waveforms, increasing $N$ fivefold gives a paired median ratio of $0.99992$ for $Q_{D|S}$; judging the dependence on member number from that ratio alone would miss the change in $Q_{D|V}$.

In \texttt{EnvM106} with $N=200$, the closest member stays about $2403r_g$ from the secondary over thirty days. Applying direct gravity to the secondary alone delays passage 91 by $15.45\,\mathrm{ms}$ relative to vacuum; subtracting the central black hole's acceleration turns this into an advance of $38.78\,\mu\mathrm s$ and lowers the monthly $Q_{D|V}$ by a factor of about 52, from $2.33\times10^{-5}$ to $4.52\times10^{-7}$ (Fig.~\ref{fig:weak}). The millisecond delay in this case comes mainly from omitting the subtraction of the central black hole's acceleration, while the remaining weak response can be tested directly against outer tidal forces through the period shift per orbit.

\subsection{Pericenter Timing Shifts From Instantaneous External Forces}
Denote the six-dimensional state by $\bm z=(p,e,x,q_r,q_\theta,q_\phi)$, where $\bm q$ are the Mino angles. Let $\bm b$ be the environmental acceleration mapped to BL coordinates, with $\dot{\bm z}=\bm F(t,\bm z,\lambda\bm b)$ and $\lambda$ introduced solely to define the variation. Evaluating $\mathsf A=\partial_{\bm z}\bm F|_{\rm V}$ and $\mathsf B=\partial_{\bm b}\bm F|_{\rm V}$ along the vacuum inspiral with radiation reaction, and letting $\bm b_V(s)$ be the perturbation evaluated on the vacuum trajectory for the given member orbits, the first-order response $\bm y=\partial_\lambda\bm z|_0$ from a shared initial state obeys
\begin{align}
	\dot{\bm y}&=\mathsf A\bm y+\mathsf B\bm b_V,\qquad\bm y(0)=0,\nonumber\\
	\bm y(t)&=\int_0^t\bm\Phi(t,s)\mathsf B(s)\bm b_V(s)\,\mathrm ds,\qquad
	\partial_t\bm\Phi=\mathsf A(t)\bm\Phi,\quad\bm\Phi(s,s)=\mathsf 1 .
	\label{eq:app-variation}
\end{align}
Here $\bm\Phi$ propagates an infinitesimal state shift forward along the orbit: two perturbations of equal magnitude at different orbital phases can shift the next pericenter passage in opposite directions.

Each pericenter passage is a simple upward zero crossing of the actual radial velocity $v^r=\mathrm dr/\mathrm dt$. Expanding $v^r(t_j^D)=0$ to first order about $t_j^V$ gives the first-order estimate (in units of $t_g$)
\begin{equation}
	\widehat{\Delta t}_j=-\left.\frac{\nabla_{\bm z}v^r}{\dot v^r}\right|_{t_j^V}
	\int_0^{t_j^V}\bm\Phi(t_j^V,s)\mathsf B(s)\bm b_V(s)\,\mathrm ds,
	\qquad
	\widehat{\delta P}_j=\widehat{\Delta t}_j-\widehat{\Delta t}_{j-1}.
	\label{eq:app-time-event}
\end{equation}
By the osculating condition in Eq.~\eqref{eq:method-velocity}, the actual velocity at fixed $\bm z$ has no explicit dependence on the external force, so the numerator in Eq.~\eqref{eq:app-time-event} requires only state derivatives. Estimating passage $j$ needs only the initial state, the vacuum solution, and the member trajectories up to that time, while reference values come from independent root finding on the full perturbed orbit. To avoid divergence when an individual $\delta P_j$ crosses zero, we define for each orbit
\begin{equation}
	L_P=\frac{\sum_{j=1}^n|\widehat{\delta P}_j-\delta P_j|}
	{\sum_{j=1}^n|\delta P_j|}.
	\label{eq:lp}
\end{equation}

\begin{figure}[!htbp]
	\centering
	\includegraphics[width=.96\linewidth]{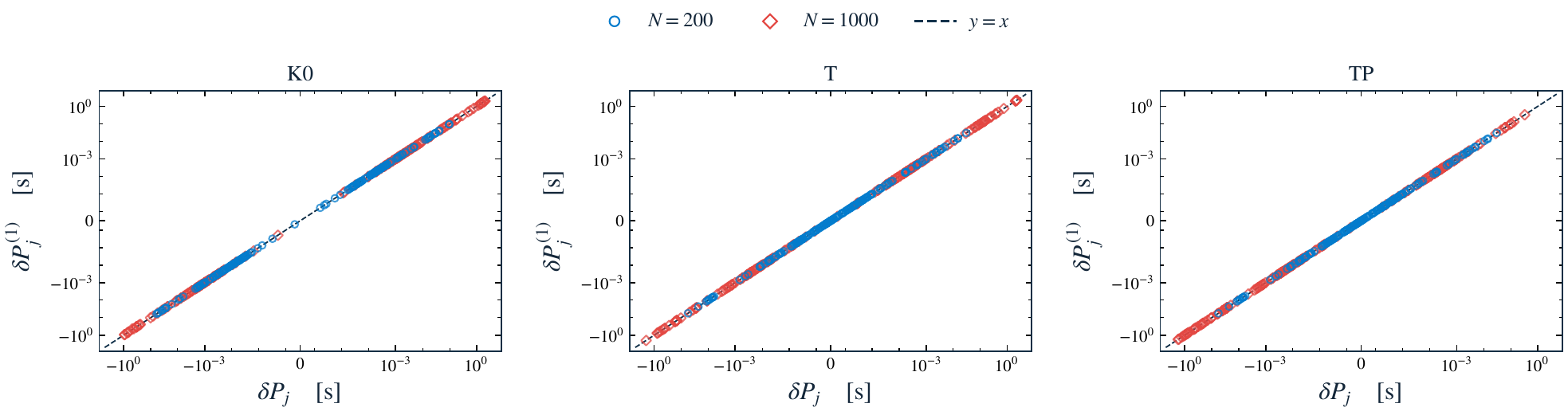}
	\caption{\label{fig:forecast}Comparison of first-order estimates of period shifts per orbit against integration under the full force. Left to right: K0, T, and TP, each showing 384 points from 32 configurations, with orbits correlated across passages. Both axes use a linear scale near $|\delta P|<10^{-6}\,\mathrm s$ and a logarithmic scale outside; all realizations share the same vacuum state transition matrix, with forces evaluated along the vacuum orbit.}
\end{figure}

Across the 96 orbits spanning four days (16 base realizations, two values of $N$, and three models, with 12 passages per orbit), evaluating each model's full external force along the vacuum trajectory yields a maximum $L_P$ of only $0.5011\%$, and all 1152 period shifts match the full integration in sign (Fig.~\ref{fig:forecast}). This tests the dynamical response for known member orbits; it does not imply that unknown perturbations can be inferred from past passages, nor that the same accuracy persists after a close flyby.

\subsection{Effect of Member Motion on Tidal Period Estimates}

Keeping the orbital response in Eq.~\eqref{eq:app-time-event} fixed, we vary only the input tidal force for exterior configurations: mapping first the frozen initial term $\mathsf T(0)\bm X_V(t)$ and then the evolving term $\mathsf T(t)\bm X_V(t)$ to BL coordinates, and comparing both against the full T integration. Both approximations retain the secondary's radial motion and precession, differing only in whether member motion updates the tidal field.

\begin{figure}[!htbp]
	\centering
	\includegraphics[width=.79\linewidth]{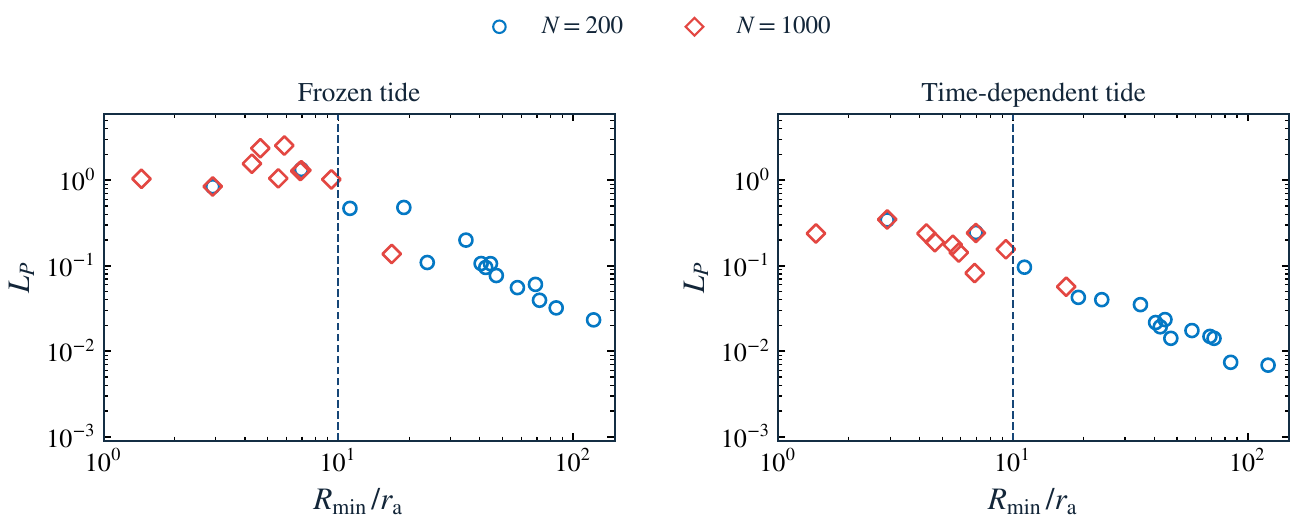}
	\caption{\label{fig:tides}Errors in period shift estimates per orbit for exterior configurations. Left: frozen initial tidal term $\mathsf T(0)$. Right: tidal term $\mathsf T(t)$ updated with member motion. The horizontal axis shows the minimum distance of any member to the center over four days, with a vertical line at ten apocenter radii; both panels compare against full integration of Eq.~\eqref{eq:differential}.}
\end{figure}

Including member motion improves the period estimate for all 25 exterior configurations, reducing the median $L_P$ from $46.88\%$ to $5.69\%$ (Fig.~\ref{fig:tides}). Restricting further to $R_{\min}>600r_g$ ($r_{\rm a}/R_{\min}<0.1$), the median across the 14 qualifying configurations drops from $10.07\%$ to $2.05\%$. Having $R_{\min}>60r_g$ alone does not ensure accuracy of the lowest-order far-field expansion; members near the apocenter sphere require higher spatial multipoles, explaining why first-order computation using the full differential force outperforms keeping only $\mathsf T(t)$ from Eq.~\eqref{eq:tide}.

\begin{figure}[!htbp]
	\centering
	\includegraphics[width=.79\linewidth]{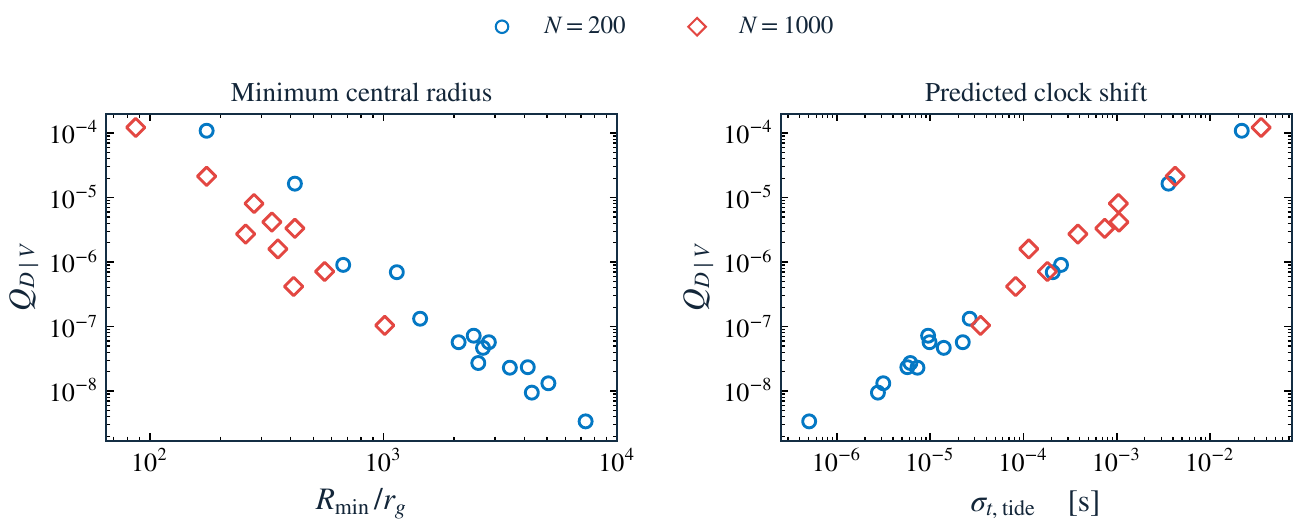}
	\caption{\label{fig:rank}Waveform deviation over four days for exterior clusters versus geometric and dynamical indicators. Left: minimum distance to the center. Right: root-mean-square cumulative timing shift over 12 passages estimated from evolving tides. The vertical axis shows the $(2,+2)$ relative waveform deviation under differential gravity T, with 15 points at $N=200$ and 10 at $N=1000$ sharing base realizations.}
\end{figure}

To connect this orbital mechanism to the waveform, we build the root-mean-square timing shift
\[
  \sigma_t=t_g[n^{-1}\sum_{j=1}^n(\widehat{\Delta t}_j)^2]^{1/2}
\]
solely from the first-order estimate with evolving tides. For $N=200$ and $1000$, the Spearman rank correlation between $\sigma_t$ and the computed $Q_{D|V}$ reaches $0.964$ and $0.976$, remaining at least $0.956$ and $0.967$ under leave-one-out removal of any base realization (Fig.~\ref{fig:rank}). Using $R_{\min}$ alone gives correlations of $-0.975$ and $-0.842$, slightly stronger in the first group; however, Eq.~\eqref{eq:app-time-event} also supplies the sign and magnitude in seconds of every passage shift without reducing the full radiation difference to a pure time shift.

This correlation does not depend on mode choice or sample selection. After recomputing all 77 modes directly from the finite difference between point-particle sources as in Fig.~\ref{fig:sorting} (left) of the main text, the maximum $\mathcal E_H$ across exterior configurations is only $0.110\%$ for $N=200$ and $0.00286\%$ for $N=1000$, so all $15/15$ and $10/10$ configurations satisfy $\mathcal E_H<1\%$ with no exclusions. On both coarse and fine grids, the rank correlation between $\sigma_t$ and $Q_{D|V}$ remains $0.964$ for the first group and $0.976$ for the second, matching the $(2,+2)$ result in Fig.~\ref{fig:rank}.

\newpage
\section{Close Flyby Geometry, Energy Exchange, and Member Trajectories}
\label{app:encounter}

This section retains the actual pericenter passages of each orbit (Sec.~\ref{sec:strong} of the main text). To separate effects of the force model from radiation mode selection, waveforms here use the single $(2,+2)$ mode; results across all 77 modes for T and across member trajectory models appear in Table~\ref{tab:multi}.

\subsection{Accumulation of Period Shifts After a Single Flyby}

Far-field tides allow external forces to be evaluated along the vacuum orbit, whereas a close flyby tests the weakest link of that approximation: a small displacement of the secondary can markedly alter the force at closest approach. To separate the physical flyby effect from first-order estimation error, we track the force, orbital energy, and waveform on a single realization before varying the central black hole's acceleration and the member trajectories.

Over four days, \texttt{EnvM058} shows no unusually large deviation: with 200 members on Keplerian orbits, model K0 yields $Q_{D|V}=0.050\%$. By passage 91, however, while the pericenter radius remains $6.64r_g$ (very close to the vacuum value of $6.67r_g$), the passage arrives about $173\,\mathrm s$ early.

\begin{figure}[!htbp]
	\centering
	\includegraphics[width=0.85\linewidth]{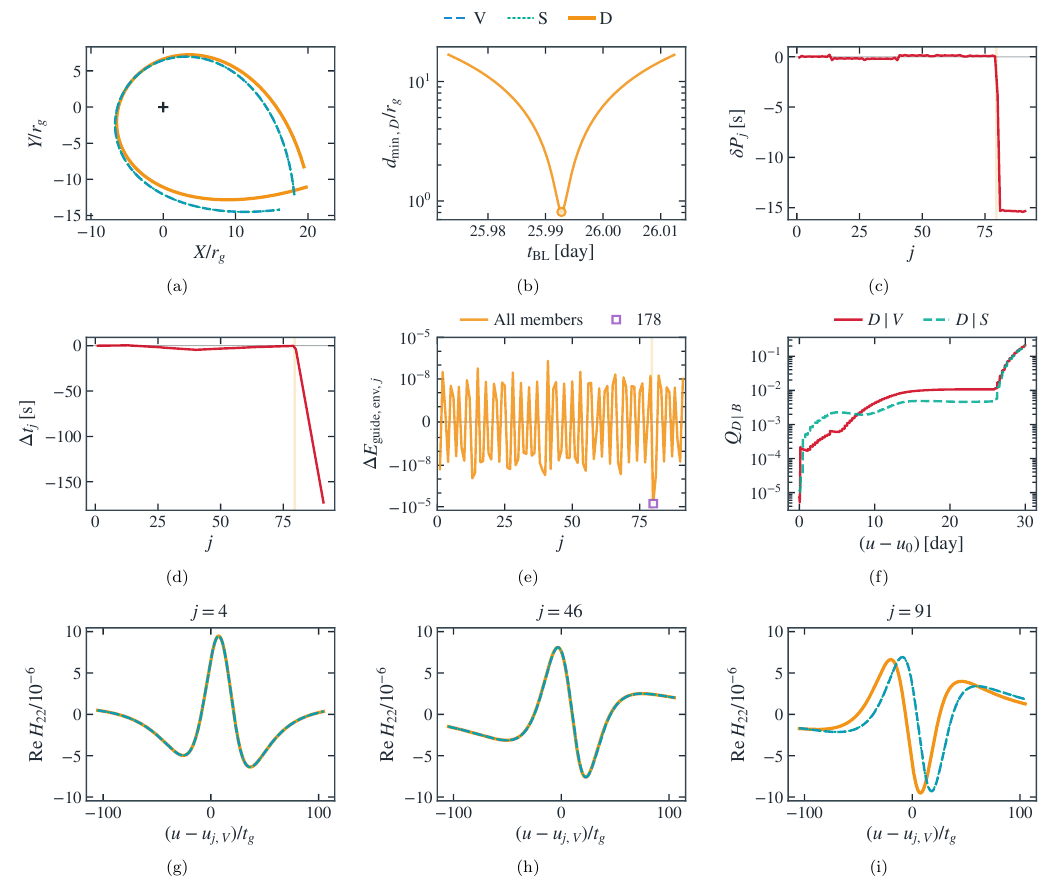}
	\caption{Apocenter flyby in the direct gravity K0 case \texttt{EnvM058} ($N=200$, $p=12$, $e=0.8$). (a) Trajectory projection onto the auxiliary $X$--$Y$ plane near vacuum passage 91, with a cross marking the central black hole. (b) Closest member distance along orbit D around the passage of member 178. (c,d) Period shift per orbit and cumulative pericenter timing shift for D relative to V, with shading marking the flyby interval. (e) Cluster contribution to the specific osculating geodesic energy per orbit, overlaid with the contribution of member 178 alone. (f) Cumulative complex strain difference from $u_0=800t_g$. (g--i) Real waveforms of V, S, and D at three pericenter passages. Events are paired by passage index and waveforms are compared at shared retarded time.}
	\label{fig:month}
\end{figure}

The jump is triggered between passages 79 and 80 (Fig.~\ref{fig:month}). At BL day $25.993$, with the secondary near $r\simeq60r_g$, member 178 passes within about $0.81r_g$. Normalized to the central Newtonian gravity, $|\bm a_D|r^2/(GM)$ briefly spikes from its monthly median of $3.3\times10^{-7}$ to $6.4\%$, and the orbital integral of the cluster's rate of change of osculating geodesic energy $\int\dot E_{\rm env}\,\mathrm dt$ over that orbit is about $-6.0\times10^{-6}$. Evaluating only member 178 along the same perturbed trajectory differs from summing all members by less than $10^{-5}$ in relative terms. This integral measures the change in specific energy of the osculating geodesic, distinct from Newtonian work in auxiliary Euclidean coordinates and from energy carried away by gravitational waves.

\begin{figure}[!htbp]
	\centering
	\includegraphics[width=0.79\linewidth]{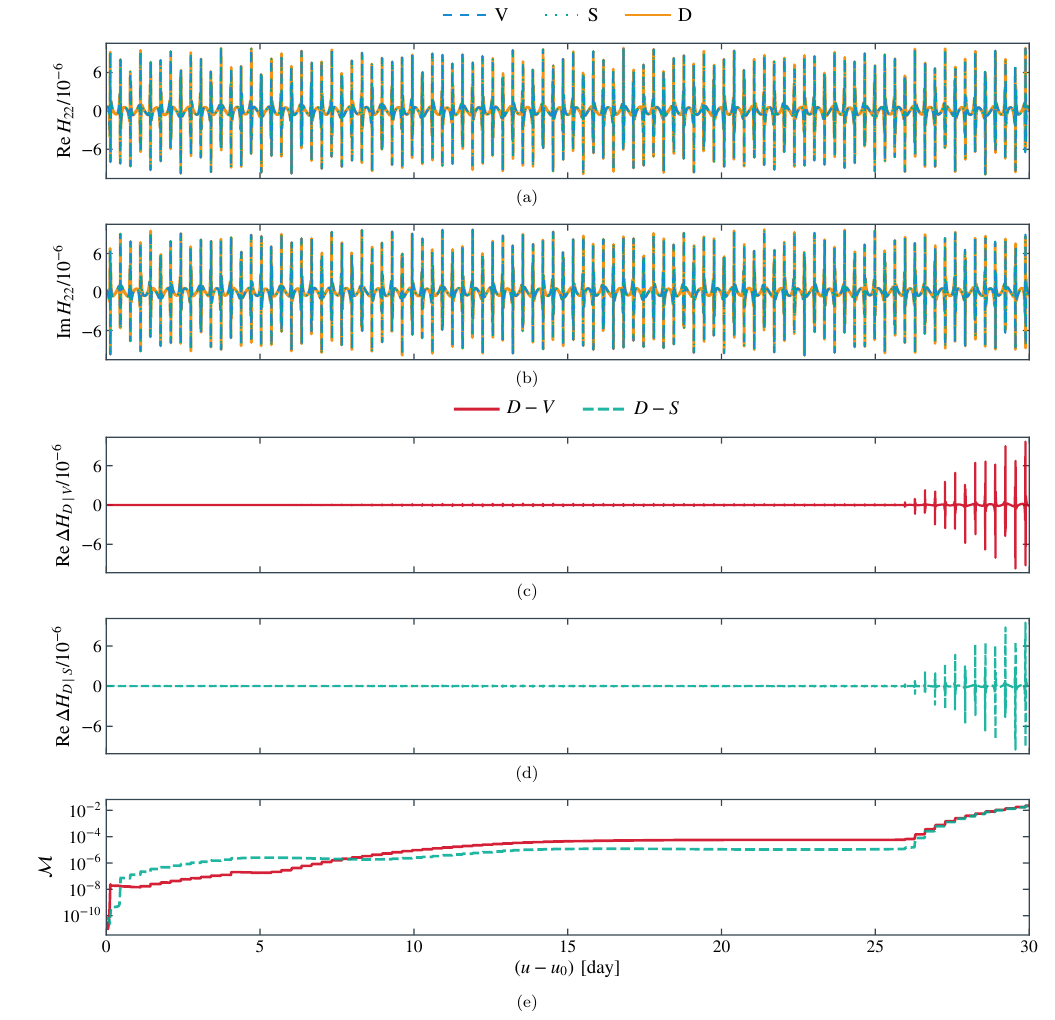}
	\caption{Continuous strain evolution over 30 days for \texttt{EnvM058}/C002 under direct gravity K0 ($p=12$, $e=0.8$, $N=200$). Top two panels: real and imaginary parts of $H_{22}$ for V, S, and D on a common amplitude scale. Middle two panels: differences in real strain (red for D--V, teal for D--S). Bottom panel: cumulative mismatch defined by Eq.~\eqref{eq:fixedmismatch}, integrated from $u_0=800t_g$ to the horizontal axis. All five panels share a common time axis covering all 244765 sample points.}
	\label{fig:fullmonth}
\end{figure}

Passage 79 arrives only $0.28\,\mathrm s$ early and passage 80 about $4\,\mathrm s$ early; most of the advance accumulates after the member departs, as the next 11 radial periods each remain shorter by roughly $15\,\mathrm s$, adding another $169\,\mathrm s$. The flyby force itself lasts only briefly, but the altered period compounds at every subsequent passage, concentrating the monthly waveform difference in the final days (Fig.~\ref{fig:fullmonth}). Over the full thirty days, $Q_{D|V}=21.07\%$ corresponds to a mismatch of $0.0222$, as the two metrics are defined differently (Sec.~\ref{app:timing}).

\subsection{Phase Shifts and Burst Time Shifts}

Writing the complex strain as $H_X=A_X\exp(i\varphi_X)$ with $\delta\varphi=\arg(H_D H_V^*)$ separates the waveform difference into amplitude and phase terms:
\begin{align}
	|H_D-H_V|^2={}&(A_D-A_V)^2 \nonumber\\
	&+4A_D A_V\sin^2(\delta\varphi/2).
	\label{eq:mode-split}
\end{align}
In the K0 case above, the phase term accounts for about $98\%$ of the monthly squared norm of the strain difference. Evaluated at the peak of the vacuum burst, the relative phase grows from $-0.013\,\mathrm{rad}$ at passage 79 to about $-1.1\,\mathrm{rad}$ at passage 91. Phase shifts can also arise from altered emission directions; to isolate the part tied directly to pericenter timing, we build a monotonic interpolation $w(\tau_j^D)=\tau_j^B$ in source slice time $\tau=t+k(r)$ and define, on the same time basis in units of $t_g$,
\begin{align}
	d_{\rm t}(u)&=H_B(w(u))-H_B(u),\nonumber\\
	d_{\rm r}(u)&=\Delta H_{D|B}(u)-d_{\rm t}(u).
	\label{eq:prd-warp}
\end{align}
This map uses only pericenter event times while retaining the original waveform difference as a control, without equating source events with peaks at infinity. Over the shared valid interval, the ratio of the residual norm to the full difference norm in \texttt{EnvM058} drops from $92\%$ at burst 79 to $31\%$ at burst 91. Because the two terms are not orthogonal, the remaining percentage cannot be equated directly with a pure timing contribution (boundaries and cross terms are examined in Sec.~\ref{app:timing}).

\subsection{Dependence of Flyby Outcomes on Member Trajectories}

At closest approach, member 178's acceleration on the central black hole is only $1.8\times10^{-4}$ of its acceleration on the secondary. Keeping Keplerian member trajectories and subtracting the central black hole's acceleration therefore leaves the flyby largely intact: full integration of model T gives a minimum separation of $0.80r_g$, an advance of about $178\,\mathrm s$ at passage 91, and $Q_{D|V}$ still more than 20 times that of the smooth model (Table~\ref{tab:ephemerides}), in sharp contrast to the strong suppression seen for the distant cluster in Fig.~\ref{fig:weak}.

\begin{table}[!htbp]
	\caption{\label{tab:ephemerides}Comparison over thirty days across force and member trajectory models ($N=200$, fiducial orbit). Here $t_{\min}$ is measured from the initial BL event, $\Delta t_{91}$ is D minus V, and waveform metrics span the full thirty days with shared $Q_{S|V}=0.01019$. Models K0, P, and G use direct gravity, while T, TP, and TG subtract the central black hole's acceleration; the two trajectory variations add pericenter precession to all members (P, TP) or place the passing member on a Kerr geodesic (G, TG). All rows share a common wave propagation setup; numerical controls appear in Sec.~\ref{sec:validation}.}
	\centering\small
	\begin{tabular}{llrrrrrr}
		\toprule
		Realization & Model & $d_{\min,D}/r_g$ & $t_{\min}$ (d) & $\Delta t_{91}$ (s) & $Q_{D|V}$ & $Q_{D|S}$ & $\mathcal A$\\
		\midrule
		EnvM106 & K0 & $2403$ & $0.06931$ & $0.01545$ & $2.33\times10^{-5}$ & $0.01021$ & $0.002291$ \\
		& T & $2403$ & $0.06931$ & $-3.88\times10^{-5}$ & $4.52\times10^{-7}$ & $0.01019$ & $4.44\times10^{-5}$ \\
		\addlinespace[2pt]
		EnvM058 & K0 & $0.8089$ & $25.99$ & $-172.7$ & $0.2107$ & $0.2056$ & $20.68$ \\
		& T & $0.7971$ & $25.99$ & $-178$ & $0.2147$ & $0.2102$ & $21.07$ \\
		& P & $30.57$ & $21.65$ & $-8.671$ & $0.03209$ & $0.02228$ & $3.149$ \\
		& TP & $30.63$ & $21.65$ & $9.844$ & $0.01682$ & $0.02667$ & $1.65$ \\
		& G & $9.072$ & $23.68$ & $81.03$ & $0.155$ & $0.1648$ & $15.21$ \\
		& TG & $9.067$ & $23.68$ & $49.41$ & $0.09912$ & $0.109$ & $9.727$ \\
		\addlinespace[2pt]
		k0002 & K0 & $17.83$ & $19.88$ & $23.45$ & $0.03907$ & $0.04601$ & $3.834$ \\
		& T & $17.74$ & $19.88$ & $57.13$ & $0.08381$ & $0.09221$ & $8.225$ \\
		& P & $26.39$ & $19.85$ & $20.77$ & $0.03399$ & $0.04034$ & $3.335$ \\
		& TP & $26.41$ & $19.85$ & $55.11$ & $0.08437$ & $0.09334$ & $8.28$ \\
		& G & $14.17$ & $20.03$ & $-74.2$ & $0.1081$ & $0.101$ & $10.61$ \\
		& TG & $14.65$ & $20.03$ & $-122.1$ & $0.1948$ & $0.1864$ & $19.12$ \\
		\bottomrule
	\end{tabular}
\end{table}

\begin{figure}[!htbp]
	\centering
	\includegraphics[width=.85\linewidth]{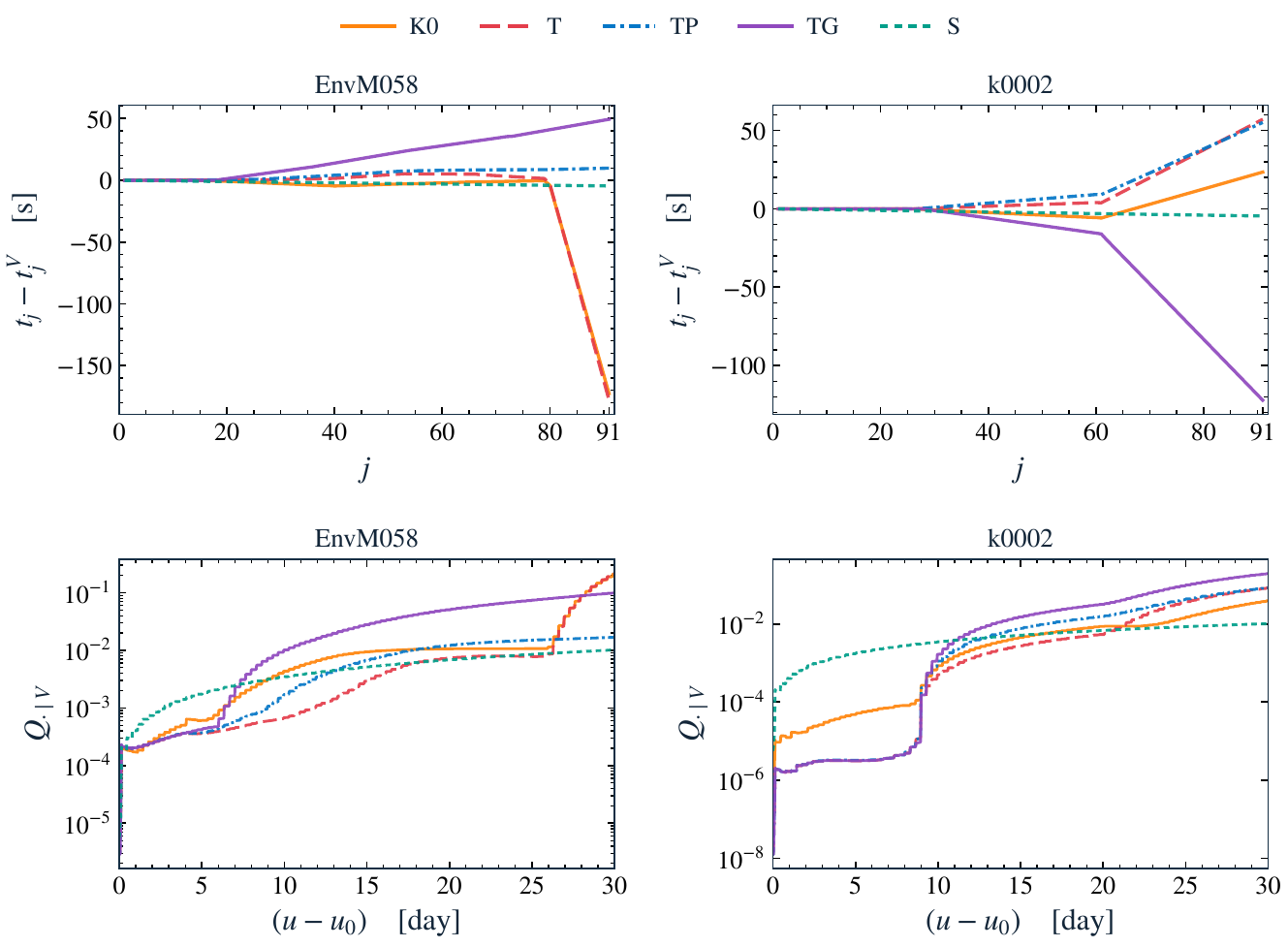}
	\caption{\label{fig:month-models}Continuous evolution of two realizations with close flybys. Left: \texttt{EnvM058}; right: \texttt{k0002}. Top panels show BL timing shifts at matching pericenter passages; bottom panels show cumulative relative waveform deviations from $u_0=800t_g$. All models retain 200 members; changing the member trajectory alters the flyby date, separation, and relative direction together.}
\end{figure}

By contrast, the flyby separation is highly sensitive to the member trajectory model. Adding weak-field pericenter precession increases the minimum separation in \texttt{EnvM058} to about $31r_g$; placing only member 178 on a Kerr geodesic from the same initial state shifts closest approach to day $23.68$ at $9.07r_g$, turning passage 91 into a delay of $49.4\,\mathrm s$ with a monthly deviation of about $9.9\%$. In the independent realization \texttt{k0002}, moving member 32 onto a Kerr geodesic flips passage 91 from a delay of $57\,\mathrm s$ to an advance of $122\,\mathrm s$ (Fig.~\ref{fig:month-models}). Both TG runs still exceed S, yet the sign of the timing shift reverses with the member trajectory. Estimating the exact advance or delay produced by a single member therefore requires accurate relative positions and velocities at encounter.

Cases spanning four days show the same sensitivity. Taking all four configurations with $\mathcal A>1$ in model T and changing the trajectory of each dominant member (Table~\ref{tab:tail}): moving from TP to TG raises the closest separation of \texttt{EnvM143} from $11.62r_g$ to $43.04r_g$ while shrinking that of \texttt{EnvM185} from $18.61r_g$ to $11.11r_g$, moving the two across $\mathcal A=1$ in opposite directions. Although three of the four still exceed the smooth reference under each trajectory model, the specific members swap; because these four were selected based on T, $3/4$ cannot be used to estimate a population fraction.

\begin{table}[!htbp]
	\caption{\label{tab:tail}Four realizations exceeding the smooth reference under differential gravity T over four days ($N=1000$). Columns list the ratio $\mathcal A$ with the same vacuum denominator; the member column identifies the member moved to a Kerr geodesic in TG.}
	\centering\small
	\begin{tabular}{lcrrrr}
		\toprule
		Realization & Member & K0 & T & TP & TG\\
		\midrule
		EnvM059 & 665 & 17.05 & 6.91 & 3.09 & 3.41 \\
		EnvM136 & 681 & 17.70 & 8.13 & 14.42 & 18.53 \\
		EnvM143 & 282 & 5.74 & 13.04 & 6.24 & 0.86 \\
		EnvM185 & 968 & 1.09 & 1.40 & 0.53 & 1.54 \\
		\bottomrule
	\end{tabular}
\end{table}

\subsection{Breakdown of the First-Order Vacuum Approximation}

\begin{figure}[!htbp]
	\centering
	\includegraphics[width=.82\linewidth]{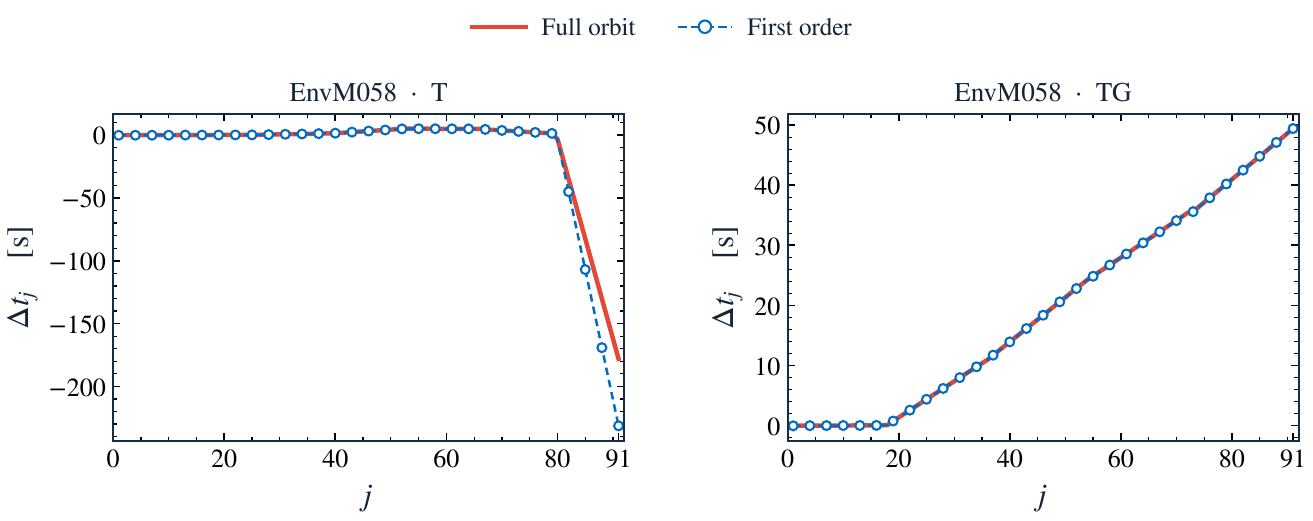}
	\caption{\label{fig:breakdown}First-order pericenter estimates versus full integration for \texttt{EnvM058}. Left: all members on Keplerian orbits; right: only member 178 moved to a Kerr geodesic, with the central black hole's acceleration subtracted in both panels. First-order estimate curves are computed along the vacuum orbit and the respective member trajectories without reinitialization after the flyby.}
\end{figure}

Applying the first-order estimate in Eq.~\eqref{eq:app-time-event} to the two flybys of \texttt{EnvM058} illustrates when linearization fails (Fig.~\ref{fig:breakdown}). Under Keplerian member orbits T, the first-order estimate predicts an advance of $231\,\mathrm s$ at passage 91 versus $178\,\mathrm s$ from full integration, giving $L_P=28.3\%$. The error forms at closest approach: the perturbed orbit is already displaced by $0.292r_g$ from the vacuum orbit, or $36.6\%$ of its separation from member 178, and evaluating the force at the shifted position alone changes that member's acceleration vector by about $68\%$. Although the first-order response tracks earlier displacements, it still evaluates later forces on the unperturbed vacuum orbit and miscalculates the energy exchange.

Under the Kerr geodesic trajectory TG, the ratio of orbital displacement to flyby separation drops to $2.1\%$, and the first-order estimate gives a delay of $49.43\,\mathrm s$ versus $49.41\,\mathrm s$ from full integration ($L_P=0.174\%$). In \texttt{k0002} under TG, first-order estimation and full evolution yield advances of $124.4\,\mathrm s$ and $122.1\,\mathrm s$ ($L_P=1.86\%$); in the distant control \texttt{EnvM106} under T, they give advances of $38.789\,\mu\mathrm s$ and $38.779\,\mu\mathrm s$. Validity of the first-order approximation therefore depends on the orbital displacement relative to the local scale over which the external force varies; the typical ratio of external to central force over the month does not diagnose this breakdown, and the present cases do not establish a universal threshold.

\section{Relation Between Burst Phase and Pericenter Timing}
\label{app:timing}
\label{app:measurements}

This section uses the $(2,+2)$ mode under K0. Relative deviation and mismatch use the shared inner product $\langle f,g\rangle_I=\int_I f g^*\,\mathrm d(u/t_g)$ and $\|f\|_I^2=\langle f,f\rangle_I$:
\begin{align}
	Q_{A|B}&=\frac{\|H_A-H_B\|_I}{\|H_B\|_I}, \label{eq:q}\\
	\mathcal M_{A|B}&=1-\frac{\operatorname{Re}\langle H_A,H_B\rangle_I}
	{\|H_A\|_I\|H_B\|_I}, \label{eq:fixedmismatch}
\end{align}
without time, phase, or amplitude alignment. Unless noted otherwise for a shared truncated window, waveforms spanning four and thirty days begin at $u=800t_g$ and end at $u/t_g=17117.58$ and $123181.85$, respectively, while orbital events start at $t_{\rm BL}=0$.

Table~\ref{tab:monthend} lists both the full window of thirty days and a shared window of $29.804$ days. The latter includes an independent realization \texttt{000004} (distinct from \texttt{k0002} in Table~\ref{tab:ephemerides}), whose closest member approaches within about $1.3r_g$ and delays passage 91 by roughly $410\,\mathrm s$. Truncating to the shared window allows direct comparison of its $61.2\%$ waveform deviation with $18.7\%$ for \texttt{EnvM058}.

\begin{table}[!htbp]
	\small
	\caption{\label{tab:monthend}Monthly waveform deviations and mismatches under direct gravity K0 ($N=200$, $m_\star=50M_\odot$). Top: full 30 days ($800\le u/t_g\le123181.85$). Bottom: shared window of 29.804 days (ending at $u/t_g=122381.85$); no smooth reference was computed for \texttt{000004}.}
	\centering
	\setlength{\tabcolsep}{6pt}
	\begin{tabular}{lccccccc}
		\toprule
		Realization & $p$ & $e$ & $Q_{D|V}$ & $Q_{S|V}$ & $Q_{D|S}$ & $\mathcal M_{D|V}$ & $\mathcal M_{D|S}$ \\
		\midrule
		EnvM016 & 12 & 0.8 & $1.745\times10^{-6}$ & $0.01019$ & $0.01019$ & $1.523\times10^{-12}$ & $5.190\times10^{-5}$\\
		EnvM058 & 12 & 0.8 & $0.2107$ & $0.01019$ & $0.2056$ & $0.02219$ & $0.02113$\\
		EnvM106 & 12 & 0.8 & $2.335\times10^{-5}$ & $0.01019$ & $0.01021$ & $2.726\times10^{-10}$ & $5.214\times10^{-5}$\\
		EnvM106 & 20 & 0.2 & $4.650\times10^{-6}$ & $0.00061604$ & $6.207\times10^{-4}$ & $1.081\times10^{-11}$ & $1.926\times10^{-7}$\\
		EnvM106 & 20 & 0.9 & $7.283\times10^{-5}$ & $0.017664$ & $0.01773$ & $2.652\times10^{-9}$ & $1.572\times10^{-4}$\\
		\midrule
		EnvM058 & 12 & 0.8 & $0.18745$ & $0.010070$ & $0.18250$ & $0.017563$ & $0.016648$\\
		000004 & 12 & 0.8 & $0.61214$ & --- & --- & $0.18737$ & ---\\
		\bottomrule
	\end{tabular}
\end{table}

The three full monthly $(12,0.8)$ orbits in Table~\ref{tab:monthend} share the same V and S references. Setting $a_H=\|H_A\|_I/\|H_B\|_I$, relative deviation and mismatch on a shared time basis obey $Q_{A|B}^2=(a_H-1)^2+2a_H\mathcal M_{A|B}$, so $Q_{D|V}=0.2107$ for \texttt{EnvM058} corresponds to $\mathcal M_{D|V}=0.02219$.

The relative phase near passage $j$ is read by locating the peak of $|H_V(u)|$ within $|u-t_j^V|\le150t_g$ and taking the principal value of $\arg(H_D H_V^*)$ at that same $u$, while the integral in Eq.~\eqref{eq:mode-split} keeps all sample points. The BL window of 30 days contains 91 pericenter passages, whereas the retarded time window of 30 days starting at $u=800t_g$ also captures the burst from passage 92. Changing the wave propagation grid shifts the phase share by less than $9\times10^{-9}$ in absolute value and shifts the first 91 peak phase differences by less than $8\times10^{-7}\,\mathrm{rad}$.

\subsection{Finite Windows and Source Event Mapping}

For a shifted burst \(H_{\rm shift}(u)=H_{\rm B}(u-\delta u)\), Eq.~\eqref{eq:packet-clock} of the main text gives the first-order difference \(-\delta u\,H'_{\rm B}(u)\), with relative norm ratio about \(|\delta u|/\tau_H\), where \(\tau_H=\|H_{\rm B}\|/\|H'_{\rm B}\|\). Over a finite window \(I\), expanding the complex norm gives the exact identity
\begin{align}
	\frac{\|H_{\rm shift}-H_{\rm B}\|_I^2}{\|H_{\rm B}\|_I^2}
	={}&1+\frac{\|H_{\rm shift}\|_I^2}{\|H_{\rm B}\|_I^2}
	\nonumber\\
	&-\frac{2\operatorname{Re}
		\langle H_{\rm B},H_{\rm shift}\rangle_I}
	{\|H_{\rm B}\|_I^2}.
	\label{eq:app-finite-shift}
\end{align}
If both the original and shifted bursts lie entirely inside the window, the normalized squared difference reduces to $2-2\operatorname{Re}\mathcal A_H(\delta u)$, where $\mathcal A_H$ is the normalized autocorrelation; for a monochromatic wave, this equals $4\sin^2(\omega\delta u/2)$, whose square root is $2|\sin(\omega\delta u/2)|$.

In dimensionless source time $\tau=t+k(r)$, because $\dot r_V=0$ at vacuum pericenter, the timing shift between matching events satisfies
\begin{equation}
	\Delta\tau_j=\Delta t_j+k'(r_j^V)\,\delta r(t_j^V)+O(\lambda^2),
	\label{eq:app-source-event}
\end{equation}
where $\delta r$ is the first-order radial displacement at fixed BL time. The map $w$ uses exact event times obtained by root finding from both models (including the shared initial event $j=0$) with shape-preserving piecewise cubic interpolation between nodes. Letting $J$ be the interval where both $u/t_g$ and $w(u/t_g)$ lie inside the valid domain without extrapolation, and setting $d=\Delta H_{D|B}$, Eq.~\eqref{eq:prd-warp} yields
\begin{align}
	\|d\|_J^2
	&=\|d_{\rm t}\|_J^2+\|d_{\rm r}\|_J^2
	+2\operatorname{Re}\langle d_{\rm t},d_{\rm r}\rangle_J .
	\label{eq:app-timing-decomposition}
\end{align}
For D relative to V over thirty days in \texttt{EnvM058}, $J$ covers $99.59\%$ of the duration yet contains only $83.30\%$ of the squared waveform difference norm; within $J$, the squared term from timing shifts, squared residual term, and cross term account for $53.39\%$, $9.84\%$, and $36.77\%$, respectively. By contrast, in \texttt{EnvM016} the timing shift term alone exceeds the full waveform difference and the cross term is negative (Table~\ref{tab:event-warp}). The residual absorbs angular phase, burst shape, and interpolation effects between events; all values of $Q$ and mismatch in the main text and Table~\ref{tab:monthend} remain evaluated on the unwarped original windows.

\begin{table}[!htbp]
	\small
	\caption{\label{tab:event-warp}Share of the complex waveform difference $d=\Delta H_{D|B}$ captured by source event timing shifts. Top and bottom blocks correspond to the full window of 30 days and the shared window of 29.804 days $I$ in Table~\ref{tab:monthend}, with $J\subseteq I$ denoting the interval where both the event map and both waveforms are valid. On $J$, $T=\|d_{\rm t}\|/\|d\|$, $R=\|d_{\rm r}\|/\|d\|$, and $\mathcal I_{\rm tr}=2\operatorname{Re}\langle d_{\rm t},d_{\rm r}\rangle/\|d\|^2$, satisfying $T^2+R^2+\mathcal I_{\rm tr}=1$.}
	\centering
	\setlength{\tabcolsep}{6pt}
	\begin{tabular}{lccccccc}
		\toprule
		Realization & $(p,e)$ & $B$ & $|J|/|I|$ (\%) &
		$\|d\|_J^2/\|d\|_I^2$ (\%) & $T$ & $R$ & $\mathcal I_{\rm tr}$ \\
		\midrule
		EnvM016 & $12,0.8$ & V & 99.60 & 97.96 & 1.6054 & 0.7856 & $-2.1943$ \\
		EnvM016 & $12,0.8$ & S & 99.60 & 97.52 & 1.0028 & 0.0032 & $-0.0056$ \\
		\addlinespace[0.24em]
		EnvM106 & $12,0.8$ & V & 99.60 & 97.54 & 1.4834 & 0.6063 & $-1.5681$ \\
		EnvM106 & $12,0.8$ & S & 99.60 & 97.52 & 1.0041 & 0.0047 & $-0.0082$ \\
		\addlinespace[0.24em]
		EnvM058 & $12,0.8$ & V & 99.59 & 83.30 & 0.7307 & 0.3137 & $+0.3677$ \\
		EnvM058 & $12,0.8$ & S & 99.59 & 83.05 & 0.7232 & 0.3220 & $+0.3733$ \\
		\addlinespace[0.24em]
		EnvM106 & $20,0.2$ & V & 100.00 & 100.00 & 1.1479 & 0.1525 & $-0.3409$ \\
		EnvM106 & $20,0.2$ & S & 100.00 & 100.00 & 1.0948 & 0.0973 & $-0.2080$ \\
		\addlinespace[0.24em]
		EnvM106 & $20,0.9$ & V & 96.36 & 93.32 & 1.2853 & 0.3817 & $-0.7976$ \\
		EnvM106 & $20,0.9$ & S & 96.36 & 89.15 & 1.0025 & 0.0030 & $-0.0051$ \\
		\midrule
		EnvM058 & $12,0.8$ & V & 99.99 & 100.00 & 0.7320 & 0.3100 & $+0.3680$\\
		EnvM058 & $12,0.8$ & S & 99.99 & 100.00 & 0.7244 & 0.3186 & $+0.3737$\\
		000004 & $12,0.8$ & V & 100.00 & 100.00 & 1.0128 & 0.0300 & $-0.0266$\\
		\bottomrule
	\end{tabular}
\end{table}

\section{Supplemental Comparisons of Member Number, Orbital Scale, and Passage Count}
\label{sec:dependence}

\subsection{Increasing Member Number at Fixed Total Mass}
\label{sec:number}

\begin{figure}[!htbp]
	\centering
	\includegraphics[width=\linewidth]{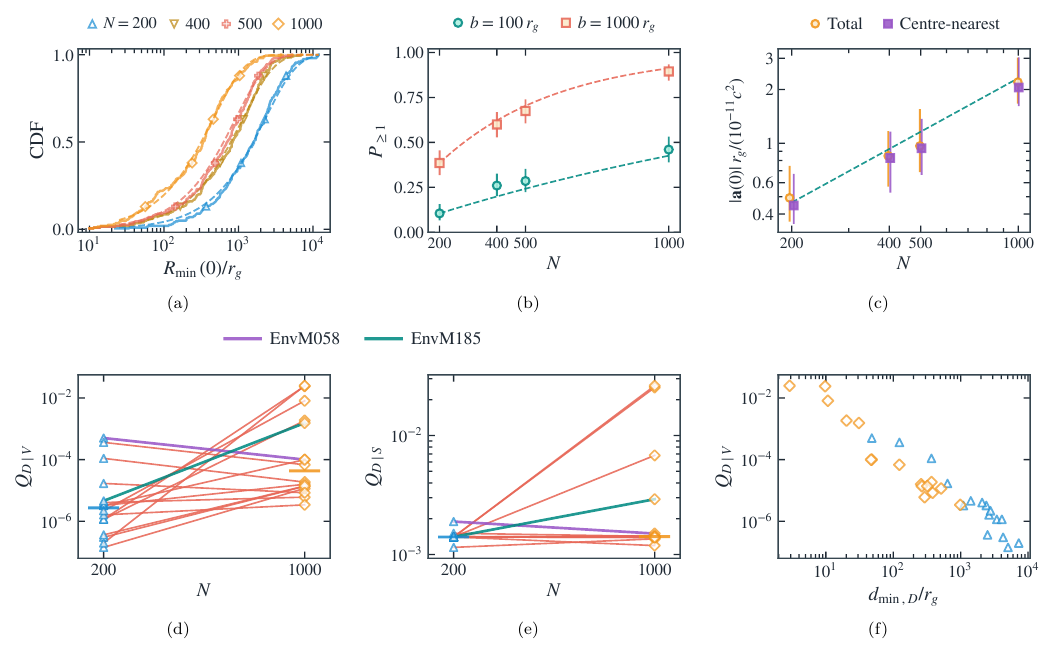}
	\caption{Member number scan under direct gravity K0 (fixed total mass $10^4M_\odot$, target orbit $p=12$, $e=0.8$). (a) Initial closest member distance to the center and its inner cumulative distribution across 200 realizations. (b) Fraction of realizations with at least one member entering within a given distance of the vacuum orbit over four days (including members already inside initially), with exact 95\% binomial error bars and dashed curves extrapolated from $N=200$ assuming independent draws. (c) Median cluster acceleration magnitude at the initial target position (without subtracting the central black hole's acceleration) with bootstrap intervals and dashed analytic estimate from the nearest member. (d,e) Paired deviations over four days relative to V and S for 16 realizations, with lines connecting each realization across $N$ and horizontal bars marking medians. (f) $Q_{D|V}$ versus minimum distance along orbit D over four days for these 32 waveforms.}
	\label{fig:number}
\end{figure}

Except where multimode results are explicitly listed, this section uses the single $(2,+2)$ mode with each reference's wave propagation settings; parameter scan plots labeled only D correspond to direct gravity K0. Dividing a fixed total mass among more members changes two things at once: existing neighbors become lighter, while newly added members can pass much closer to the secondary. Along a fixed vacuum trajectory, if a single independent member has probability $\pi_b$ of entering within distance $b$ at least once during the window, the probability of at least one hit is $1-(1-\pi_b)^N$ (requiring only independence among distinct members, not across time for the same member). Over four days with $b=100r_g$, the number of realizations with a hit rises from 21/200 at $N=200$ to 92/200 at $N=1000$ (Fig.~\ref{fig:number}); this geometric probability grows monotonically with $N$, yet does not guarantee monotonic growth of the waveform deviation.

Let $R_{\min,50}$ denote the median innermost member radius at a fixed instant, distinct from the window minimum in Eq.~\eqref{eq:radii} of the main text. In the sparse interior $r\ll R_{\min,50}$, the direct and tidal accelerations of the nearest member obey different scalings:
\begin{align}
	R_{\min,50}&=a_{\max}(1-2^{-1/N})\simeq a_{\max}\ln 2/N,\nonumber\\
	g_{\rm near,typ}&\sim \frac{G M_{\rm cl}}{N R_{\min,50}^2}\propto N ,
	\label{eq:nearest-scale}
\end{align}
whereas after subtracting the central black hole's acceleration, Eq.~\eqref{eq:tide} of the main text gives
\begin{equation}
	g_{\rm tide,typ}\sim\frac{GM_{\rm cl}r}{N R_{\min,50}^3}\propto N^2 .
	\label{eq:tidal-scale}
\end{equation}
Testing this across the 200 realizations, in units of $10^{-14}c^2/r_g$, the median initial net differential acceleration magnitude for $N=200$, 400, 500, and 1000 is 2.53, 9.03, 11.5, and 56.7, a factor of $22.4$ between the endpoints (95\% paired bootstrap interval $[11.1,46.6]$, increasing in 139 realizations), while the endpoint ratio for direct gravity is only $4.47$. These ratios are consistent with the scalings from the nearest member, but vector cancellation and contributions from other members prevent extracting a power-law index from two endpoints or inferring $Q_{D|V}\propto N^2$.

Paired results over four days by base realization are summarized in Table~\ref{tab:paired}. All three force and trajectory models produce the same 12 increases and 4 decreases and therefore do not constitute three independent tests. In TP, although the paired median ratio reaches about 66, the interval spans more than three orders of magnitude and a two-sided sign test gives $p_{\rm sign}=0.0768$; restricting to the 10 pairs staying outside the apocenter radius at both values of $N$ leaves 7 increases ($p_{\rm sign}=0.344$), and requiring initial $p_\star\ge20$ for all members at both $N$ gives 9/13 increases. Raising $N$ alters the chance of strong perturbations, but does not establish a fixed multiplicative growth for typical waveforms.

\begin{table}[!htbp]
	\centering\small
	\caption{\label{tab:paired}Paired waveform comparisons over four days on the fiducial orbit. Medians at both values of $N$ cover all 16 base realizations; the paired ratio is the median of $Q_{1000}/Q_{200}$ per base realization, with 95\% percentile intervals resampled by base realization; the last column counts occurrences among all 32 configurations, all arising at $N=1000$.}
	\begin{tabular}{lcccrcc}
		\toprule
		& \multicolumn{2}{c}{Median $Q_{D|V}$} &&&&\\
		\cmidrule(lr){2-3}
		Model & $N=200$ & $N=1000$ & Paired ratio & $95\%$ interval & Increases & $\mathcal A>1$\\
		\midrule
		K0 & $2.73\times10^{-6}$ & $4.33\times10^{-5}$ & 34.38 & $[1.49,837]$ & 12/16 & 5/32\\
		T & $5.72\times10^{-8}$ & $1.47\times10^{-5}$ & 65.85 & $[2.23,14840]$ & 12/16 & 4/32\\
		TP & $5.72\times10^{-8}$ & $1.44\times10^{-5}$ & 65.62 & $[2.21,5195]$ & 12/16 & 3/32\\
		\bottomrule
	\end{tabular}
\end{table}

Results across all 77 modes for the same base realizations appear in Table~\ref{tab:n77}. Under the older direct subtraction algorithm, 11 configurations each in T and TP differed by at least $1\%$ in strain difference between coarse and fine grids, leaving only 6 pairs meeting the $1\%$ target at both endpoints; excluding the other 10 pairs would have removed 10 pairs that increased with $N$. Recomputing all $2\times16$ configurations using the finite difference between point-particle sources brings all 16 pairs within target at both endpoints for both trajectory models, and the direction of change for every pair remains identical across all four combinations of coarse and fine propagation settings in all three models.

\begin{table}[!htbp]\centering\small
	\caption{\label{tab:n77}Waveform deviations across all 77 modes over four days for the same base realizations as Table~\ref{tab:paired}. Intervals are 95\% percentile intervals resampled by base realization; T and TP are recomputed using the finite difference between point-particle sources, while K0 retains the original calculation; the final column counts pairs whose complex strain difference changes by less than $1\%$ across settings at both values of $N$.}
	\begin{tabular}{lccrccc}
		\toprule
		Model & Median ($N=200$) & Median ($N=1000$) & Paired median ratio & Interval & Increases & Stable pairs \\
		\midrule
		K0 &$2.90\times10^{-6}$&$4.59\times10^{-5}$&33.23&$[1.50,808]$&12/16&16/16\\
		T &$5.96\times10^{-8}$&$1.55\times10^{-5}$&65.37&$[2.16,17701]$&12/16&16/16\\
		TP &$5.96\times10^{-8}$&$1.52\times10^{-5}$&65.13&$[2.15,5055]$&12/16&16/16\\
		\bottomrule
	\end{tabular}
\end{table}

Two realizations illustrate the origin of this spread. In K0, the nearest member of \texttt{EnvM058} at both values of $N$ is member 178 (minimum separation about $48r_g$ over four days, distinct from its later flyby near day 26), so cutting its mass by five reduces the waveform deviation by about five. In \texttt{EnvM185}, by contrast, newly added member 968 cuts the minimum separation from about $1413r_g$ to $31r_g$, jumping the deviation by roughly 333. Even at fixed $N$, changing member trajectories reshuffles individual responses: at $N=1000$, the median ratio of TP to T is $0.996$, yet four realizations drop by more than half.

\begin{figure}[!htbp]
	\centering
	\includegraphics[width=0.90\linewidth]{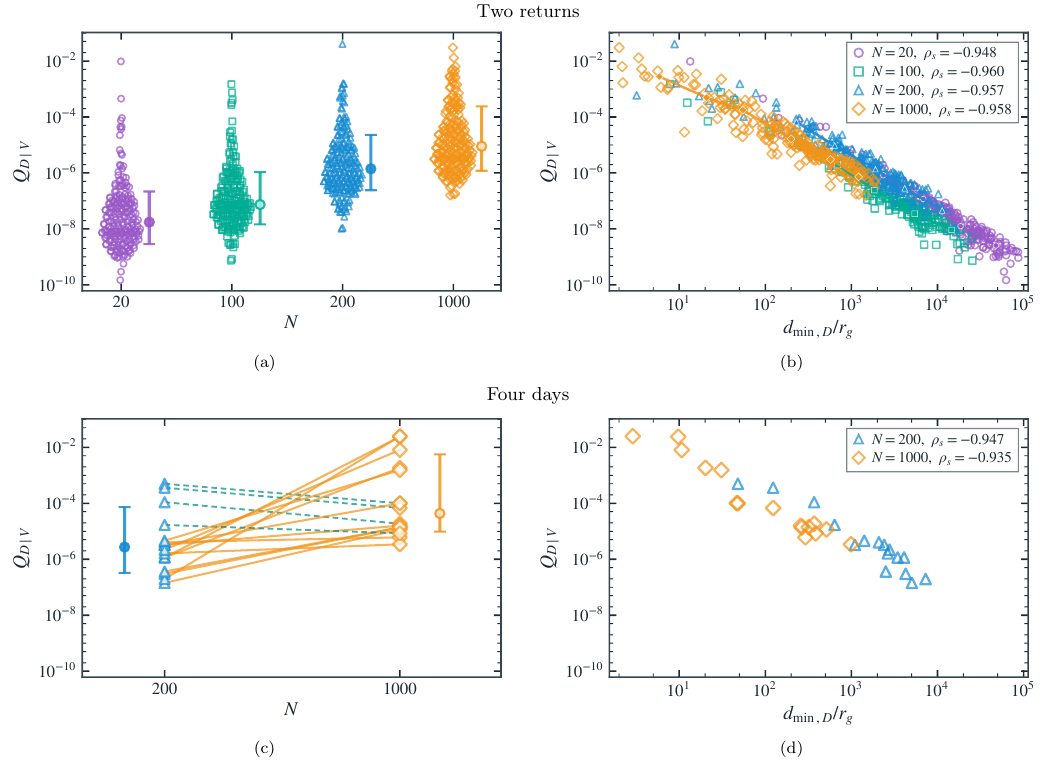}
	\caption{Waveform deviations in $(2,+2)$ under direct gravity K0 on the fiducial orbit, with each open symbol representing one realization. (a,b) First two pericenter passages, 200 independent realizations per group, with total mass $10^3M_\odot$ for $N=20,100$ and $10^4M_\odot$ for $N=200,1000$; distances span $0\le t_{\rm BL}/t_g\le2850$ and waveforms span $800\le u/t_g\le2876$. (c,d) Paired comparisons over four days for the same 16 base realizations at $N=200$ and $1000$ ($M_{\rm cl}=10^4M_\odot$), over $0\le t_{\rm BL}/t_g\le16317.58$ for distances and $800\le u/t_g\le17117.58$ for waveforms. (a) Points jittered horizontally by density; (b) lines connect medians across bins of half a decade; (c) solid and dashed lines mark the 12 increases and 4 decreases; (b,d) list Spearman correlations by $N$.}
	\label{fig:sampling-ndistance}
\end{figure}

The independent large samples spanning two pericenter passages show a similar trend (Fig.~\ref{fig:sampling-ndistance}, Table~\ref{tab:members}): at both $10^3M_\odot$ and $10^4M_\odot$, the median K0 waveform deviation rises with $N$, and closer approaches produce larger deviations within each group. Because those groups use direct gravity and independent draws per group, they cannot be pooled with T or TP in Table~\ref{tab:paired} to estimate probabilities. Under equal masses, a lower bound on member mass implies $N\le\lfloor M_{\rm cl}/m_{\star,\min}\rfloor$; our range of $10$--$50M_\odot$ is chosen by construction and neither constrains the astrophysical mass floor nor determines whether the response peaks at some $N$.

\begin{table}[!htbp]
	\small
	\caption{\label{tab:members}Waveform deviation ratios under K0 when increasing $N$ fivefold at fixed total mass. Samples spanning two passages compare independent group medians; samples spanning four days list both the median of paired ratios and the ratio of group medians. Bootstrap 95\% intervals resample independently by group for two passages and by matched pairs for four days.}
	\centering\setlength{\tabcolsep}{6pt}
	\begin{tabular}{lcccccl}
		\toprule
		Window & $M_{\rm cl}/M_\odot$ & $N$ & Metric & Ratio & $95\%$ interval & Statistic\\
		\midrule
		Two passages & $10^3$ & $20\to100$ & $Q_{D|V}$ & 4.26 & $[2.45,7.91]$ & Ratio of group medians\\
		Two passages & $10^4$ & $200\to1000$ & $Q_{D|V}$ & 6.40 & $[3.39,11.80]$ & Ratio of group medians\\
		\midrule
		4 d & $10^4$ & $200\to1000$ & $Q_{D|V}$ & $34.38$ & $[1.49,836.93]$ & Median of paired ratios\\
		4 d & $10^4$ & $200\to1000$ & $Q_{D|S}$ & $1.006$ & $[0.989,1.539]$ & Median of paired ratios\\
		4 d & $10^4$ & $200\to1000$ & $Q_{D|V}$ & 15.88 & --- & Ratio of group medians\\
		\bottomrule
	\end{tabular}
\end{table}

\subsection{Competition Between Orbital Perturbation and Waveform Amplitude}
\label{sec:p}
\label{sec:e}

\begin{figure}[!htbp]
	\centering
	\includegraphics[width=0.86\linewidth]{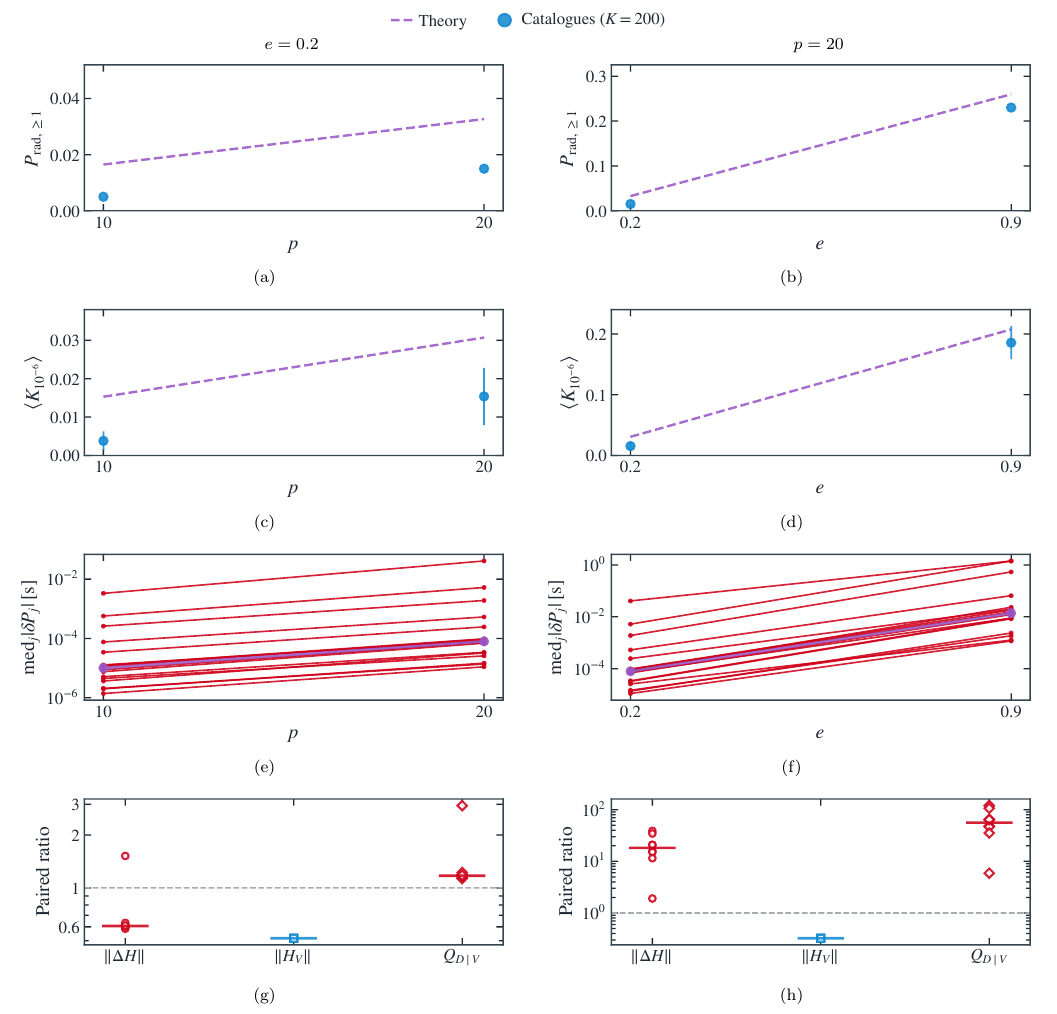}
	\caption{Geometric and dynamical responses under K0 at $N=200$ when varying $p$ (left, fixed $e=0.2$) or $e$ (right, fixed $p=20$). (a,b) Radial overlap counts across 200 realizations with dashed analytic expectations. (c,d) Time-averaged count $K_{10^{-6}}$ of members simultaneously exceeding relative force $10^{-6}$ along the vacuum orbit over four days, with standard errors across realizations and dashed theoretical expectations (note distinct vertical scales). (e,f) Median $|\delta P_j|$ per orbit for 16 paired D--V trajectories. (g,h) Ratios of waveforms over four days between larger and smaller parameters for 8 pairs, with horizontal lines marking medians.}
	\label{fig:parameters}
\end{figure}

The same cluster realization also produces widely different responses on different target orbits. The parameter scans below use direct gravity K0 to characterize orbital sensitivity to direct forces; their amplification factors do not carry over directly to differential gravity T. For a single member, the ratio of direct acceleration to the central gravitational scale is
\begin{equation}
	\epsilon_i=\frac{m_\star}{M}\left(\frac r{d_i}\right)^2 .
\end{equation}
Even at nearly fixed member distance, the relative external force grows as the secondary moves farther out. For an external force varying slowly over an orbit, multiplying the relative force scale by the dynamical time gives $|\delta P|\sim|\mathcal K_P|t_g(g_0r_g/c^2)p^{7/2}$, where $g_0$ is the force scale and $\mathcal K_P$ depends on direction and phase. Increasing $p$ raises the median $|\delta P_j|$ across all 16 pairs in both groups; at $e=0.2$, however, raising $p$ from 10 to 20 actually reduces the magnitude of the waveform difference in 7 of 8 pairs, and $Q_{D|V}$ rises in all 8 only because the vacuum waveform norm drops even faster (Fig.~\ref{fig:parameters}, Table~\ref{tab:scans}).

\begin{table}[!htbp]
	\small
	\caption{\label{tab:scans}Responses over four days to changing target orbital parameters at $N=200$. Ratios of larger to smaller parameter are formed within each realization, and columns list medians across realizations. All perturbations are relative to V; the $|\delta P|$ column uses the median $|\delta P_j|$ per realization, $|\Delta t_{\rm last}|$ compares the final pericenter passage within four days (indices may differ), and the last three columns use equal retarded time windows.}
	\centering\setlength{\tabcolsep}{6pt}
	\begin{tabular}{lccccc}
		\toprule
		Parameter change & $|\delta P|$ & $|\Delta t_{\rm last}|$ & $\|\Delta H\|$ & $\|H_V\|$ & $Q_{D|V}$ \\
		\midrule
		$p:10\to20,\ e=0.2$ & $7.62$ & $2.96$ & $0.606$ & $0.517$ & $1.173$\\
		$p:12\to20,\ e=0.8$ & $5.62$ & $2.07$ & $0.962$ & $0.596$ & $1.614$\\
		$e:0.2\to0.9,\ p=20$ & $168.50$ & $38.13$ & $18.244$ & $0.324$ & $56.236$\\
		\addlinespace[0.28em]
		Pairs & 16 & 16 & 8 & 8 & 8\\
		\bottomrule
	\end{tabular}
\end{table}

Raising the eccentricity acts quite differently. At fixed $p=20$, increasing $e$ from $0.2$ to $0.9$ moves the apocenter from $25r_g$ to $200r_g$ and enlarges $\langle r^2\rangle$ over four days by a factor of about 51. In the distant realization \texttt{EnvM106}, the median direct acceleration magnitude on both orbits is nearly identical at $2.30\times10^{-12}c^2/r_g$; the orbit at $e=0.9$ simply lingers longer where the central field is weaker. Although 15 of 16 pairs encounter no neighbor within $100r_g$ at either eccentricity, the median $|\delta P_j|$ increases in all 16 pairs, and both $\|\Delta H\|$ and $Q_{D|V}$ grow together in all 8 waveform pairs. Expanding radial coverage does not automatically raise the chance of simultaneous close approach: across 200 realizations, radial overlaps increase from 3 to 46, whereas approaches within $100r_g$ of the vacuum target over four days drop from 21 to 16.

\begin{figure}[!htbp]
	\centering
	\includegraphics[width=.84\linewidth]{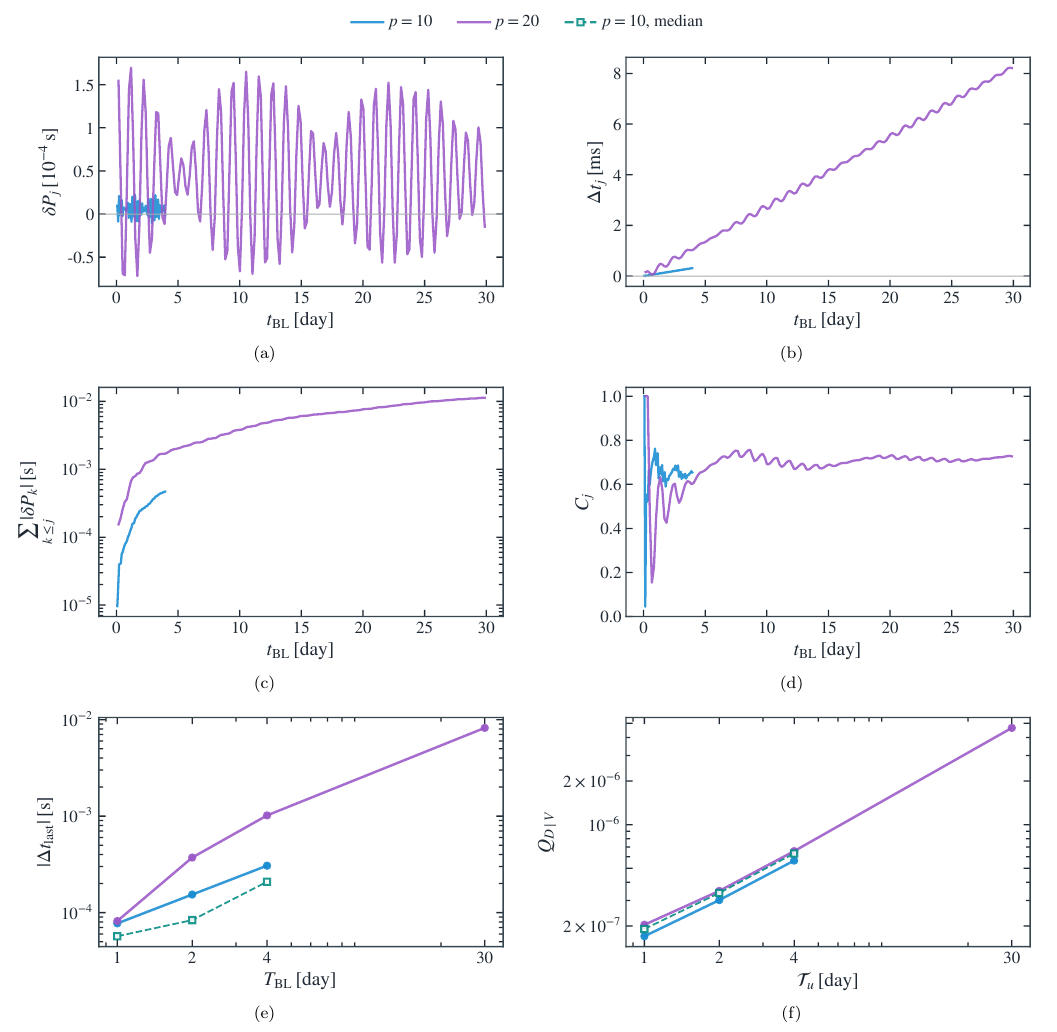}
	\caption{Orbit-by-orbit accumulation of pericenter timing shifts under K0 in \texttt{EnvM106} ($N=200$, $e=0.2$), covering 4 days for $p=10$ and 30 days for $p=20$. (a--d) Period shift per orbit, signed cumulative timing shift, sum of absolute period shifts, and coherence factor $C_j$ for D relative to V, plotted at each passage. (e) Final available matching passage before each cutoff time. (f) Complex strain comparison over matching retarded time spans, with a short dashed line marking the $p=10$ median. Timing statistics use 16 realizations and waveform statistics use 8.}
	\label{fig:count}
\end{figure}

\subsection{Passage Count and Sign Cancellation}
\label{sec:count}

Summing absolute period shifts hides cancellation between consecutive orbits. Whenever $\sum_j|\delta P_j|>0$, Eq.~\eqref{eq:timing} of the main text defines the mean perturbation per orbit and coherence factor
\begin{align}
	\overline{|\delta P|}_n&=\frac1n\sum_{j=1}^n|\delta P_j|,\qquad
	C_n=\frac{\big|\sum_{j=1}^n\delta P_j\big|}{\sum_{j=1}^n|\delta P_j|},\nonumber\\
	|\Delta t_n|&=n\,\overline{|\delta P|}_n C_n .
	\label{eq:coherence}
\end{align}
Here $C_n=1$ indicates uniform sign across orbits and $C_n=0$ indicates complete cancellation. At $e=0.2$, by passage 23 the paired median ratio of $|\Delta t|$ between $p=20$ and $p=10$ is about 7; because the $p=10$ orbit completes 55 passages in four days, comparing over equal duration reduces that factor to about 3.

On the $(p,e)=(20,0.2)$ orbit in \texttt{EnvM106}, 176 passages occur in thirty days; although the mean $|\delta P_j|$ per orbit is only $64.2\,\mu\mathrm s$, about $73\%$ of the summed absolute change survives to the final passage, accumulating an $8.21\,\mathrm{ms}$ delay (Fig.~\ref{fig:count}). This drift builds from many small shifts, whereas the close flyby in Fig.~\ref{fig:month} resets subsequent periods in a single event; both obey Eq.~\eqref{eq:coherence}, and neither guarantees monotonic waveform growth with duration.

\subsection{Long-Duration Waveforms and Geometric Statistics Under Direct Gravity}
\label{app:secondary-physics}
\label{sec:distant}

\begin{figure}[!htbp]
	\centering
	\includegraphics[width=\linewidth]{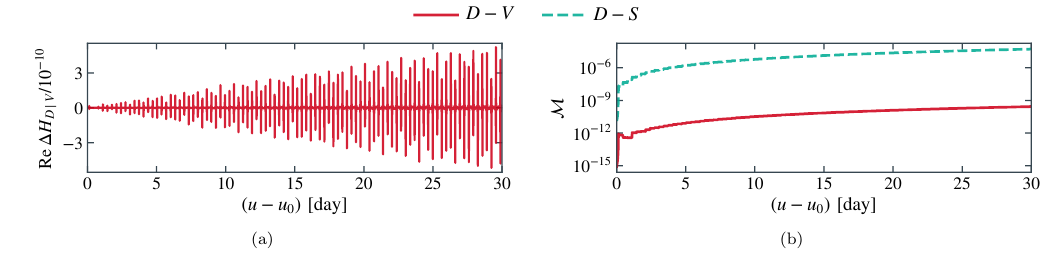}
	\caption{Gravitational radiation over 30 days for the distant realization \texttt{EnvM106}/C002 under direct gravity K0 ($p=12$, $e=0.8$, $N=200$). (a) Real part of the strain difference between D and V. (b) Cumulative mismatch on a shared time basis relative to vacuum (D--V, red) and the smooth cluster (D--S, teal), integrated from $u_0=800t_g$. The closest member distance over 30 days is $2402.85r_g$; D lies closer to V than S does, so the larger D--S mismatch reflects the deviation of S from V, while K0 retains the nearly uniform acceleration of distant members on both black holes.}
	\label{fig:distant-month}
\end{figure}

In the distant realization \texttt{EnvM106} under direct gravity K0, the mismatch of D relative to S far exceeds that relative to V (Fig.~\ref{fig:distant-month}), consistent with the triangle inequality~\eqref{eq:triangle-main}. Evaluating the instantaneous ratio
\begin{equation}
	f_{\rm rel}(t)=
	\frac{|\bm a_D(t,\bm X)-\bm a_D(t,\bm 0)|}{|\bm a_D(t,\bm X)|}
	\label{eq:force-ratio}
\end{equation}
along the same K0 orbit gives a monthly median of only $1.9\%$ and a maximum of $4.0\%$. This compares two forces along one trajectory, whereas Fig.~\ref{fig:weak} evolves both trajectories separately for direct waveform comparison.

\begin{figure}[!htbp]
	\centering
	\includegraphics[width=\linewidth]{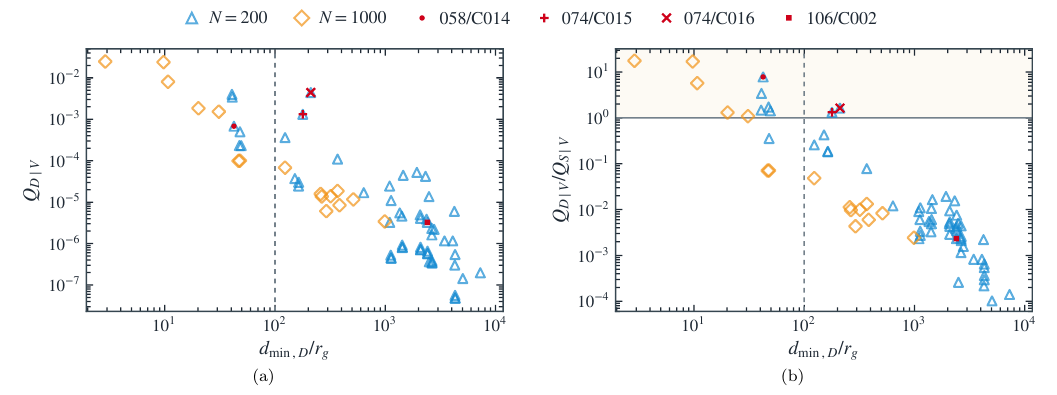}
	\caption{Waveform deviations over four days under direct gravity K0. (a) Relative deviation from vacuum $Q_{D|V}$. (b) Ratio $Q_{D|V}/Q_{S|V}$, exceeding 1 where the granular cluster perturbs the waveform more strongly than the smooth cluster of equal total mass. The horizontal axis shows the closest distance between any member and the secondary along orbit D over four days (refined near minima), with a vertical line at $100r_g$. Waveforms span $800\leq u/t_g\leq17117.58$ across 72 cases covering 7 combinations of $N$ and orbital parameters; prefixes of three digits label realizations and suffixes refer to groups in Table~\ref{tab:sample}.}
	\label{fig:distant-response}
\end{figure}

Extending K0 across all seven parameter groups with waveforms (72 cases spanning four days), 12 exceed their respective smooth references (Fig.~\ref{fig:distant-response}). Because different target orbits have different apocenter radii and values of $Q_{S|V}$, these 72 cases are not equivalent to the differential gravity population in Fig.~\ref{fig:population}.

Statistics along the fixed orbit in Fig.~\ref{fig:number} share 200 realizations across $N$ and use exact binomial confidence intervals~\cite{ClopperPearson1934}. Raising the threshold to $1000r_g$ increases the hit count from 77 to 179; the initial closest distance to the center and the closest distance to the moving secondary over the full evolution are distinct statistics.

Dynamical evolutions over four days cover 9 groups across 16 base realizations (144 granular orbits and 72 waveforms). For $N=200$, 400, 500, and 1000, the median closest distance along orbit D is $2455$, $503$, $344$, and $191\,r_g$, with 1, 4, 4, and 7 realizations entering within $100r_g$. In Fig.~\ref{fig:sampling-ndistance}, median $Q_{D|V}$ values for the large samples spanning two passages are $1.75\times10^{-8}$ and $7.45\times10^{-8}$ at $10^3M_\odot$, and $1.41\times10^{-6}$ and $9.01\times10^{-6}$ at $10^4M_\odot$; group medians over four days at $10^4M_\odot$ are $2.73\times10^{-6}$ and $4.33\times10^{-5}$, with Spearman correlations of $-0.947$ and $-0.935$.

Closest separation and radial overlap select different subsets of orbits. Among the 59 cases over four days with closest separation above $100r_g$, only 2 exceed the smooth model, both from \texttt{EnvM074}: the exterior case C015 has closest separation $178.54r_g$, where D and S advance passage 5 by $0.945\,\mathrm s$ and $0.750\,\mathrm s$, giving a deviation ratio of $1.32$ and a real normalized inner product of $+0.9992$; C016 overlaps radially yet still maintains a closest separation of $210.98r_g$. Among the 42 cases with closest separation above $1000r_g$, $Q_{D|V}$ spans $4.77\times10^{-8}$ to $5.25\times10^{-5}$.

In the eccentricity scan of Fig.~\ref{fig:parameters}, the relative force condition $\epsilon_i>\epsilon_{\rm cut}$ corresponds to a moving sphere $d_i<\kappa r$ with $\kappa=\sqrt{m_\star/(M\epsilon_{\rm cut})}$, whose expected time-averaged occupancy along orbit V is $N\mathcal F(\kappa)\langle r_V\rangle_T/a_{\max}$ (Sec.~\ref{app:geometry}). At $p=20$ and $\epsilon_{\rm cut}=10^{-6}$, raising $e$ from $0.2$ to $0.9$ increases the theoretical expectation from $0.03072$ to $0.20748$ and the sample mean across 200 realizations from $0.01539$ to $0.18559$. This metric weights approaches by residence time, whereas hit probability weights brief flybys and prolonged encounters equally.

The maximum shared passage indices across the three scans in Table~\ref{tab:scans} are 23, 5, and 2, giving paired median ratios of $|\Delta t|$ at matched indices of $7.01$, $3.99$, and $139.68$ (because each column takes the median of paired ratios, ratios across columns cannot be multiplied directly). Despite the strong overall amplification between $e=0.2$ and $0.9$, individual reversals occur over intermediate steps: raising $e$ from $0.8$ to $0.9$ increases $\|\Delta H\|$ in 7 of 8 cases, while \texttt{EnvM058} gives a ratio of $0.7155$.

On the $(10,0.2)$ orbit (Fig.~\ref{fig:count}), median $|\Delta t|$ at the final passage after 1, 2, and 4 days is $56.9$, $83.7$, and $208.9\,\mu\mathrm s$ (16 realizations), and median $Q_{D|V}$ across 8 waveforms is $1.91\times10^{-7}$, $3.38\times10^{-7}$, and $6.33\times10^{-7}$; paired median ratios of day 4 to day 1 are $3.91$ and $3.34$, while both $\overline{|\delta P|}$ and $C_n$ have paired median ratios near $0.97$. In \texttt{EnvM106}, $Q_{D|V}$ on $(20,0.2)$ grows from $6.565\times10^{-7}$ at 4 days to $4.650\times10^{-6}$ at 30 days, while on $(20,0.9)$ it is $4.21\times10^{-5}$, $2.91\times10^{-5}$, and $7.28\times10^{-5}$ at 4, 10, and 30 days.

\section{Numerical Verification of Timing Shifts and Complex Waveform Differences}
\label{sec:validation}

\subsection{Differential Gravity and Member Trajectory Controls}
\begin{figure}[!htbp]
	\centering
	\includegraphics[width=.80\linewidth]{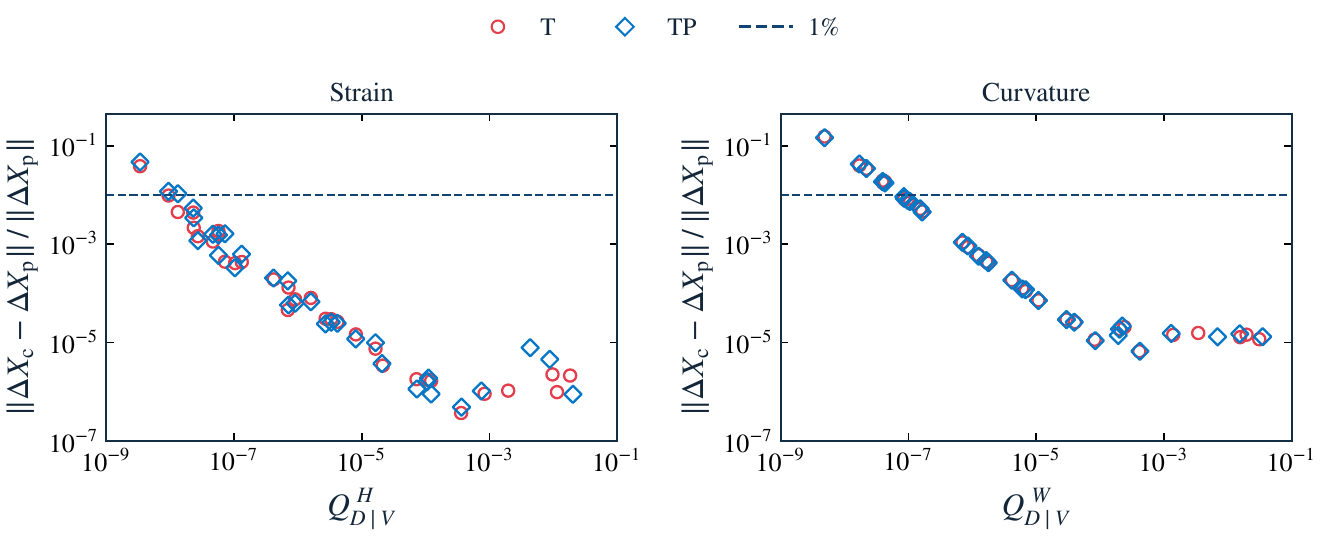}
	\caption{\label{fig:stability}Effect of coarse versus fine wave propagation settings on strain (left) and curvature (right) differences in the single mode over four days under the older direct subtraction source algorithm. Each model includes 32 configurations normalized by the complex difference norm on the fine grid; horizontal lines mark the $1\%$ stability target and do not capture systematic errors shared by both grids.}
\end{figure}

For strain or curvature $X$, define the relative deviation between two numerical settings $a$ and $b$ as
\begin{equation}
	\mathcal E_X(a,b;I)=
	\frac{\|\Delta X^{(b)}-\Delta X^{(a)}\|_I}{\|\Delta X^{(b)}\|_I}.
	\label{eq:eta}
\end{equation}
This section keeps the $(2,+2)$ verification of the older direct subtraction source algorithm; T and TP in Fig.~\ref{fig:sorting} (left) of the main text and Table~\ref{tab:n77} have already been recomputed with the finite difference between point-particle sources across all 77 modes. Figure~\ref{fig:stability} subtracts complex difference vectors between coarse and fine wave propagation grids (taking the fine grid as $b$) with a $1\%$ stability target; comparisons of the single mode over four days on the fiducial orbit are summarized in Table~\ref{tab:stable}. Across all 96 comparisons, whether $\mathcal A>1$ never changes; all cases exceeding the strain target belong to $N=200$ (\texttt{EnvM136} in T, and \texttt{EnvM016}, \texttt{EnvM069}, and \texttt{EnvM136} in TP) and are retained in the statistics. Six curvature differences each in T and TP miss the $1\%$ target, showing that strain stability does not imply equal curvature accuracy.

\begin{table}[!htbp]
	\caption{\label{tab:stable}Setting stability of waveform differences over four days. The first two columns count configurations with $\mathcal E_X<1\%$, and the last two list the maximum relative change per model.}
	\centering\small
	\begin{tabular}{lcccc}
		\toprule
		Model & Strain within target & Curvature within target & $\max\mathcal E_H$ & $\max\mathcal E_W$\\
		\midrule
		K0 & 32/32 & 32/32 & $0.0765\%$ & $0.314\%$\\
		T  & 31/32 & 26/32 & $3.84\%$ & $15.42\%$\\
		TP & 29/32 & 26/32 & $4.69\%$ & $14.61\%$\\
		\bottomrule
	\end{tabular}
\end{table}

For the exterior realization \texttt{EnvM106} under T over four days, changing propagation and orbital settings shifts the complex strain difference by $0.044\%$ and $0.063\%$, respectively, and shifts matching passage times by at most $1.93\times10^{-10}\,\mathrm s$, far below the maximum physical shift of $2.25\times10^{-5}\,\mathrm s$. Across the four TG runs in Table~\ref{tab:tail}, maximum propagation changes are $0.0154\%$ in strain and $0.00185\%$ in curvature; verifying those four member trajectories with the independent geodesic code KerrGeoPy~\cite{KerrGeoPy} gives position agreement within $3.17\times10^{-8}r_g$ at all check points.

In \texttt{EnvM058} under TG over thirty days, tightening orbital integration changes the 91 pericenter timing shifts by at most $2.16\times10^{-9}\,\mathrm s$ and yields $\mathcal E_H=6.10\times10^{-9}$; changing wave propagation settings gives $\mathcal E_H=1.88\times10^{-7}$ and $\mathcal E_W=2.96\times10^{-6}$ (as fractions). Physical differences from changing member trajectories far exceed these numerical variations. Under the propagation setup for the single mode of Table~\ref{tab:ephemerides}, apart from K0 only this monthly TG run was checked on both coarse and fine grids, with \texttt{EnvM058} under T also checked with tightened orbital integration; Sec.~\ref{app:mode-test} checks both T and TG for \texttt{EnvM058} and \texttt{k0002} on coarse and fine grids with a common smooth frequency band, while monthly T for \texttt{EnvM106} and monthly TP for the two flyby realizations were not checked on both grids.

\subsection{Independent Controls for Direct Gravity and Early Quiet Intervals}
The tests of force scaling and force switch-off below apply only to direct gravity K0 with a fixed center (\texttt{EnvM106} in Sec.~\ref{sec:attribution} of the main text uses $(p,e)=(12,0.8)$); they verify linear response under weak forces and do not replace tests switching off or halving the force for differential gravity T at $p=20$ across all 77 modes (which were not run).

\begin{figure}[!htbp]
	\centering
	\includegraphics[width=\linewidth]{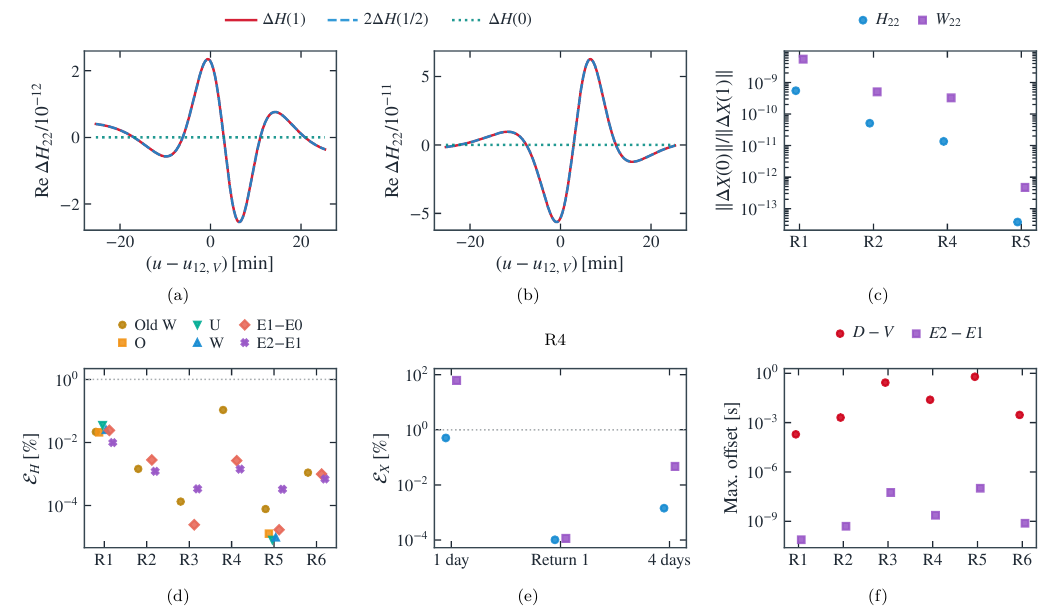}
	\caption{Physical and numerical controls for the D--V response under K0 (controls R1--R6 are identified in Table~\ref{tab:sample}). (a,b) Real strain difference near vacuum passage 12 for weak cases R1 and R2, comparing full force, half force doubled, and zero force. (c) Residual strain difference over four days with cluster gravity switched off, normalized by the full environmental difference. (d) Relative change $\mathcal E_X$ ($X=H,W$) of complex waveform differences across numerical settings for orbital integration (O), radiation reaction (U), and wave propagation (W); all 6 controls include W. (e) Relative change of R4 across time windows between the two finest combined settings (E1 and E2), where the first day of retarded time ends before the first pericenter burst; dotted lines mark 1\%. (f) Maximum D--V pericenter timing shift over four days and its maximum change between E1 and E2.}
	\label{fig:origin}
\end{figure}

In the weak regime, scaling the force by $\lambda$ obeys $\Delta H(\lambda)=\lambda H^{(1)}+O(\lambda^2)$. For the weak realizations \texttt{EnvM016} (R1) and \texttt{EnvM106} (R2) at $N=200$ over four days, halving the force yields strain difference norm ratios of $0.49999910$ and $0.49999995$, and doubling the complex difference at half force deviates from the difference at full force by only $0.02165\%$ and $0.00350\%$. Switching off the force in \texttt{EnvM185} (R5, $N=1000$) drops the residual strain and curvature differences to $3.76\times10^{-14}$ and $4.74\times10^{-13}$ of the values at full force [Fig.~\ref{fig:origin}(a--c)]. Across R1, R2, R4, and R5, the largest residuals at zero force are $5.49\times10^{-10}$ in strain and $5.48\times10^{-9}$ in curvature.

In the close flyby case \texttt{EnvM058} (R3), refining orbital integration across the flyby shifts passages 79--81 by at most $3.1\times10^{-10}\,\mathrm{s}$, negligible compared with period shifts exceeding $15\,\mathrm{s}$; changing wave propagation settings shifts the monthly complex waveform difference by only $0.00046267\%$. Over four days, the maximum D--V pericenter shifts in \texttt{EnvM058} and \texttt{EnvM185} ($N=1000$) are $0.271281\,\mathrm s$ and $0.613156\,\mathrm s$, while changing between the two finest combined settings (E1 and E2) alters them by at most $5.73\times10^{-8}\,\mathrm s$ and $1.04\times10^{-7}\,\mathrm s$.

Across all 6 control cases spanning four days, the largest relative change from any tested setting variation is $0.10742\%$ in strain and $0.14383\%$ in curvature; comparing only E1 and E2 reduces these to $0.00988\%$ and $0.09304\%$ [Fig.~\ref{fig:origin}(d) separates orbital integration, radiation reaction, and wave propagation]. Extending wave propagation checks to all 72 waveforms spanning four days (including \texttt{EnvM185} at $N=200$, R6) gives maximum relative changes of $0.4934\%$ for D--V and $0.06634\%$ for D--S (combined refinements normalized by E2, remaining propagation checks by the baseline setup).

The weakest segment occurs on the high eccentricity orbit before its first pericenter burst. In \texttt{EnvM106}/C016 during day 1, strain differences change by $27.26\%$ between two coarser propagation grids; between E1 and E2 this drops to $0.508\%$, yet curvature differences still change by $62.54\%$, leaving curvature in that quiet interval unresolved. Once the first pericenter burst arrives, both local relative changes fall to roughly one part in $10^6$ (Table~\ref{tab:early-return}). Convergence over the full window does not guarantee equal accuracy during early quiet intervals.

\begin{table}[!htbp]
	\caption{\label{tab:early-return}Numerical setting checks for \texttt{EnvM106} relative to vacuum at $p=20$, $e=0.9$. Here $A=\|\Delta X^{(b)}\|$ is the environmental difference norm and $L=\|\Delta X^{(b)}-\Delta X^{(a)}\|$ is the change between E1 and E2, with dimensionless complex norms $H$ and $W$ integrated over $\mathrm{d}(u/t_g)$. Day 1 starts at $u/t_g=800$; the first pericenter window spans $6899.40$ to $7043.40$.}
	\centering
	\begin{tabular}{lcrrc}
		\toprule
		Window & $X$ & $A$ & $L$ & $L/A$ (\%) \\
		\midrule
		Day 1 & $H$ & $2.55\times10^{-12}$ & $1.29\times10^{-14}$ & $0.508$ \\
		& $W$ & $2.24\times10^{-15}$ & $1.40\times10^{-15}$ & $62.54$ \\
		First pericenter & $H$ & $2.94\times10^{-9}$ & $2.99\times10^{-15}$ & $0.000102$ \\
		& $W$ & $7.26\times10^{-12}$ & $8.35\times10^{-18}$ & $0.000115$ \\
		\bottomrule
	\end{tabular}
\end{table}

\subsection{Orbital Errors and Residual Propagation}
\label{app:error}
\label{app:numerics}

For any model \(X\in\{{\rm D},{\rm V},{\rm S}\}\), let the exact trajectory obey \(\dot{\bm z}_X=\bm F_X(t,\bm z_X)\). For the numerical trajectory \(\widehat{\bm z}_X\), define the residual \(\bm r_X\), orbital error \(\bm\xi_X\), and averaged Jacobian \(\mathcal A_X\):
\begin{align}
	\bm r_X &=\dot{\widehat{\bm z}}_X
	-\bm F_X(t,\widehat{\bm z}_X),\nonumber\\
	\bm\xi_X&=\widehat{\bm z}_X-\bm z_X,\nonumber\\
	\mathcal A_X&=\int_0^1 D_z\bm F_X
	(t,\bm z_X+s\bm\xi_X)\,\mathrm{d}s .
\end{align}
The error difference \(\bm\varepsilon=\bm\xi_{\rm D}-\bm\xi_{\rm B}\) between two models then satisfies
\begin{align}
	\dot{\bm\varepsilon}={}&\mathcal A_{\rm D}\bm\varepsilon
	+(\mathcal A_{\rm D}-\mathcal A_{\rm B})\bm\xi_{\rm B}
	+\bm r_{\rm D}-\bm r_{\rm B} .
	\label{eq:app-error-difference}
\end{align}
Errors in the reference orbit feed into the environmental difference through the Jacobian difference, so Eq.~\eqref{eq:eta} measures only the relative deviation between two settings; systematic errors shared by both settings can cancel in subtraction, and these figures are not strict upper bounds on the continuum error.

\section{Multimode Truncation and Numerical Stability}
\label{app:mode-test}

\subsection{Paired Samples Over Four Days and Representative Realizations}
\label{sec:modes}
Across all 136 configurations spanning four days on the same grid and frequency band, expanding from $(2,+2)$ to all modes with $2\leq\ell\leq 8$ raises $Q_{D|V}$ by $1.03\%$ to $9.40\%$ (median $4.86\%$) and shifts $\mathcal A$ by $-4.49\%$ to $+3.42\%$, with no strain comparison crossing 1. Between coarse and fine wave propagation grids, $129/136$ strain differences and $108/136$ curvature differences change by less than $1\%$.

Among these, fiducial T and TP comprise 32 configurations each. Keeping the same time basis and original orbits, we recompute all 64 configurations using the finite difference between point-particle sources from Sec.~\ref{app:weak}, splitting the integration whenever the two worldlines cross spline knots on a slice while keeping the full support of basis functions at both endpoints. After recomputation, the maximum strain difference change between coarse and fine grids falls to $0.110\%$ for T and $0.159\%$ for TP. All points that missed the $1\%$ target under the older direct subtraction algorithm were exterior cases ($\mathcal A<10^{-3}$), and recomputation leaves the ordering between granular and smooth deviations unchanged everywhere. One curvature case each still exceeds $1\%$, both in \texttt{EnvM136} at $N=200$ ($2.36\%$ and $2.50\%$; tightened orbital integration for T appears in Sec.~\ref{app:limits}).

Under direct gravity K0, the curvature ratio for \texttt{EnvM185} at $N=1000$ is $0.99908$, only $0.092\%$ from 1 and smaller than the individual grid variations of the granular and smooth curvature differences, so its ordering relative to the smooth model in curvature cannot be determined.

For the 8 K0 waveform pairs, raising $p$ from 10 to 20 at $e=0.2$ gives paired median ratios across all 77 modes of $0.591$ for $\|\Delta H\|$ and $1.152$ for $Q_{D|V}$; raising $p$ from 12 to 20 at $e=0.8$ gives $0.921$ and $1.548$; raising $e$ from $0.2$ to $0.9$ at $p=20$ gives $18.39$ and $57.70$, though only two pairs meet the $1\%$ stability target at both endpoints. All of these figures apply to direct gravity K0; corresponding results for differential gravity T appear in Sec.~\ref{app:weak}.

Below, we retain the older direct subtraction source algorithm to track mode shares and cumulative deviations across nine configurations drawn from four representative realizations (including the independent flyby realization \texttt{k0002}), with independent truncations for radiation reaction, propagation kernels, and output spherical harmonics.

\subsection{Angular Mode Decomposition Along a Single Worldline}

In Eq.~\eqref{eq:mode-norm} of the main text, $L$ sets the spherical harmonic cutoff at infinity, distinct from the spheroidal harmonic cutoff $J$ in the retarded Green's function and from the modal sum in the radiation reaction of Eq.~\eqref{eq:prd-rr}. Here we hold the worldline with radiation reaction fixed: for each signed $m$, the point-particle source and propagation kernel are built directly from the particle motion and projected onto spherical harmonics by frequency (negative $m$ is not mirrored from positive $m$); time-varying $m=0$ components are retained while strictly zero frequency is dropped, and every mode is integrated from zero initial data via Eq.~\eqref{eq:method-causal}. The $(2,+2)$ column of Table~\ref{tab:multi} is extracted from the same calculation, eliminating grid or frequency band differences.

\begin{table}[!htbp]
	\caption{Multimode strain comparisons on the fiducial orbit $(p,e,x)=(12,0.8,0.85)$. Cases spanning four days retain the older direct subtraction source algorithm for mode-by-mode comparison; full fiducial T and TP recomputations appear in Table~\ref{tab:n77}. Columns $Q$ and $\mathcal A$ are given as fractions, with $Q_{S|V}^{(\ell\leq8)}=0.001486$ over four days and $0.01080$ over thirty days. The last two columns give relative changes (\%) of the complex D--V difference vector across all 77 modes between coarse and fine grids, normalized by the difference norm on the fine grid.}
	\label{tab:multi}
	\centering\small
	\setlength{\tabcolsep}{5pt}
	\renewcommand{\arraystretch}{1.10}
	\begin{tabular}{clcrrrrrr}
		\toprule
		Days & Realization & Trajectory & $Q_{D|V}^{(22)}$ & $Q_{D|V}^{(\ell\leq8)}$ & $Q_{D|S}^{(\ell\leq8)}$ & $\mathcal A^{(\ell\leq8)}$ & $\mathcal E_H$ (\%) & $\mathcal E_W$ (\%)\\
		\midrule
		4 & EnvM106 & T & $7.216\times10^{-8}$ & $7.391\times10^{-8}$ & $0.001486$ & $4.975\times10^{-5}$ & $1.66$ & $11.5$ \\
		4 & k0002 & T & $3.183\times10^{-6}$ & $3.397\times10^{-6}$ & $0.001489$ & $0.002286$ & $0.0384$ & $0.256$ \\
		4 & EnvM058 & T & $3.602\times10^{-4}$ & $3.741\times10^{-4}$ & $0.001167$ & $0.2518$ & $8.23\times10^{-4}$ & $0.0595$ \\
		4 & EnvM185 & TP & $7.472\times10^{-4}$ & $7.913\times10^{-4}$ & $0.002204$ & $0.5326$ & $0.00217$ & $0.128$ \\
		4 & EnvM185 & T & $0.001965$ & $0.00208$ & $0.00356$ & $1.4$ & $0.00227$ & $0.133$ \\
		\addlinespace[4pt]
		30 & k0002 & T & $0.08381$ & $0.08844$ & $0.09733$ & $8.189$ & $7.41\times10^{-4}$ & $0.0497$ \\
		30 & EnvM058 & TG & $0.09912$ & $0.1049$ & $0.1154$ & $9.71$ & $8.56\times10^{-4}$ & $0.0568$ \\
		30 & k0002 & TG & $0.1948$ & $0.2046$ & $0.1957$ & $18.94$ & $3.46\times10^{-4}$ & $0.0241$ \\
		30 & EnvM058 & T & $0.2147$ & $0.2215$ & $0.217$ & $20.51$ & $6.10\times10^{-4}$ & $0.0174$ \\
		\bottomrule
	\end{tabular}
\end{table}

\begin{figure}[!htbp]
	\centering
	\includegraphics[width=.57\linewidth]{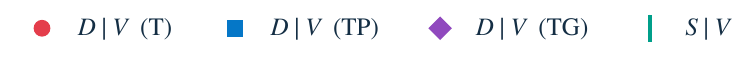}\par
	\subfloat[\label{fig:mode-level}]{\includegraphics[width=.484\linewidth]{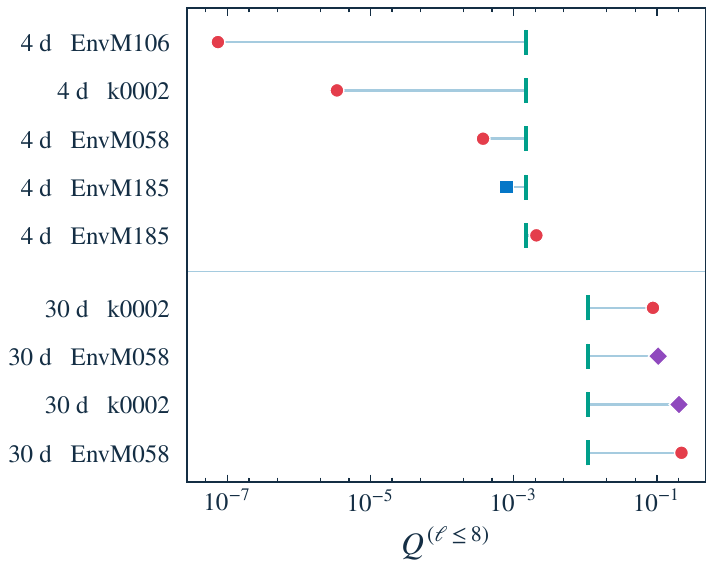}}\hspace{.016\linewidth}%
	\subfloat[\label{fig:mode-ratio}]{\includegraphics[width=.484\linewidth]{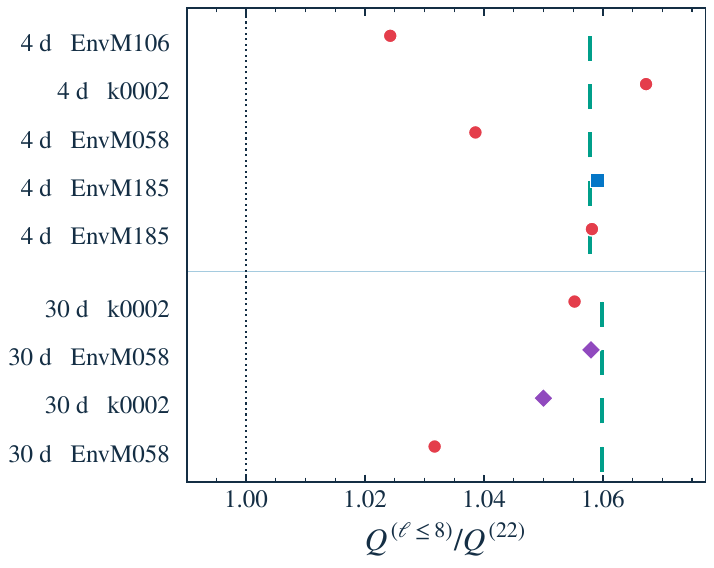}}
	\caption{Strain deviations for the same worldlines. Left: $Q_{D|V}$ and $Q_{S|V}$ across all 77 modes. Right: ratio of each to its value in the single mode. Rows above the horizontal line span four days, and rows below span thirty days. \texttt{EnvM185} uses $N=1000$, while the others use $N=200$; the nine rows represent four independent realizations across trajectory models and durations.}
	\label{fig:mode-strength}
\end{figure}

Across the nine comparisons in Table~\ref{tab:multi}, modes with $m<0$ account for $48.6\%$--$49.0\%$ of the squared D--V strain difference norm, and $m=0$ accounts for $1.67\%$--$2.13\%$. Defining the share of $(2,+2)$ in the squared norm across all 77 modes as $f_Y=\|Y_{22}\|_I^2/\sum_{\ell=2}^{8}\sum_m\|Y_{\ell m}\|_I^2$ and substituting $Y=H_V$, $\Delta H_{D|V}$, and $\Delta H_{S|V}$, Eq.~\eqref{eq:mode-norm} of the main text gives
\begin{equation}
	\frac{Q_{D|V}^{(\ell\leq8)}}{Q_{D|V}^{(22)}}=
	\sqrt{\frac{f_{H_V}}{f_{\Delta H_{D|V}}}},\qquad
	\frac{\mathcal A^{(\ell\leq8)}}{\mathcal A^{(22)}}=
	\sqrt{\frac{f_{\Delta H_{S|V}}}{f_{\Delta H_{D|V}}}}.
	\label{eq:mode-fractions}
\end{equation}
Although a single mode captures only part of the strain difference, it preserves the ordering relative to the smooth reference because both environments share similar mode fractions (Fig.~\ref{fig:mode-strength}); this behavior depends on the actual mode distribution under each perturbation and does not follow from spherical harmonic orthogonality alone.

Whether a granular realization exceeds the smooth reference is highly sensitive to member trajectories, but insensitive to mode truncation (Fig.~\ref{fig:mode-level}). In the distant case \texttt{EnvM106} over four days, the granular deviation is only $5.0\times10^{-5}$ of the smooth deviation. In \texttt{EnvM185}, Keplerian member orbits give $1.40$ times the smooth deviation, while adding member pericenter precession lowers this to $0.53$, crossing $\mathcal A=1$. Conversely, holding member trajectories fixed and summing all 77 modes leaves all nine comparisons over the full window on the same side of $\mathcal A=1$.

Specifically, $(2,+2)$ carries $30.5\%$--$33.1\%$ of the squared granular strain difference norm across all 77 modes, closely matching its roughly $31\%$ share in the smooth strain difference. Summing the remaining modes increases the numerator and denominator of Eq.~\eqref{eq:amplification} by nearly equal factors, keeping all nine shifts in $\mathcal A$ below $3.2\%$. Because $(2,+2)$ has a slightly larger share in the vacuum strain ($34.5\%$--$34.7\%$), $Q_{D|V}$ increases by $2.4\%$--$6.7\%$ over four days and $3.2\%$--$5.8\%$ over thirty days (Fig.~\ref{fig:mode-ratio}). All shares are defined in squared strain norm and differ from radiated energy fractions.

\begin{figure}[!htbp]
	\centering
	\includegraphics[width=.49\linewidth]{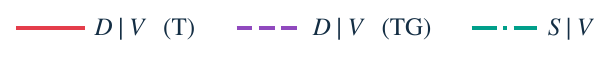}\par
	\subfloat[\texttt{EnvM058}\label{fig:mh-058}]{\includegraphics[width=.46\linewidth]{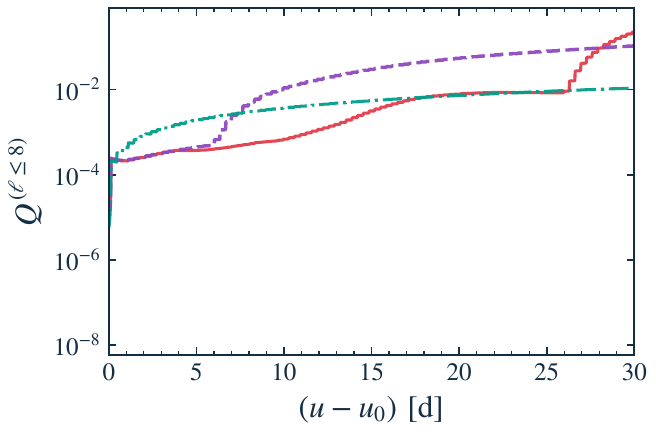}}\hspace{.025\linewidth}%
	\subfloat[\texttt{k0002}\label{fig:mh-k}]{\includegraphics[width=.46\linewidth]{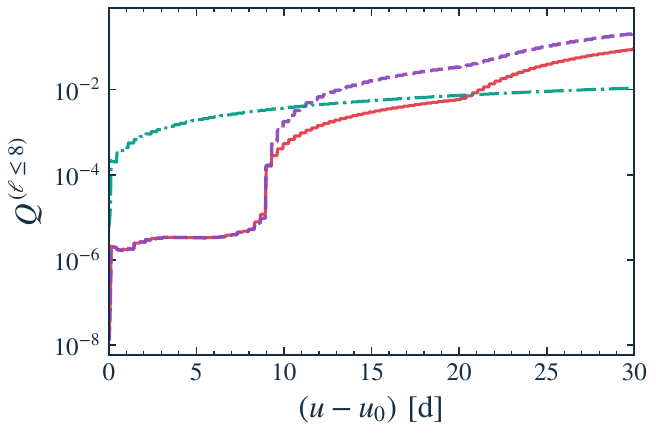}}\par
	\subfloat[\label{fig:mr-058}]{\includegraphics[width=.46\linewidth,trim=-13.5bp 0 0 0,clip]{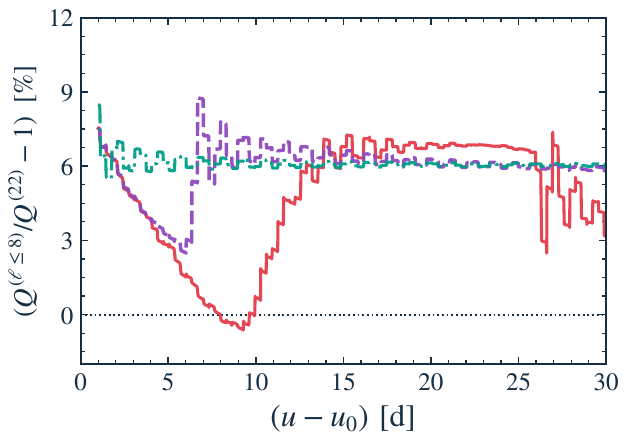}}\hspace{.025\linewidth}%
	\subfloat[\label{fig:mr-k}]{\includegraphics[width=.46\linewidth,trim=-13.5bp 0 0 0,clip]{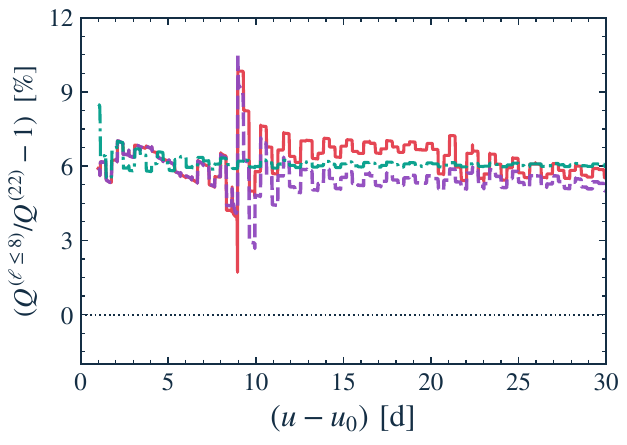}}
	\caption{Evolution over thirty days of two realizations with close flybys. Top: cumulative strain deviations across all 77 modes. Bottom: percentage change of each curve relative to the $(2,+2)$ mode alone. Integrals start at $u_0=800t_g$, plotted against elapsed retarded time; bottom panels begin after one day. Moving from T to TG places only member 178 (left) or member 32 (right) on a Kerr geodesic.}
	\label{fig:mode-history}
\end{figure}

Extending the window also flips the ordering between granular and smooth deviations (Fig.~\ref{fig:mode-history}). Under T, both \texttt{EnvM058} and \texttt{k0002} remain below the smooth reference during the first four days; as later bursts drift apart, their deviations across all 77 modes reach $22.2\%$ and $8.84\%$ by day thirty versus $1.08\%$ for S. Moving each passing member to a Kerr geodesic changes the two deviations to $10.5\%$ and $20.5\%$, reversing their ordering. Corrections from summing modes also fluctuate in time: around day 9 in \texttt{EnvM058}, adding the other modes slightly reduces the cumulative deviation (Fig.~\ref{fig:mr-058}). Quantitative reading of these cumulative curves must be paired with the truncation and frequency band tests below.

\subsection{Effect of Angular Truncation on Strain and Curvature Differences}

\begin{figure}[!htbp]
	\centering
	\includegraphics[width=.38\linewidth]{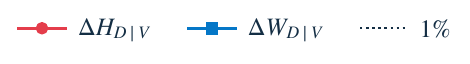}\par
	\subfloat[Four days, $L_*=10$\label{fig:mt-short}]{\includegraphics[width=.45\linewidth]{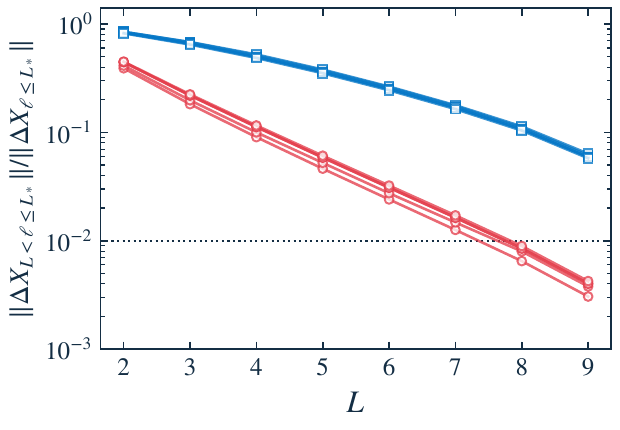}}\hspace{.025\linewidth}%
	\subfloat[Thirty days, $L_*=8$\label{fig:mt-long}]{\includegraphics[width=.45\linewidth]{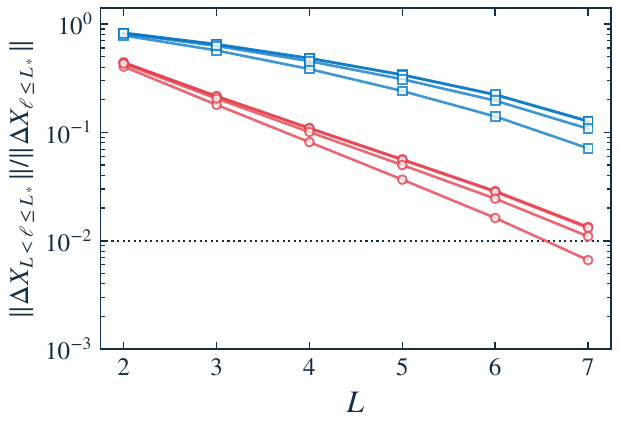}}
	\caption{Norm ratio of computed multipoles omitted above $L$ relative to the finite reference $L_*$. Each curve corresponds to a configuration in Table~\ref{tab:multi}, including all $m$ for $2\leq\ell\leq L$ (so $L=2$ includes five modes); dashed lines mark $1\%$.}
	\label{fig:mode-tail}
\end{figure}

For $X=H,W$, taking the highest computed multipole $L_*$ from the same propagation run as a finite reference, we measure the omitted tail above $L$ by (Fig.~\ref{fig:mode-tail})
\begin{equation}
	\left[\frac{\displaystyle\sum_{\ell=L+1}^{L_*}\sum_m
		\|\Delta X_{D|V,\ell m}\|_I^2}
	{\displaystyle\sum_{\ell=2}^{L_*}\sum_m
		\|\Delta X_{D|V,\ell m}\|_I^2}\right]^{1/2}.
	\label{eq:mode-tail}
\end{equation}
Angular tests over four days extend output to $L_*=10$ (117 modes). Raising the spheroidal cutoff $J$ from 10 to 12 on the same spatial grid shifts the existing strain difference vector across all 77 modes by at most $7.41\times10^{-6}\%$. At $J=12$, adding $\ell=9,10$ contributes $0.648\%$--$0.892\%$ of the strain difference norm, yet shifts $Q_{D|V}$ by only $0.00200\%$--$0.00389\%$ because orthogonal components enter the numerator of Eq.~\eqref{eq:mode-norm} in quadrature while the vacuum denominator also grows slightly. All five configurations spanning four days agree on whether $\mathcal A>1$ for $L=8$, 9, and 10.

For curvature differences, $\ell=9,10$ contribute $10.4\%$--$11.4\%$ of the norm over four days because $\partial_{\bar u}^2 H=-2W$ weights higher frequencies more strongly. Runs spanning thirty days extend only to $L_*=8$, where $\ell=7,8$ contribute $1.62\%$--$2.87\%$ of the strain difference norm. These figures characterize only the computed multipoles and do not bound contributions beyond $L_*$.

\newpage
\subsection{Grids, Frequency Bands, and Double Time Integration}

When comparing two settings via Eq.~\eqref{eq:eta}, numerator and denominator sum squared norms across modes before taking square roots. Coarse and fine settings $(\Delta\tau/t_g,P_{\rm FFT}/t_g,n_R\times n_y,J)$ are $(1,32768,385\times81,10)$ and $(0.5,65536,641\times109,11)$ over four days, and $(1,196608,385\times81,10)$ and $(0.75,221184,641\times109,11)$ over thirty days, all with output spacing $0.5t_g$. Because multiple parameters refine together, convergence order in any single parameter cannot be inferred.

\begin{figure}[!htbp]
	\centering
	\includegraphics[width=.42\linewidth]{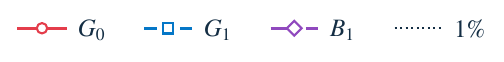}\par
	\subfloat[Strain difference $\Delta H_{D|V}$\label{fig:mw-h}]{\includegraphics[width=.45\linewidth]{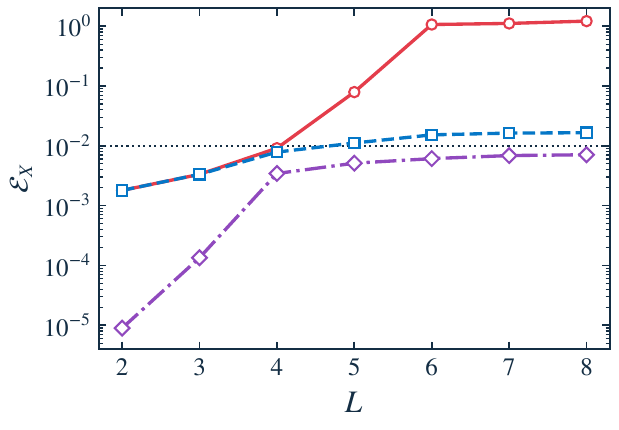}}\hspace{.025\linewidth}%
	\subfloat[Curvature difference $\Delta W_{D|V}$\label{fig:mw-w}]{\includegraphics[width=.45\linewidth]{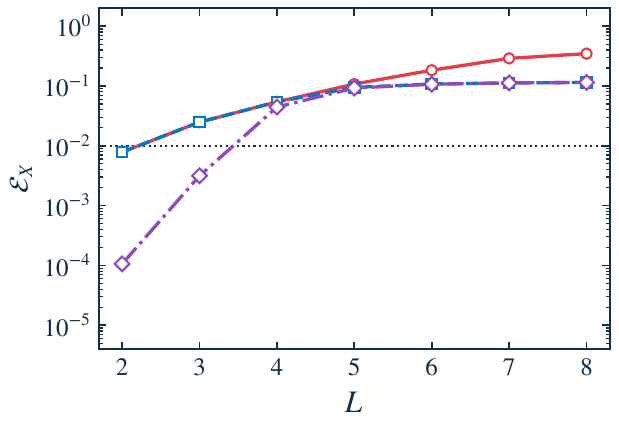}}
	\caption{Setting deviations versus spherical harmonic cutoff for the weak case \texttt{EnvM106} (T) over four days. Here $G_0$ compares two propagation grids with hard cutoffs (cutoffs $1.5$ and $1.9$), $G_1$ compares the same two grids with a shared smooth taper, and $B_1$ varies the smooth band on the fine grid; $G_0$ and $G_1$ normalize by their finer grids and $B_1$ by the wider band.}
	\label{fig:mode-weak}
\end{figure}

When the first round of calculations applied a hard frequency cutoff, the weak case \texttt{EnvM106} over four days developed high-order drift in the strain difference (Fig.~\ref{fig:mode-weak}), as small early curvature errors grow linearly under the double integration of Eq.~\eqref{eq:method-causal}. We therefore apply a shared smooth taper at the band edge for all models while keeping the same integration constants: with $s=|\omega|t_g$, the spectrum is unchanged for $s\leq 1.1$, multiplied by the regularized incomplete beta function $I_{(1.6-s)/0.5}(6,6)$ for $1.1<s<1.6$, and zeroed for $s\geq1.6$; a second band shifts the taper to $0.75<s<1.15$ to test sensitivity to high frequencies.

With the shared smooth frequency band, stepping $L=2,\ldots,8$ on both grids preserves the ordering of all nine strains over the full window relative to the smooth model seen in the single mode.

Under the older direct subtraction source algorithm, hard cutoffs gave a $122\%$ grid change in the strain difference across all 77 modes of \texttt{EnvM106}; smoothing the band reduced the strain and curvature changes to $1.66\%$ and $11.5\%$, still above $1\%$. Switching that realization to the finite difference between point-particle sources in Fig.~\ref{fig:sorting} (left) of the main text lowers the strain and curvature changes under the same two smooth grids to $4.79\times10^{-3}\%$ and $1.43\times10^{-1}\%$.

Although the two grids under the older algorithm in Table~\ref{tab:multi} already establish that weak granular deviations lie far below the smooth reference, they do not pin down the accuracy of high multipoles in the weakest case. Across all other cases spanning four days, maximum grid changes are $0.0385\%$ in strain and $0.257\%$ in curvature; across all runs spanning thirty days, the maxima are only $0.000856\%$ and $0.0568\%$. Lowering the smooth cutoff on the fine grid across all 77 modes shifts strain and curvature differences by at most $0.709\%$ and $11.5\%$; for the same sampled spectrum and integration constants, analytic and spline double integration agree in strain difference to at most $0.000720\%$.

Comparing the first four days of propagations spanning thirty days against standalone runs spanning four days also shows the effect of band smoothing: with hard cutoffs, \texttt{k0002} under T differed by $40.6$ times the environmental strain difference over four days between the two records; with refined settings and the shared smooth band, the differences for \texttt{EnvM058} and \texttt{k0002} under T fall to $0.0116\%$ and $0.0323\%$ (normalized by the strain difference over four days, including trajectory file and Fourier period changes). Table~\ref{tab:multi} and Figs.~\ref{fig:mode-strength} and~\ref{fig:mode-history} all use the shared smooth band; individual setting checks test only the varied parameters and cannot be summed into a strict total error bound.

\section{Paired Evidence and Numerical Resolution of Distant Weak Responses}
\label{app:weak}

\subsection{Two Eccentricities for the Same Cluster Realization Over Four Days}

All 16 base realizations from Fig.~\ref{fig:pair} of the main text are listed in Table~\ref{tab:weak}. Comparing the minimum distance to the center $R_{\min}$ over four days against the larger apocenter radius $200r_g$, 14 realizations remain exterior and only \texttt{EnvM058} and \texttt{EnvM074} have a member enter within $200r_g$; the threshold of ten apocenter radii ($R_{\min}>2000r_g$) used in the main text is a purely geometric split rather than a selection on waveform size. Across the 10 most distant realizations, $Q_{D|V}$ spans $1.88\times10^{-10}$ to $4.60\times10^{-9}$ at $e=0.2$ and $8.41\times10^{-8}$ to $2.63\times10^{-6}$ at $e=0.9$, with a paired median ratio of $668.50$.

\begin{table}[!htbp]\centering\small
	\caption{\label{tab:weak}Results across all 77 modes over four days for differential gravity T relative to vacuum V from the same initial state. Here $R_{\min}$ is the minimum member distance to the center over four BL days; $B_H$ and $B_Q$ are the ratios between $e=0.9$ and $e=0.2$ of waveform difference magnitude and relative waveform deviation; the last two columns give the largest relative change of the complex difference vector across numerical checks at both eccentricities (in units of $10^{-6}$, not percent).}
	\begin{tabular}{lrrrrrrr}
		\toprule
		Base realization & $R_{\min}/r_g$ & $Q(0.2)$ & $Q(0.9)$ & $B_H$ & $B_Q$ & $10^6\mathcal E_H^{\max}$ & $10^6\mathcal E_W^{\max}$ \\
		\midrule
		EnvM000 & 2095 & $2.92\times10^{-9}$ & $1.96\times10^{-6}$ & 213.52 & 669.93 & 11.8 & 9.46 \\
		EnvM016 & 4310 & $2.87\times10^{-10}$ & $5.65\times10^{-7}$ & 628.49 & 1971.90 & 3.37 & 4.55 \\
		EnvM047 & 417 & $3.54\times10^{-7}$ & $3.88\times10^{-4}$ & 349.77 & 1097.42 & 4.32 & 5.01 \\
		EnvM058 & 57 & $1.92\times10^{-4}$ & $5.08\times10^{-3}$ & 8.44 & 26.49 & 3.85 & 4.35 \\
		EnvM059 & 3471 & $6.10\times10^{-10}$ & $2.36\times10^{-7}$ & 123.20 & 386.54 & 11.7 & 9.56 \\
		EnvM069 & 5076 & $3.31\times10^{-10}$ & $7.16\times10^{-7}$ & 689.32 & 2162.74 & 2.77 & 4.92 \\
		EnvM074 & 175 & $1.22\times10^{-6}$ & $2.24\times10^{-3}$ & 585.06 & 1835.62 & 1.85 & 4.02 \\
		EnvM106 & 2431 & $4.60\times10^{-9}$ & $8.75\times10^{-7}$ & 60.59 & 190.11 & 12.5 & 13.5 \\
		EnvM121 & 4142 & $9.14\times10^{-10}$ & $8.89\times10^{-7}$ & 310.05 & 972.80 & 2.85 & 4.72 \\
		EnvM136 & 7324 & $1.88\times10^{-10}$ & $8.41\times10^{-8}$ & 142.73 & 447.81 & 3.76 & 6.87 \\
		EnvM137 & 1139 & $1.97\times10^{-8}$ & $2.89\times10^{-5}$ & 466.59 & 1463.93 & 3.8 & 4.52 \\
		EnvM140 & 2665 & $1.82\times10^{-9}$ & $4.47\times10^{-7}$ & 78.08 & 244.98 & 4.51 & 11.9 \\
		EnvM143 & 2822 & $2.65\times10^{-9}$ & $2.63\times10^{-6}$ & 316.37 & 992.62 & 2.03 & 4.97 \\
		EnvM169 & 2544 & $2.67\times10^{-9}$ & $1.78\times10^{-6}$ & 212.61 & 667.06 & 5.83 & 5.26 \\
		EnvM181 & 672 & $4.52\times10^{-8}$ & $4.52\times10^{-5}$ & 319.19 & 1001.46 & 2.35 & 4.94 \\
		EnvM185 & 1434 & $7.23\times10^{-9}$ & $5.24\times10^{-6}$ & 231.06 & 724.94 & 5.45 & 9.57 \\
		\bottomrule
	\end{tabular}
\end{table}

The largest absolute signal and the largest amplification factor do not occur in the same realization: \texttt{EnvM058} has the largest $Q$ at $e=0.9$, yet its large deviation at $e=0.2$ gives the smallest ratio; \texttt{EnvM069} amplifies by more than $2000$ while staying below $10^{-6}$ at $e=0.9$. Across all 16 pairs, the 16th to 84th percentiles of $B_Q$ span $302$ to $1687$. Restricting to the 8 base realizations also computed under K0, the paired median ratio is $697.44$ for T versus $57.70$ for K0; subtracting the central black hole's acceleration suppresses both numerators, so a higher ratio does not mean a stronger absolute signal at $e=0.9$. Removing \texttt{EnvM016} (used first as a control) still leaves all 15 remaining pairs increasing, with a paired median ratio of $725$.

Orbital diagnostics amplify in the same direction. Taking the time median of the relative force scale $|\bm a_{\rm T}|r^2/(GM)$ along each actual orbit over four days gives a paired median amplification of $397$; the median $|\delta P_j|$ per orbit amplifies by $3832$; $|\Delta t_2|$ at the matched second passage amplifies by $2366$, dropping to $366$ when comparing each orbit's final passage within four days. In Fig.~\ref{fig:pair} (right) of the main text, the Spearman correlation between period amplification and waveform amplification is $0.841$. Because the orbit at $e=0.9$ passes pericenter only twice in four days, its median $|\delta P_j|$ should not be read as a long-term average: in \texttt{EnvM059} at $e=0.9$, passage 1 is delayed by $174\,\mu\mathrm s$ while passage 2 is advanced by $15.9\,\mu\mathrm s$, so examining only the final passage misses the sign cancellation.

Assuming independent realizations with equal odds of increase or decrease, a two-sided exact sign test for 16/16 increases yields $2^{-15}=3.05\times10^{-5}$. This applies only to these two endpoints across base realizations reused in other scans and does not establish a continuous monotonic law. Because the median $|\delta P_j|$ of \texttt{EnvM136} at $e=0.2$ is only $14.6\,\mathrm{ns}$, numerical verification must compare full complex difference vectors across settings.

\subsection{Avoiding Cancellation When Forming Source Differences}

When perturbed and vacuum worldlines nearly coincide, subtracting two large computed waveforms loses significant digits. For smooth functions $f$ entering geodesic frequencies and slice interpolation, we evaluate finite differences directly via the integral identity
\begin{equation}
	f(\bm z+\delta\bm z)-f(\bm z)
	=\int_0^1 Df(\bm z+s\delta\bm z)\,\delta\bm z\,\mathrm ds .
\end{equation}
Angular velocity differences use two-point Gauss quadrature, agreeing with three-point quadrature across 1801 points per orbit to a maximum relative two-norm change of $7.67\times10^{-14}$; whenever a spline spans knots, integration is split piecewise while retaining all nonzero basis functions at both endpoints. The product difference of source coefficient $c$ and spatial factors $A,B$ is evaluated as
\begin{equation}
	\Delta(cAB)=\Delta c\,A_{\rm T}B_{\rm T}
	+ c_{\rm V}(\Delta A\,B_{\rm T}+A_{\rm V}\Delta B),
\end{equation}
retaining the full finite displacement without linear truncation (the vacuum first-order estimate in Eq.~\eqref{eq:app-variation} is used only to interpret timing shifts, never to compute waveform differences).

Relative to the fine reference orbits (maximum step $0.75t_g$, relative tolerance $3\times10^{-14}$), orbital controls use $1.5t_g$ and $10^{-13}$, source quadrature refines from $0.25t_g$ to $0.125t_g$, and wave propagation controls raise radial points from 961 and 3640 to 1281 and 4853 at the two eccentricities, raise polar points from 163 to 217, raise kernel frequency interpolation order from 24 to 26, and tighten frequency segment width from 0.05 to 0.035. All settings share $J=11$, Fourier period $65536t_g$, cutoff parameter $1.9$, and output step $0.5t_g$, interpolated to exactly four days; strains are also checked against frequency-by-frequency analytic double integration with the same integration constants.

\begin{table}[!htbp]\centering\small
	\caption{\label{tab:isolated}Maximum relative change (\%) in Eq.~\eqref{eq:eta} across all 77 modes over the 32 eccentricity endpoints spanning four days when varying one numerical stage at a time. Denominators use the reference difference vector norm at each endpoint; propagation varies both the spatial grid and kernel frequency discretization.}
	\begin{tabular}{lrrrr}
		\toprule
		Difference & Orbit & Source quadrature & Propagation & Double integration\\
		\midrule
		$\Delta H$ & $2.26\times10^{-6}$ & $2.09\times10^{-6}$ & $1.25\times10^{-3}$ & $1.35\times10^{-6}$\\
		$\Delta W$ & $8.73\times10^{-5}$ & $1.16\times10^{-5}$ & $1.35\times10^{-3}$ & ---\\
		\bottomrule
	\end{tabular}
\end{table}

In the weakest case \texttt{EnvM136}, the maximum $\mathcal E_H$ is $4.03\times10^{-8}$ at $e=0.2$ and $3.76\times10^{-6}$ at $e=0.9$ (as fractions), both from wave propagation changes. Normalized by the reference vacuum norm as in Table~\ref{tab:modeimpact} of the main text, the absolute changes $\mathcal E_H Q_{D|V}$ are only $7.58\times10^{-18}$ and $3.16\times10^{-13}$. These four checks hold the radiation reaction fixed; expanded harmonic sums for the same orbit pair appear in Table~\ref{tab:rr-recheck}.

Under the older direct subtraction source algorithm, only 3 of 16 pairs met the $1\%$ strain stability target at both eccentricities, and none met it in curvature. Switching to the finite difference between point-particle sources brings all 16 pairs well below $1\%$ in both strain and curvature across all 77 modes (Table~\ref{tab:isolated}). The paired median amplification changes from $821$ to $849$ in strain, whereas in curvature it jumps from $99.5$ to $1443$, showing that subtraction error had swamped the curvature at the weak end in the older algorithm. Even forming the most conservative ratios across tested numerical settings for each realization keeps the minimum strain amplification at $26.49$.

The paired median ratio in Eq.~\eqref{eq:e-ratio} of the main text is $816.16$ for $(2,+2)$ alone, $848.80$ for $\ell\le6$, and $848.87$ for $\ell\le8$. Checking all 1056 mode combinations in $\ell=4,5,6$ gives maximum setting changes of $0.414\%$ in strain and $0.0383\%$ in curvature. Across all 2464 individual mode combinations, only 12 strain differences exceed $1\%$, all in extremely weak $\ell=7,8$ modes at $e=0.9$ (peaking at $1.93\%$ for $(8,+1)$ in \texttt{EnvM059}), which together contribute at most $5.08\times10^{-9}$ of the squared strain difference norm over four days.

Partitioning into windows of one hour, all 3072 strain difference windows change by at most $0.368\%$. Among the 1536 curvature difference windows at $e=0.9$, 581 fall in quiet intervals far from pericenter where setting changes reach or exceed the local environmental curvature difference, leaving local curvature unresolved; summed by realization without excluding them, those quiet intervals contribute less than $8.86\times10^{-11}$ of the total squared curvature difference norm over four days. Because checks share parts of the pipeline, shared systematic errors can cancel, so these percentages cannot be added as a strict bound on total error.

\section{Limits of Radiation-Reaction Truncation and Long-Duration Weak Evolutions}
\label{app:limits}

\subsection{Effect of Radiation-Reaction Truncation on Environmental Differences}

In Eq.~\eqref{eq:prd-rr}, $(\ell_{\max},|k|_{\max},|n|_{\max})$ bound multipole, polar, and radial harmonics, with each $\ell$ including all allowed $m$. Tables for the fiducial orbit and $(20,0.2)$ are built at $(7,8,110)$ and calibrated at the center with $(9,12,170)$; expanding raises all nodes to $(10,14,200)$. For $(20,0.9)$, interpolation and center settings are originally $(8,8,320)$ and $(10,14,400)$; expanding raises all nodes to $(10,14,400)$ and then raises the radial cutoff to 500, where harmonics $401$--$500$ at the center contribute only $9.50\times10^{-7}$, $4.77\times10^{-7}$, and $4.58\times10^{-7}$ of the finite sums for the three orbital constant rates (including horizon fluxes). Expanding the 10 table nodes and 2 independent check points simultaneously for $(20,0.2)$ yields a maximum relative interpolation error of $1.33\times10^{-6}$ across the three rates, versus $1.40\times10^{-5}$ across the other three expanded tables.

\begin{table}[!htbp]\centering\small
	\caption{\label{tab:rr}Six radiation-reaction controls over four days under the older direct subtraction source algorithm, retained for methodological comparison (recomputation of row 1 on the same orbits with finite differences appears in Table~\ref{tab:rr-recheck}). First four rows use $(12,0.8)$ and last two use $(20,0.9)$; $\mathcal A$ is the expanded strain ratio across all 77 modes, and remaining columns are relative changes in percent. Columns labeled RR normalize by the baseline table's complex difference on the fine grid; columns labeled Grid take the larger grid change across both tables.}
	\begin{tabular}{lcrrrrrr}
		\toprule
		Realization & Model & $N$ & $\mathcal A$ & RR $H$ & Grid $H$ & RR $W$ & Grid $W$\\
		\midrule
		EnvM136 & T & 200 & $2.39\times10^{-6}$ & 31.54 & 34.19 & 136.23 & 96.04\\
		EnvM185 & K0 & 1000 & 1.079 & 0.000443 & 0.00176 & 0.00105 & 0.112\\
		EnvM185 & T & 1000 & 1.400 & 0.000375 & 0.00227 & 0.000874 & 0.133\\
		EnvM185 & TP & 1000 & 0.533 & 0.000301 & 0.00217 & 0.00130 & 0.128\\
		EnvM016 & K0 & 200 & 0.00220 & 0.979 & 22.01 & 12.25 & 18.86\\
		EnvM058 & K0 & 200 & 1.479 & 0.00162 & 0.0698 & 0.0205 & 1.84\\
		\bottomrule
	\end{tabular}
\end{table}

At each expansion, vacuum and perturbed orbits restart from the same physical initial state and query the radiation reaction along their own osculating geodesics. Across the six configurations in Table~\ref{tab:rr}, granular versus vacuum comprises 52 paired pericenter passages; including S--V, D--S, and truncation comparisons gives 138 records across 24 comparisons (with passages counted in multiple pairs). No timing or period shift changes sign, with maximum shifts of $1.65\,\mu\mathrm s$ and $0.227\,\mu\mathrm s$, and none of the six values of $\mathcal A$ crosses 1. For \texttt{EnvM016} under K0, raising $|n|_{\max}$ alone from 400 to 500 shifts the complex strain difference by $1.48\%$ on the fine grid and $18.97\%$ on the coarse grid, so that K0 test under the older algorithm alone cannot isolate the true tail at high harmonics.

\subsection{Separating Radiation Reaction and Propagation on the Same Realization}
\label{app:rr-recheck}

The two large percentages in row 1 of Table~\ref{tab:rr} stem from mixed numerical errors. Let $Y_{ig}$ be the strain difference $\Delta H_{D|V}$ over four days for \texttt{EnvM136} at $(12,0.8)$, where $i=0,1$ denotes the original and expanded radiation-reaction tables and $g=f,c$ denotes fine and coarse propagation grids, and define
\begin{equation}
	R_g=Y_{1g}-Y_{0g},\qquad G_i=Y_{if}-Y_{ic},\qquad
	R_f-R_c=G_1-G_0 .
	\label{eq:rr-cross}
\end{equation}
Normalized by $\|Y_{0f}\|$, the older algorithm yields $\|R_f\|/\|Y_{0f}\|=31.54\%$ on the fine grid and $\|G_0\|/\|Y_{0f}\|=34.19\%$ under the baseline table ($34.10\%$ in the initial sample). If $R_f$ reflected omitted radiative harmonics, changing grids would yield a similar shift; instead, the normalized real inner product between $R_f$ and $R_c$ is only $0.143$, and $\|R_f-R_c\|$ reaches $43.69\%$ of $\|Y_{0f}\|$. Modes $\ell=4$--6 hold only $7.0\%$ of the squared baseline strain difference norm, yet account for $55.6\%$ of $\|R_f\|^2$ and $73.2\%$ of $\|G_0\|^2$, showing that the $31.54\%$ in Table~\ref{tab:rr} is dominated by grid and subtraction error in the older algorithm rather than radiation-reaction truncation.

To verify this, we take the same two pairs of vacuum and perturbed orbits from row 1 of Table~\ref{tab:rr}, switch to the finite difference between point-particle sources from Sec.~\ref{app:weak}, raise time interpolation on each slice from cubic to seventh order, and swap the radiation-reaction table on both grids. Fine and coarse grids use $641\times109$ and $385\times81$ spatial points, source steps $0.5t_g$ and $t_g$, and $J=11$ and $10$, with frequency sampling refined accordingly.

For the weak $p=20$ case in Sec.~\ref{sec:attribution} of the main text, we swap the radiation-reaction table directly on each eccentricity's reference grid and re-evolve both vacuum and perturbed worldlines. With $Y_i=\Delta H^{(i)}_{D|V}$ (and similarly for curvature), Table~\ref{tab:rr-recheck} lists both the relative change of the complex difference vector $\|Y_1-Y_0\|/\|Y_0\|$ and the relative change in the scalar $Q_i$; the former captures phase and shape shifts even if $Q_1=Q_0$.

\begin{table}[htbp]
	\centering
	\caption{\label{tab:rr-recheck}Waveforms across all 77 modes over four days for \texttt{EnvM136} ($N=200$, differential gravity T) recomputed with the finite difference between point-particle sources. Here $Q_0$ is the baseline strain deviation, column 4 gives its relative shift after expansion, and the last two columns give relative norms of the difference between complex difference vectors, all as fractions.}
	\small
	\setlength{\tabcolsep}{4pt}
	\begin{tabular}{clcccc}
		\toprule
		$(p,e)$ & Orbit & $Q_0$ & $Q_1/Q_0-1$ & $\|R_f^H\|/\|Y_{0f}^H\|$ & $\|R_f^W\|/\|Y_{0f}^W\|$\\
		\midrule
		$(12,0.8)$ & Baseline & $3.4742\times10^{-9}$ & $-1.10\times10^{-5}$ & $5.63\times10^{-3}$ & $2.67\times10^{-1}$\\
		$(12,0.8)$ & Tightened & $3.4740\times10^{-9}$ & $+3.26\times10^{-6}$ & $5.22\times10^{-6}$ & $9.68\times10^{-6}$\\
		$(20,0.2)$ & Reference & $1.8790\times10^{-10}$ & $-1.64\times10^{-10}$ & $1.23\times10^{-9}$ & $5.98\times10^{-7}$\\
		$(20,0.9)$ & Reference & $8.4142\times10^{-8}$ & $+1.03\times10^{-7}$ & $1.07\times10^{-7}$ & $6.39\times10^{-7}$\\
		\bottomrule
	\end{tabular}
\end{table}

On the baseline $(12,0.8)$ orbits with finite-difference sources, swapping the radiation-reaction table and swapping propagation grids change strain differences by $0.563\%$ and $0.110\%$, while curvature differences still shift by $26.7\%$ and $2.36\%$. Computing angular velocity differences by finite differences under both tables and tightening the perturbed orbit integrator from $5t_g$ and $2\times10^{-12}$ to $0.75t_g$ and $3\times10^{-14}$ (with high-accuracy vacuum interpolation) changes strain by $0.407\%$ and curvature by $19.1\%$ on the baseline table and fine grid alone; after tightening, swapping the radiation-reaction table shifts both strain and curvature by less than $10^{-5}$, and swapping propagation grids shifts them by only $0.000781\%$ and $0.0617\%$. The apparent sensitivity to radiation reaction under the older algorithm disappears completely once source differencing and orbital integration are improved (Table~\ref{tab:n77} keeps uniform baseline orbits with finite-difference sources for T and TP without replacing this single case).

In rows $(20,0.2)$ and $(20,0.9)$, $f$ denotes the reference setting of Sec.~\ref{app:weak}, switching directly to $(10,14,200)$ and $(10,14,500)$ (no intermediate radial cutoff of 400 was run for T at $e=0.9$, so the shift cannot be attributed solely to harmonics $401$--$500$). Expansion shifts the strain difference by $2.30\times10^{-19}$ and $8.97\times10^{-15}$ of the baseline vacuum norm; the waveform difference ratio between $e=0.9$ and $e=0.2$ stays near $143$, and the ratio of relative deviations shifts only from $447.81340$ to $447.81345$ (trailing digits shown only to compare the two sums). This check directly covers the weakest case highlighted in the main text, though it neither bounds the infinite harmonic tail nor replaces checks on each realization on the other 15 pairs.

\subsection{Long-Term Evolution Over Ninety Days Without Close Flybys}
\label{app:long90}

For the same realization and initial state, subtracting the central black hole's acceleration fundamentally changes how waveform deviations evolve over months. On $(p,e,x)=(20,0.9,0.85)$ in \texttt{EnvM016} with 200 members of $50M_\odot$ each, the closest member over ninety days is member 6 at about $3738r_g$, far outside the $200r_g$ apocenter. Models K0 and T share the same vacuum orbit, start from identical position and velocity, and query radiation reaction on their own osculating geodesics. We also evolve $(12,0.8,0.85)$ in \texttt{EnvM136} to examine pure tidal evolution in a second realization of the same mass and member count. In this subsection, $Q_H\equiv Q_{D|V}$ denotes the strain deviation from vacuum and $Q_W$ denotes the corresponding curvature deviation.

\begin{table}[!htbp]
	\centering\small
	\caption{\label{tab:long-weak}Pericenter timing shifts and cumulative waveform differences across all 77 modes from a shared initial state. Orbits start at $t_{\rm BL}=0$, $n$ is the passage count, and $\Delta t_n<0$ denotes an advance (units indicated per block). Waveforms accumulate over matching durations from $u_0=800t_g$; $Q_H$ and $Q_W$ are ratios on the fine grid of strain and curvature differences to vacuum norms, and the final two columns give deviations between coarse and fine grids in the complex difference from Eq.~\eqref{eq:eta}.}
	\setlength{\tabcolsep}{5pt}
	\begin{tabular}{rrrcccc}
		\toprule
		Days & $n$ & $\Delta t_n$ & $Q_H$ & $Q_W$ & $\mathcal E_H$ (\%) & $\mathcal E_W$ (\%)\\
		\midrule
		\multicolumn{7}{l}{\texttt{EnvM136}, differential gravity T, $\Delta t_n$ in $\mu\mathrm{s}$}\\
		4 & 12 & $-1.211$ & $3.47\times10^{-9}$ & $6.59\times10^{-9}$ & $7.81\times10^{-4}$ & $6.17\times10^{-2}$\\
		30 & 91 & $-4.730$ & $2.44\times10^{-8}$ & $4.50\times10^{-8}$ & $7.13\times10^{-4}$ & $5.78\times10^{-2}$\\
		60 & 183 & $-8.196$ & $4.51\times10^{-8}$ & $8.17\times10^{-8}$ & $6.68\times10^{-4}$ & $5.52\times10^{-2}$\\
		90 & 275 & $-9.473$ & $6.37\times10^{-8}$ & $1.13\times10^{-7}$ & $6.28\times10^{-4}$ & $5.28\times10^{-2}$\\
		\midrule
		\multicolumn{7}{l}{\texttt{EnvM016}, direct gravity K0, $\Delta t_n$ in $\mathrm{ms}$}\\
		4 & 2 & $-3.721$ & $6.19\times10^{-6}$ & $1.46\times10^{-5}$ & $7.67\times10^{-2}$ & $1.73$\\
		30 & 17 & $-2.745$ & $1.06\times10^{-5}$ & $2.57\times10^{-5}$ & $2.98\times10^{-1}$ & $1.90$\\
		60 & 35 & $-11.718$ & $1.63\times10^{-5}$ & $4.08\times10^{-5}$ & $3.79\times10^{-1}$ & $1.99$\\
		90 & 52 & $-14.605$ & $2.09\times10^{-5}$ & $5.33\times10^{-5}$ & $4.43\times10^{-1}$ & $2.06$\\
		\midrule
		\multicolumn{7}{l}{\texttt{EnvM016}, differential gravity T, $\Delta t_n$ in $\mathrm{ms}$}\\
		4 & 2 & $-0.363$ & $5.65\times10^{-7}$ & $1.32\times10^{-6}$ & $4.10\times10^{-2}$ & $1.83$\\
		30 & 17 & $-0.944$ & $1.54\times10^{-6}$ & $3.61\times10^{-6}$ & $9.86\times10^{-2}$ & $1.86$\\
		60 & 35 & $-0.876$ & $1.35\times10^{-6}$ & $3.22\times10^{-6}$ & $2.20\times10^{-1}$ & $1.89$\\
		90 & 52 & $1.437$ & $1.45\times10^{-6}$ & $3.30\times10^{-6}$ & $3.09\times10^{-1}$ & $1.83$\\
		\bottomrule
	\end{tabular}
\end{table}

\begin{figure}[!htbp]
	\centering
	\subfloat[\texttt{EnvM136}, T, timing shift\label{fig:long90-t}]{\includegraphics[width=.393\linewidth]{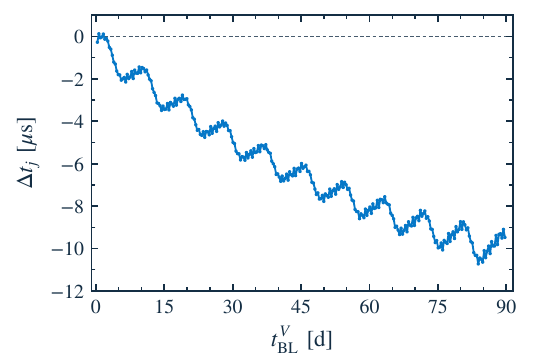}}\hspace{.02\linewidth}%
	\subfloat[\texttt{EnvM136}, T, waveform deviation\label{fig:long90-h}]{\includegraphics[width=.393\linewidth]{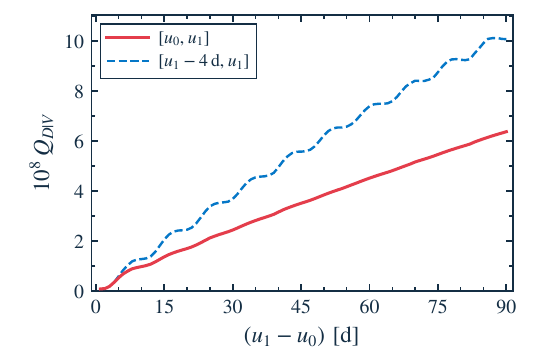}}\\
	\subfloat[\texttt{EnvM016}, K0, timing shift\label{fig:long90-kt}]{\includegraphics[width=.393\linewidth]{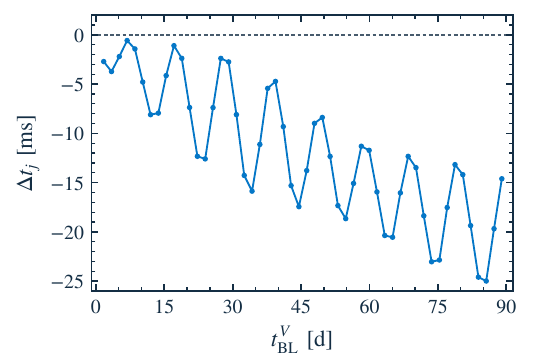}}\hspace{.02\linewidth}%
	\subfloat[\texttt{EnvM016}, K0, waveform deviation\label{fig:long90-kh}]{\includegraphics[width=.393\linewidth]{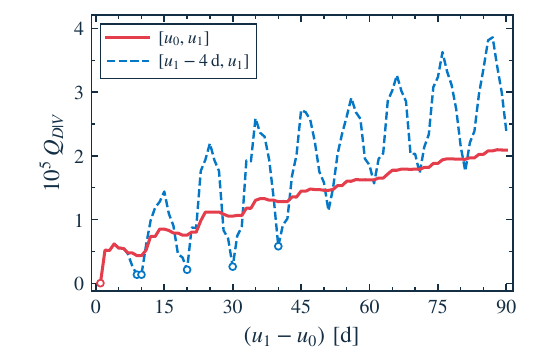}}\\
	\subfloat[\texttt{EnvM016}, T, timing shift\label{fig:long90-tt}]{\includegraphics[width=.393\linewidth]{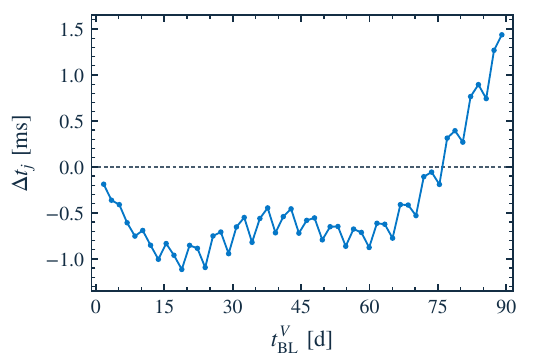}}\hspace{.02\linewidth}%
	\subfloat[\texttt{EnvM016}, T, waveform deviation\label{fig:long90-th}]{\includegraphics[width=.393\linewidth]{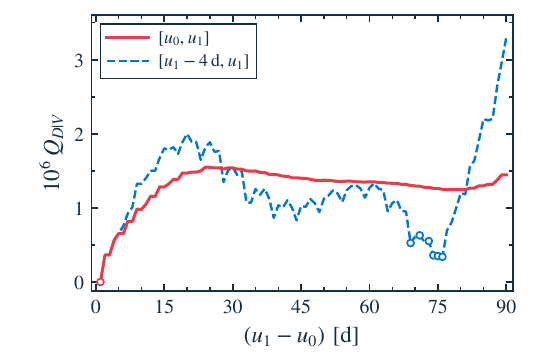}}
	\caption{\label{fig:long90}Evolution over ninety days without close flybys. Middle and bottom rows share the same realization, initial state, and vacuum reference without and with subtraction of the central black hole's acceleration; the top row uses differential gravity on a second realization and orbit. Left: signed timing shift at matching vacuum pericenter times (negative means early). Right: cumulative relative deviation from $u_0$ (solid red) and trailing deviation over the preceding four days (dashed blue), with open circles marking windows where $\mathcal E_H\geq1\%$. Vertical scales differ by row.}
\end{figure}

\paragraph{Sign cancellation between advances and delays.}
In \texttt{EnvM016} under K0, passage 50 arrives $24.99\,\mathrm{ms}$ early; the final two orbits lengthen by $5.31$ and $5.07\,\mathrm{ms}$, leaving passage 52 early by $14.61\,\mathrm{ms}$. After subtracting the central black hole's acceleration, passage 44 in T is early by $0.191\,\mathrm{ms}$, passage 45 flips to a delay of $0.313\,\mathrm{ms}$, and passage 52 is delayed by $1.437\,\mathrm{ms}$ (Table~\ref{tab:long-weak}, Fig.~\ref{fig:long90}). Across the 52 orbits of T, 26 shorten by a combined $3.975\,\mathrm{ms}$ and 26 lengthen by $5.412\,\mathrm{ms}$, leaving a final shift equal to only $15.3\%$ of the summed absolute period shifts ($C_{52}$ in Eq.~\eqref{eq:coherence}).

\paragraph{Separating waveform growth from record length with equal windows.}
Comparing only the first and last four days makes $Q_H$ in T appear $5.85$ times larger solely because the final four days follow the sign crossing of $\Delta t_j$. Splitting the continuous waveform into three nonoverlapping windows of thirty days (without resetting propagation or shifting bursts), the first and third months each contain 17 passages and differ in vacuum strain norm by less than $0.002\%$. The root-mean-square timing shift climbs steadily in K0 but stays below $1\,\mathrm{ms}$ in T; the ratio of $Q_H$ in the third month to that in the first month is $2.67$ in K0 versus $1.05$ in T, identical to three significant digits on coarse and fine grids (Table~\ref{tab:long-months}; Sec.~\ref{sec:period-competition} of the main text).

\begin{table}[!htbp]
	\centering\small
	\caption{\label{tab:long-months}Three equal windows of thirty days for \texttt{EnvM016}. The root-mean-square timing shift covers $\Delta t_j$ within each segment (retaining prior accumulated shifts); $Q_H$ and $\mathcal E_H$ are evaluated on each segment alone, with days counted from the initial BL state and from $u_0$, respectively.}
	\setlength{\tabcolsep}{7pt}
	\begin{tabular}{ccrrrrrr}
		\toprule
		Days & Passages & \multicolumn{2}{c}{rms timing shift (ms)} & \multicolumn{2}{c}{$10^6 Q_H$} & \multicolumn{2}{c}{$\mathcal E_H$ (\%)}\\
		\cmidrule(lr){3-4}\cmidrule(lr){5-6}\cmidrule(lr){7-8}
		& & K0 & T & K0 & T & K0 & T\\
		\midrule
		0--30 & 1--17 & 6.118 & 0.805 & 10.556 & 1.542 & 0.298 & 0.099\\
		30--60 & 18--35 & 12.812 & 0.669 & 20.227 & 1.149 & 0.397 & 0.338\\
		60--90 & 36--52 & 18.721 & 0.685 & 28.201 & 1.624 & 0.482 & 0.404\\
		\bottomrule
	\end{tabular}
\end{table}

Extending from the first month to ninety days increases the strain difference norm of T by $1.642$ while the vacuum norm grows by $1.748$, so $Q_H$ over the full ninety days is only $93.9\%$ of its value in the first month (still $2.56$ times the first four days). Over all ninety days, $Q_H$ in T is $6.92\%$ of that in K0; because complex waveform differences can add constructively or destructively, the remaining $93.08\%$ cannot be equated directly with the contribution of the central black hole's acceleration.

\paragraph{Accumulation in a second realization.}
In \texttt{EnvM136}, the closest member stays about $6286r_g$ from the secondary, far outside the $60r_g$ apocenter. Across 275 orbits, 166 shorten by $34.60\,\mu\mathrm{s}$ and 109 lengthen by $25.13\,\mu\mathrm{s}$; the largest advance is $10.72\,\mu\mathrm{s}$ at passage 257, ending at $-9.47\,\mu\mathrm{s}$. Across three equal windows of thirty days, $Q_H$ rises from $2.44\times10^{-8}$ to $5.90\times10^{-8}$ and $9.00\times10^{-8}$ (a factor of $3.69$). Pure differential tides can therefore either cancel or accumulate over months depending on the force history; because the two cases differ in both realization and orbit, the contrast cannot be attributed to eccentricity alone.

\paragraph{Numerical stability across timescales.}
All three perturbed orbits spanning ninety days use the finite difference between point-particle sources from Sec.~\ref{app:weak} with seventh-order time interpolation, keeping the baseline vacuum orbit, shared source turn-on, and strain integration constants. At fixed tolerance $3\times10^{-14}$, halving the maximum orbital step from $1.5t_g$ to $0.75t_g$ leaves every pericenter time unchanged to double precision; changing the event sampling interval from $0.25t_g$ to $0.5t_g$ shifts passage times by at most $1.24\,\mathrm{ns}$.

Propagation grids refine from $385\times81$ to $641\times109$ for \texttt{EnvM136} and from $1457\times81$ to $2427\times109$ for K0 and T in \texttt{EnvM016}, with source step tightened from $t_g$ to $0.5t_g$ and Fourier period extended from $589824t_g$ to $786432t_g$. Prior to adopting the finite-difference source method of Sec.~\ref{app:weak}, the older direct subtraction algorithm produced values over ninety days of $(\mathcal E_H,\mathcal E_W)$ as large as $(44.1\%,96.8\%)$ for \texttt{EnvM136} under T and $(63.5\%,26.8\%)$ for \texttt{EnvM016} under K0; switching to finite-difference sources, seventh-order interpolation, and tightened orbital integration reduced these to $(0.000628\%,0.0528\%)$ and $(0.443\%,2.06\%)$ (the three upgrades were applied together and not separated individually).

Under the updated algorithm, \texttt{EnvM016} under T gives $(0.309\%,1.83\%)$, and every window of thirty days for K0 and T has $\mathcal E_H<0.49\%$, well below the level needed to affect the monthly trends in Table~\ref{tab:long-months}. On day 1 before any pericenter passage, strain differences change by $22.8\%$ (K0) and $21.1\%$ (T), while curvature changes reach roughly 37 and 39 times the local curvature differences; among 87 sliding windows of four days, 5 (K0) and 6 (T) exceed $1\%$ in $\mathcal E_H$, peaking at $2.05\%$ and $2.00\%$.

For T over ninety days, $97.6\%$ of the squared strain difference norm comes from $\ell=2,3$, whereas $93.3\%$ of the squared grid difference comes from $\ell\ge5$. Quantitative monthly conclusions apply only to the summed strain across all 77 modes and pericenter timing shifts: neither force model reaches the $1\%$ target in curvature over ninety days, nor were expanded radiation-reaction sums or $\ell>8$ modes tested over ninety days.

\section{Scope of Waveform and Environmental Models}
\label{app:comparative-models}

Isolated binary EMRI waveforms have been developed using osculating geodesic snapshots~\cite{DrascoHughes2006,FujitaHikidaTagoshi2009}, analytic approximations~\cite{BarackCutler2004,ChuaGair2015}, relativistic interpolants~\cite{Chua2021,Katz2021}, multivoice synthesis~\cite{Hughes2021}, and quasicircular adiabatic evolutions~\cite{Nasipak2024}, where modeling accuracy directly controls waveform fidelity~\cite{Khalvati:2024tzz}. Here we drive radiation reaction averaged over orbits with Teukolsky fluxes on the osculating geodesic and compute waveform differences directly from the actual perturbed worldline.

Other astrophysical environments also imprint EMRI waveforms: gas drag and migration torques in accretion disks alter orbital periods~\cite{Barausse:2007dy,Yunes2011,Kocsis2011,Derdzinski:2018qzv,Derdzinski:2020wlw,Speri:2022upm,Duque:2024mfw}, alongside dedicated disk formation channels~\cite{Pan:2021ksp,Pan:2021oob,Derdzinski:2022ltb}; dark matter spikes and their feedback on orbital motion~\cite{Macedo:2013qea,Eda2013,Eda:2014kra,Hannuksela:2019vip,Coogan2022,Kavanagh2020,Kavanagh:2024lgq,Speeney:2022ryg,Karydas:2024fcn} as well as ultralight scalar fields~\cite{Ferreira:2017pth} likewise induce phase drifts~\cite{Becker:2022wlo,Cole2023}. Because we vary only cluster gravity and member trajectories, attribution is unambiguous within our model, yet pericenter timing shifts in a single waveform segment alone cannot uniquely separate these astrophysical origins (Sec.~\ref{sec:conclusion} of the main text).

Our Keplerian sampling of cluster members imposes no capture boundary: among the 200 geometric realizations, one member in \texttt{EnvM008} at $N=1000$ formally reaches $1.063r_g$ within four days, inside the outer horizon radius $1.8r_g$. We retain that draw to reproduce the underlying distribution faithfully; it does not represent a long-lived black hole and is not among the 16 base waveform realizations. None of the seven low-order intrinsic frequency combinations monitored in our control runs crosses zero, though this does not rule out other intrinsic or tidally driven resonances; at very small $p_\star$ or in strong scattering, relativistic member motion, tidal capture, and mutual gravitational feedback with the binary remain to be treated self-consistently.

\end{document}